\documentclass[11pt,a4paper]{article}
\usepackage[T1]{fontenc}
\usepackage[utf8]{inputenc}
\usepackage{lmodern}
\usepackage[margin=1in]{geometry}
\usepackage{amsmath,amsfonts,amssymb,amsthm}
\usepackage{booktabs,tikz}

\usepackage[hidelinks]{hyperref}
\usepackage[noabbrev,nameinlink]{cleveref}

\theoremstyle{plain}
\newtheorem{theorem}{Theorem}[section]
\newtheorem{lemma}[theorem]{Lemma}
\newtheorem{proposition}[theorem]{Proposition}
\newtheorem{corollary}[theorem]{Corollary}

\theoremstyle{definition}

\theoremstyle{remark}

\crefname{theorem}{theorem}{theorems}
\Crefname{theorem}{Theorem}{Theorems}
\crefname{lemma}{lemma}{lemmas}
\Crefname{lemma}{Lemma}{Lemmas}
\crefname{proposition}{proposition}{propositions}
\Crefname{proposition}{Proposition}{Propositions}
\crefname{corollary}{corollary}{corollaries}
\Crefname{corollary}{Corollary}{Corollaries}
\crefname{claim}{claim}{claims}
\Crefname{claim}{Claim}{Claims}
\crefname{definition}{definition}{definitions}
\Crefname{definition}{Definition}{Definitions}
\crefname{example}{example}{examples}
\Crefname{example}{Example}{Examples}
\crefname{remark}{remark}{remarks}
\Crefname{remark}{Remark}{Remarks}

\newcommand{\mult}[1]{\{\!\{#1\}\!\}}

\newcommand{\Stab}{\operatorname{Stab}}

\title{The Weisfeiler--Leman Dimension of Planar
Graphs is Two}
\author{%
  Alejandro Garc\'ia, Pedro Montealegre, Mart\'in R\'ios-Wilson,
  Jorge Valenzuela\\[0.7em]
  \small Facultad de Ingeniería y Ciencias,\\
  \small Universidad Adolfo Ib\'a\~nez, Chile
}
\date{}
\hypersetup{
  pdftitle={The Weisfeiler--Leman Dimension of Planar
            Graphs is Two},
  pdfauthor={Alejandro Garcia, Pedro Montealegre,
             Martin Rios-Wilson, Jorge Valenzuela}
}
\begin{document}
\maketitle

\begin{abstract}
We prove that the Weisfeiler--Leman dimension of the class of planar graphs is exactly two, improving the upper bound of three established by Kiefer, Ponomarenko, and Schweitzer (LICS 2017). Our proof builds on the reduction to colored 3-connected planar graphs and the classification of edge-color supports established by Kiefer and Neuen (SIDMA 2022 and ICALP 2022, respectively). We develop a geometric reconstruction approach based on discrete harmonic extensions and the information encoded in stable pair colors. Our main tools are reconstruction from cyclic color words and low-dimensional geometric representations whose Gram matrices belong to the coherent algebra of the graph. By exploiting the geometry and symmetries of these representations, we establish that the 2-dimensional Weisfeiler--Leman algorithm identifies every vertex- and arc-colored 3-connected planar graph and determines its vertex orbits. Combined with the reduction to 3-connected graphs, this settles the question of the Weisfeiler--Leman dimension of planar graphs.
\end{abstract}
\begin{quote}

\end{quote}

\clearpage
\setcounter{tocdepth}{2}
\tableofcontents
\clearpage

\section{Introduction}
\label{sec:introduction}

The Weisfeiler--Leman (WL) algorithm is one of the fundamental
combinatorial tools for graph isomorphism testing.
Originally introduced by Weisfeiler and Leman in
1968~\cite{wl1968}, the algorithm has since been generalized
to a hierarchy of increasingly powerful graph isomorphism
tests, parameterized by a positive integer $k$, called the
dimension of the algorithm.
The $k$-dimensional Weisfeiler--Leman algorithm ($k$-WL)
iteratively computes an isomorphism-invariant coloring of
the ordered $k$-tuples of vertices of a graph.
Initially, the color of a tuple records the isomorphism
type of the subgraph induced by its coordinates, taking
their order into account. In subsequent rounds, the
algorithm refines these colors by gathering information
from previously colored tuples.
The one-dimensional version, commonly known as
\emph{color refinement}, operates directly on vertices
and their neighborhoods.
Two graphs are distinguished by $k$-WL if the resulting
multisets of tuple colors differ.
Increasing the dimension strengthens the distinguishing
power of the algorithm, at the expense of increasing
its computational cost.

Beyond its original application to graph isomorphism,
the WL algorithm has established connections with several
areas of mathematics and theoretical computer science.
It plays an important role in Babai's quasipolynomial-time
algorithm for graph isomorphism~\cite{babai2016},
and its two-dimensional version is closely related to
the theory of coherent configurations and their
separability~\cite{chen-ponomarenko,evdokimov-ponomarenko}.
Connections have also been established between the WL
hierarchy and the Sherali--Adams hierarchy of linear
programming relaxations~\cite{atserias-maneva,dell-grohe-rattan}.
Moreover, Dell, Grohe, and Rattan~\cite{dell-grohe-rattan}
showed that two graphs are indistinguishable by $k$-WL
if and only if they have the same number of homomorphisms
from every graph of treewidth at most $k$.

More recently, the WL algorithm has become a central
tool in the study of the expressive power of graph
neural networks.
In particular, the distinguishing power of standard
message-passing graph neural networks is bounded by
that of color refinement, while higher-dimensional
variants of WL provide a framework for studying more
expressive neural architectures
\cite{morris2023survey,morris2019}.
These connections have renewed interest in understanding
the combinatorial information captured by each dimension
of the algorithm.

One of the most remarkable properties of the WL hierarchy
is its connection with finite-variable logics.
Let $\mathsf C^k$ denote the fragment of first-order
logic with counting quantifiers in which at most $k$
distinct variables may occur.
Cai, F\"urer, and Immerman~\cite{cfi} established that
two graphs are indistinguishable by $k$-WL if and only
if they satisfy the same sentences of $\mathsf C^{k+1}$.
Thus, the dimension of the WL algorithm needed to
distinguish two graphs corresponds, up to an additive
constant of one, to the number of variables required
to distinguish them in first-order logic with counting.

Following Grohe~\cite{grohe2017}, we say that a graph $G$
is \emph{identified} by $k$-WL if the algorithm
distinguishes $G$ from every graph not isomorphic to it.
The \emph{Weisfeiler--Leman dimension} (or \emph{WL dimension})
of $G$ is the smallest positive integer $k$ for which
$G$ is identified by $k$-WL.
The WL dimension of a class of graphs is the supremum
of the WL dimensions of its members.
In particular, the WL dimension of a graph measures
the number of variables needed to describe it up to
isomorphism in first-order logic with counting.

For general graphs, the WL dimension can grow linearly
with the number of vertices.
Indeed, the celebrated construction of Cai, F\"urer,
and Immerman~\cite{cfi} provides families of non-isomorphic
graphs on $n$ vertices that cannot be distinguished
by $k$-WL for $k=o(n)$.
On the other hand, the WL dimension of every graph on
$n$ vertices is trivially at most $n$.
Consequently, the maximum WL dimension of an $n$-vertex
graph is asymptotically $\Theta(n)$.
Determining tighter bounds on this quantity remains
an active research problem.
In particular, Schneider and Schweitzer~\cite{schneider-schweitzer}
recently obtained an upper bound of
$3n/20+o(n)$.

Despite these limitations, many  restricted
classes of graphs have bounded WL dimension.
This is particularly relevant from an algorithmic
perspective, since, for every fixed $k$, the $k$-dimensional
WL algorithm runs in polynomial time. A fundamental result in this direction was obtained
by Grohe~\cite{grohe2012,grohe2017}, who proved that
for every graph $F$ there exists an integer $k$ such
that $k$-WL identifies every graph that excludes
$F$ as a minor. Consequently, every proper
minor-closed class of graphs has bounded WL dimension.
This result was obtained in the context of descriptive
complexity, where Grohe established that fixed-point
logic with counting captures polynomial time on
classes of graphs with excluded minors.
However, the bounds on the WL dimension derived from
his proof are enormous, leaving open the problem
of determining tight bounds for particular graph
classes.

Bounded WL dimension is, however, not restricted to
classes of sparse graphs.
Grohe and Neuen~\cite{grohe-neuen-rankwidth} proved that
graphs of rank-width at most $k$ have WL dimension at
most $3k+4$, and that FPC captures polynomial time on
every class of graphs of bounded rank-width.
These results apply, in particular, to classes of
bounded clique-width.
Using modular decomposition, Gru{\ss}ien~\cite{grussien}
showed that FPC captures polynomial time on permutation
graphs, thereby establishing that this class also has
bounded WL dimension.

While these general results establish boundedness
for broad families of graphs, determining explicit
and, whenever possible, tight bounds on the WL dimension
of particular graph classes constitutes a more refined
problem.
For some classes, the exact dimension is known.
For instance, forests have WL dimension one, whereas
cographs, interval graphs, and rooted directed-path
graphs have WL dimension two
\cite{arvind-et-al,forestal-algebras}.
Gavrilyuk, Nedela, and Ponomarenko
\cite{gavrilyuk-nedela-ponomarenko}
proved that distance-hereditary graphs have WL dimension
exactly two, improving the previously known upper
bound of seven.

Other results provide explicit bounds in terms of
 graph parameters.
Kiefer and Neuen~\cite{kn-decompose} showed that the
WL dimension of graphs of treewidth at most $k$ is
at most $k$, and established a lower bound that is
asymptotically tight up to a factor of two.
In particular, outerplanar graphs and series-parallel
graphs have WL dimension exactly two.
Grohe and Kiefer~\cite{grohe-kiefer-genus} obtained
an upper bound of $4g+3$ for graphs embeddable in a
surface of Euler genus $g$, improving this bound to
$2g+3$ when the surface is orientable.
More recently, Guo, Gavrilyuk, and Ponomarenko
\cite{guo-gavrilyuk-ponomarenko} established an upper
bound of eighteen for the WL dimension of permutation
graphs.

Among the classes of graphs of bounded WL dimension,
planar graphs occupy a particularly prominent position.
Their combinatorial and geometric properties have played a fundamental
role both in the development of graph isomorphism
algorithms and in the study of logical definability.
Grohe~\cite{grohe1998} first established that FPC
captures polynomial time on planar graphs.
An analysis of his proof by Redies, reported
in~\cite[Subsection~18.4.4]{grohe2017}, yielded an upper
bound of fourteen on their WL dimension.

A substantial improvement was obtained by Kiefer,
Ponomarenko, and Schweitzer~\cite{kps}, who proved that
the WL dimension of planar graphs is at most three.
Their proof combines a reduction to 3-connected planar
graphs with a geometric argument based on Tutte's spring
embedding theorem.
Since it is easy to construct non-isomorphic planar
graphs that are indistinguishable by color refinement,
the result narrowed down the WL dimension of planar
graphs to either two or three.

The question of which of these two values is correct
has motivated several subsequent works.
An important advance was obtained by Kiefer and
Neuen~\cite{kn-decompose}, who showed that already
$2$-WL implicitly detects the decomposition of a graph
into its 3-connected components.
This result made it possible to reduce the problem
of establishing a WL dimension of two for planar
graphs to a corresponding identification and orbit
determination problem on colored 3-connected planar graphs.

In subsequent work, Kiefer and Neuen~\cite{kn}
undertook a systematic study of the colorings computed
by $2$-WL on 3-connected planar graphs.
By investigating the subgraphs induced by individual
edge color classes, they obtained a 
classification relating the stable coloring to a
collection of explicit families of planar subgraphs,
including cycles, complete bipartite graphs, and
graphs arising from regular polyhedra.
Their results identify substantial combinatorial information
that can be recovered by $2$-WL, and establish that
the algorithm identifies certain classes of
3-connected planar graphs.

More recently, Li, Ponomarenko, and Zeman
\cite{li-ponomarenko-zeman} proved that $2$-WL identifies
every 3-connected planar graph for which the stable
$2$-WL color classes coincide with the orbits of its
automorphism group acting on ordered pairs of vertices.
Their result relates the identification problem for
planar graphs to the schurity of their associated
coherent configurations.

Further computational evidence for this approach was provided by Reh~\cite{reh}, who verified that the coherent configuration associated with every polyhedral graph on at most 16 vertices is Schurian. Our approach does not require establishing Schurity. Instead, we directly reconstruct graph isomorphisms from the stable $2$-WL coloring.

From a different perspective, Coste, Csik\'os, and
Viennot~\cite{coste-csikos-viennot} showed that color
refinement distinguishes any two non-isomorphic
connected rooted outerplanar graphs, provided that
their roots are individualized.
Although outerplanar graphs were already known to
have WL dimension two, their result provides further
insight into the structural information captured by
low-dimensional WL refinement on planar graphs.

\subsection{Our results}

In this paper, we settle the question of the WL
dimension of planar graphs by proving the following
theorem.

\begin{theorem}
\label{thm:main}
The Weisfeiler--Leman dimension of the class of planar
graphs is exactly two.
\end{theorem}

The upper bound states that, for every planar graph $G$ and every graph $H$ not isomorphic to $G$, the two-dimensional Weisfeiler--Leman algorithm distinguishes $G$ from $H$. Notice that $H$ is not required to be planar. The matching lower bound follows from the existence of non-isomorphic planar graphs that are indistinguishable by color refinement.

By the correspondence between the WL hierarchy and
first-order logic with counting, we immediately obtain
the following consequence.

\begin{corollary}
Every finite planar graph is definable up to isomorphism
by a sentence of first-order logic with counting using
at most three variables.
\end{corollary}

Our result also admits a characterization in terms
of graph homomorphisms, by the correspondence established
in~\cite{dell-grohe-rattan}.

\begin{corollary}
Let $G$ be a planar graph and let $H$ be an arbitrary
graph.
If
\[
    \operatorname{hom}(F,G)
    =
    \operatorname{hom}(F,H)
\]
for every graph $F$ of treewidth at most two, then
$G$ and $H$ are isomorphic.
\end{corollary}

In addition to our mathematical results, we provide a formalization in Lean~4 of the main identification theorem and the matching lower bound, using the straight-line definition of planarity. The formal development includes not only the reconstruction arguments introduced in this article, but also proofs of the relevant formulations of the results from the literature on which our proof relies, including the reduction to 3-connected graphs, the classification of Kiefer and Neuen, Tutte's embedding theorem, and the properties of the Izmestiev matrix needed for our polyhedral constructions. The formalized identification theorem does not depend on any additional mathematical axioms beyond the standard axioms of Lean. We discuss the scope of the formalization, its relation to the mathematical proof, and its reproducibility in \Cref{sec:formal-verification}.

The formal development is publicly available at \url{https://github.com/pedromontealegre/planar-wl-lean}.

\subsection{Overview of the proof}

Our starting point is the decomposition machinery developed by Kiefer and
Neuen~\cite{kn-decompose,thesis}, which allows us to reduce the problem to
vertex- and arc-colored 3-connected planar graphs. More precisely, it
suffices to establish that $2$-WL identifies every such graph and
determines its vertex orbits. We then rely on the classification of
edge-color supports established by Kiefer and Neuen~\cite{kn}. Given a
stable $2$-WL color $c$ occurring on an arc of a graph $G$, consider the
subgraph $G[c]$ formed by the edges carrying color $c$ in at least one
direction. Depending on the number of faces of its connected components,
this subgraph is classified as being of Type I, II, or III. Type I
supports consist of disjoint unions of stars, Type II supports consist
of disjoint unions of cycles of the same length, and Type III supports
are connected and belong to a remarkably restricted collection of graph
families. We refer to the selected edge-color support as the
\emph{skeleton} of $G$.

Kiefer and Neuen already established that $2$-WL determines pair orbits for graphs whose edge colors are all of Type I, as well as for graphs containing an edge color defining a disjoint union of directed cycles~\cite[Corollaries~10 and~15]{kn}. For the remaining cases, their results suggest an inductive strategy based on finding a connected subgraph defined by at most two edge colors, identifying the connected components remaining after the removal of this subgraph, and combining the resulting partial isomorphisms. The difficulty with this strategy is that the isomorphisms obtained independently for different components must be compatible with a single isomorphism of the selected subgraph. Thus, identifying the individual pieces does not immediately provide an isomorphism of the entire graph.

Our approach departs from this strategy in two respects. First, we work
directly with supports of individual edge colors, even when these
supports are disconnected. In particular, we do not require the more
elaborate classification of subgraphs defined by two edge colors or
the reduction by contractions of definable matchings developed
in~\cite{kn}. Second, instead of reconstructing the connected components
outside the skeleton separately, we construct geometric representations
that encode their attachments to the skeleton simultaneously. The
central idea is to exploit the stable $2$-WL coloring not only as a
combinatorial invariant, but also as a source of geometric information.

\paragraph{From stable colors to harmonic representations.}

The use of barycentric embeddings in the study of Weisfeiler--Leman
colorings of planar graphs goes back to Kiefer, Ponomarenko, and
Schweitzer~\cite{kps}, and also plays a role in the work of Kiefer and
Neuen~\cite{kn}. In particular, Tutte's embedding theorem provides a
geometric explanation for why individualizing three vertices on a
common face of a 3-connected planar graph is sufficient for color
refinement to distinguish all its vertices. The difficulty in dimension
two is that we cannot afford to individualize an arbitrary collection
of boundary vertices.

We overcome this difficulty by working with the coherent algebra
$\mathcal A_G$ associated with the stable $2$-WL coloring. Its elements
are precisely the matrices whose entries are constant on stable pair
color classes. Rather than requiring the coordinates of individual
vertices to be determined by their colors, we seek representations in
which the scalar product between any two vertices is determined by
their stable pair color. Equivalently, we require the Gram matrix of
the representation to belong to $\mathcal A_G$. This distinction is
essential: the coordinates themselves may depend on arbitrary choices
of orientation, whereas their scalar products do not.

Our first technical contribution, developed in
\Cref{sec:harmonic-embeddings}, is to establish a connection between
coherent algebras and discrete harmonic extensions. Given a coherent
vertex set $S$, let $W_S(x,u)$ denote the probability that a random walk
starting at $x$ first reaches $S$ at vertex $u$. We show that the matrix
of these hitting probabilities belongs to $\mathcal A_G$. More
generally, we establish an analogous result for hitting probabilities
relative to the classes of a coherent equivalence relation, even when
the individual classes are not coherent vertex sets.

This provides a general mechanism for extending geometric
representations while preserving the information available to $2$-WL.
Suppose that positions have been assigned to the vertices of $S$ and
that their Gram matrix $P_S$ belongs to $\mathcal A_G$. Extending these
positions harmonically to all vertices of $G$ yields a representation
whose Gram matrix is
\[
    P=W_SP_SW_S^{\mathsf T}\in\mathcal A_G.
\]
Consequently, it suffices to construct an appropriate Gram matrix on
the skeleton. The coordinates of the remaining vertices are then
obtained from their hitting distributions, without individualizing
the vertices of the skeleton.

Of course, coherence of the resulting Gram matrix does not guarantee
that the representation is injective. We address this issue by
combining Tutte's embedding theorem with restrictions on the supports
of hitting distributions. Tutte's theorem allows us to distinguish
vertices belonging to the closure of a common face of the skeleton,
provided that the prescribed boundary positions admit a strictly
convex planar realization. To distinguish vertices belonging to
different faces, we use planarity and 3-connectivity to restrict their
possible hitting distributions. In particular, we establish a
separation criterion based on the affine independence of the boundary
positions appearing in the union of two such supports. This criterion
will be used repeatedly throughout the proof.

\paragraph{From geometric representations to graph isomorphisms.}

The existence of an injective representation in low-dimensional
Euclidean space with a coherent Gram matrix suggests a connection with
recent results on the expressive power of Weisfeiler--Leman algorithms
for point clouds. Delle Rose et al.~\cite{cloud} proved that
$(d-1)$-WL distinguishes non-isometric finite point clouds in
$\mathbb R^d$, when the points are represented by a complete graph
whose edges are labeled by their Euclidean distances. In particular,
$2$-WL suffices to reconstruct arbitrary point clouds in three
dimensions up to isometry.

However, reconstructing a point cloud is not sufficient for our
purposes. Two graphs may admit representations by the same set of
points while having different adjacencies or different input colors.
Indeed, the scalar product of two points is determined by their stable
pair color, but the converse need not hold. Moreover, we must be able
to prescribe the image of a vertex in the resulting isomorphism in
order to establish vertex orbit determination.

In \Cref{sec:geometric-reconstruction}, we adapt the geometric
reconstruction ideas of~\cite{cloud} to retain additional information
about the stable pair coloring. We show that, given two corresponding
pairs of vertices, the representations can be aligned by an
orthogonal transformation that maps these pairs to each other and
preserves all stable colors in the row associated with the first
vertex. The proof reduces the three-dimensional problem to the
reconstruction of labeled point configurations in a plane
perpendicular to the position of a distinguished vertex, using
intersection numbers and successive reflections.

We then investigate when the preservation of one row is sufficient
to recover the entire stable pair coloring. In particular, we
establish a reconstruction criterion based on the group of orthogonal
transformations preserving a labeled row. If this group is trivial
or consists of the identity and a single reflection, the intersection
numbers and the geometric information determine all remaining pair
colors. This criterion applies directly to injective planar
representations and to a large class of three-dimensional
representations. We also establish a variant allowing two exceptional
vertices outside a coherent set admitting a planar representation.

For configurations with larger stabilizers, we develop additional
arguments that allow us to propagate the preservation of one row
to other rows, or to recover individual pair colors using information
about the rotation and reflection groups of the representation.

\paragraph{Type II: reconstruction from cyclic color words.}

The first application of our approach concerns Type II skeletons, which consist of disjoint unions of cycles of the same length. Although Kiefer and Neuen already resolved the case of directed cycles, our reconstruction argument treats all possible cycle skeletons uniformly, without distinguishing between directed, undirected, and bicolored cycles. An additional difficulty in this case is that an individual cycle need not form a coherent vertex set. Nevertheless, the equivalence relation determined by membership in the same cycle is coherent, and our general result on hitting probabilities applies.

We select a reference cycle and associate with each vertex a cyclic
word recording the stable colors of its pairs with the vertices of
that cycle. These words encode the corresponding hitting distributions
and therefore determine harmonic positions obtained by placing the
reference cycle on a regular polygon. By combining Tutte's theorem
with planar separation arguments, we show that these words distinguish
all vertices, except in one particular configuration involving two
components attached to the entire reference cycle.

The main combinatorial observation is that the colors associated with
two consecutive positions determine the entire cyclic word. This
allows us to transfer the collection of words between two graphs
indistinguishable by $2$-WL and hence to construct a candidate
bijection. The remaining difficulty is to show that this bijection
preserves the input arc colors. To this end, we study discrepancies
between the two graphs under the correspondence defined by their
cyclic words. The intersection numbers imply reflection identities
for these discrepancies, which in turn impose rotational invariance
on their support. We show that a nonzero discrepancy would force
edge patterns incompatible with the planar harmonic representation.

The exceptional configuration is handled by assigning opposite
heights to the two components attached to the reference cycle.
Although these components need not be individually coherent, their
membership relation is coherent. This allows us to construct an
injective three-dimensional representation with a coherent Gram
matrix and apply our geometric reconstruction criteria.

Thus, the proof for Type II graphs in \Cref{sec:case-II} does not
require a classification of the ways in which different edge colors
interleave. Instead, it exploits the information encoded by the
stable colors towards a single cycle.

\paragraph{Type III: reconstruction from connected skeletons.}

For Type III graphs, the classification of Kiefer and Neuen provides
a connected skeleton belonging to one of three broad families:
complete bipartite graphs $K_{2,m}$, doubled cycles, and graphs of
convex polyhedra together with certain subdivisions of their edges.
The main task is to assign geometric positions to the vertices of
each possible skeleton so that the resulting Gram matrix is coherent
and the harmonic extension is injective. We achieve this as follows.

\begin{itemize}
    \item \textbf{Complete bipartite skeletons.}
    We represent $K_{2,m}$ by the vertices of a bipyramid. The
    difficulty is that the abstract graph $K_{2,m}$ does not
    determine the cyclic arrangement of its vertices of degree two.
    We recover this arrangement from the relation defined by paths
    whose internal vertices lie outside the skeleton. The coherence
    of this relation, together with planarity and 3-connectivity,
    implies that its restriction to the vertices of degree two
    defines precisely their cyclic order. The resulting bipyramidal
    representation has a coherent Gram matrix, and its harmonic
    extension satisfies one of our geometric reconstruction criteria.

    \item \textbf{Doubled-cycle skeletons.}
    Here the difficulty is to distinguish the two subdivision
    vertices corresponding to each original edge of the cycle.
    Using the same contact relation, we show that the subdivision
    vertices are partitioned into two equivalence classes
    corresponding to the two large faces of the skeleton. The proof
    combines noncrossing partitions, the edge bound for bipartite
    planar graphs, and intersection numbers. We then assign opposite
    heights to the two classes and perturb their horizontal positions
    to obtain strictly convex projected facial boundaries. A
    continuity argument, together with our separation criterion,
    establishes injectivity of the harmonic extension.

    \item \textbf{Polyhedral skeletons and their subdivisions.}
    For these skeletons, we establish a connection between coherent
    algebras and the theory of Colin de Verdi\`ere matrices. We use
    a theorem of Izmestiev~\cite{izm}, which associates with a convex
    polyhedron a symmetric matrix obtained from the Hessian of the
    volume of its polar dual. The kernel of this matrix is precisely
    the column space of the vertex coordinate matrix of the
    polyhedron. For the nine polyhedra appearing in the classification,
    we exploit their edge-transitivity and vertex orbits to show that
    the Izmestiev matrix belongs to $\mathcal A_G$. A spectral
    projection then yields the Gram matrix of the polyhedral
    realization.

    To handle subdivisions, we introduce perturbations of the
    midpoints of the original edges. A first-order radial perturbation
    ensures strict convexity of the projected facial boundaries,
    while a second-order perturbation, determined by the contact
    relation, separates the two subdivision vertices associated
    with an edge in the case of double subdivisions. These
    perturbations preserve the coherence of the Gram matrix. We
    establish the injectivity of the harmonic extension by combining
    Tutte's theorem, affine independence, and continuity.
\end{itemize}

For several of these representations, the graph can be reconstructed
directly using the small-stabilizer criterion. The remaining cases
require a more detailed analysis of polyhedral symmetries. We show
that, whenever no labeled row has a sufficiently small stabilizer,
the positions of vertices outside the skeleton are restricted to
rotation axes of the underlying polyhedron. We then develop two
complementary reconstruction arguments: propagation of preserved
rows along suitable sequences of vertices of the skeleton, and
recovery of individual arc colors using common reflection planes
and the orders of the corresponding rotation groups. Together,
these arguments resolve all the polyhedral configurations allowed
by the classification.

This completes the proof for Type III graphs in \Cref{sec:case-III}.
Combining the three types with the reduction to 3-connected graphs
yields the desired upper bound of two on the Weisfeiler--Leman
dimension of planar graphs.

More broadly, our proof illustrates how coherent algebras can be
used to construct geometric representations of combinatorial graphs
without individualizing the vertices that define their geometry.
The combination of harmonic extension, low-rank coherent Gram
matrices, and geometric reconstruction provides a way of recovering
graph isomorphisms that does not rely on obtaining a discrete
coloring through individualization.

\subsection{Structure of the article}
\label{sec:article-structure}

In \Cref{sec:preliminaries}, we introduce the necessary definitions and recall basic results concerning the Weisfeiler--Leman algorithm, coherent configurations, coherent algebras, and planar graphs. In \Cref{sec:reduction}, we reduce the problem to the identification and vertex orbit determination of colored 3-connected planar graphs, present the classification of Kiefer and Neuen, and recall their identification result for Type I graphs.

In \Cref{sec:geometric-tools}, we develop the main geometric tools used throughout the article. These include the coherence of hitting probability matrices, the construction of coherent Gram matrices by harmonic extension, and the reconstruction of graph colorings from low-dimensional geometric representations.

The proofs for Type II and Type III graphs are presented in \Cref{sec:case-II,sec:case-III}, respectively. For Type II graphs, we develop the reconstruction argument based on cyclic color words and treat separately the exceptional configuration. For Type III graphs, we successively consider complete bipartite skeletons, doubled-cycle skeletons, and polyhedral skeletons together with their admissible subdivisions.

Finally, in \Cref{sec:main-proof}, we combine these results to prove the main theorem. In \Cref{sec:formal-verification}, we describe the formalization in Lean~4, its mathematical scope, and the verification of its axiom dependencies.

\section{Preliminaries}
\label{sec:preliminaries}

\subsection{The Weisfeiler--Leman algorithm}
\label{sec:preliminaries-wl}
The Weisfeiler--Leman algorithms form a family of procedures for
distinguishing graphs by iteratively refining colors. The parameter
$k$ specifies the number of vertex positions considered together:
$1$-WL colors vertices, whereas $k$-WL colors ordered $k$-tuples
for $k\geq 2$. We first define the family and then explain the
two-dimensional case, which is the focus of this paper.

All graphs are finite, simple, and undirected. We allow vertex
colors $\alpha_G\colon V(G)\to\Sigma_V$ and arc colors
$\beta_G\colon\vec E(G)\to\Sigma_E$, where
\[
    \vec E(G)=\{(u,v):\{u,v\}\in E(G)\}.
\]
The two orientations of an edge may have different colors.
Isomorphisms preserve all input colors, and graphs are compared
over the same color alphabets.
Uncolored graphs have constant vertex and arc colorings.

The algorithm $1$-WL, also called \emph{color refinement}, starts
with $\chi_{1,G}^0(u)=\alpha_G(u)$ and iteratively sets
\begin{equation}
    \chi_{1,G}^{r+1}(u)=
    \left(
        \chi_{1,G}^r(u),
        \mult{
            \bigl(
                \chi_{1,G}^r(v),
                \beta_G(u,v),
                \beta_G(v,u)
            \bigr):v\in N_G(u)
        }
    \right),
    \label{eq:one-wl-refinement}
\end{equation}
where $N_G(u)$ is the neighborhood of $u$, and double braces
denote a multiset. Thus each vertex retains its previous color
and records how many neighbors of each color it has, taking
into account the colors of the arcs connecting them.

A vertex coloring is called \emph{discrete} if every color class
consists of a single vertex, that is, if no two distinct vertices
have the same color.

Given a vertex coloring, \emph{individualizing} a vertex consists
in assigning it a fresh color that is not assigned to any other
vertex, while leaving the colors of all other vertices unchanged.
When individualizing several vertices, each of them receives a
distinct fresh color.

Individualization is commonly combined with color refinement:
one first individualizes a set of vertices and then applies
$1$-WL to the resulting coloring. The purpose of this procedure
is to propagate the distinctions introduced by individualization
to other vertices of the graph. If the resulting coloring is
discrete, every vertex can be uniquely identified by its color.

For $k\geq 2$, the initial color $\chi_{k,G}^0(\mathbf v)$ of
$\mathbf v=(v_1,\ldots,v_k)$ is its \emph{ordered atomic type}:
it records equality among coordinates, adjacency, the vertex
colors, and the colors of all arcs between coordinates.

Write $\mathbf v[i\leftarrow w]$ for the tuple obtained by
replacing its $i$-th coordinate by $w$. The refinement rule is
\begin{equation}
\begin{aligned}
    \chi_{k,G}^{r+1}(\mathbf v)
    &=
    \bigl(
        \chi_{k,G}^r(\mathbf v),
        \mathcal M_{k,G}^r(\mathbf v)
    \bigr),\\
    \mathcal M_{k,G}^r(\mathbf v)
    &=
    \mult{
        \bigl(
            \chi_{k,G}^r(\mathbf v[k\leftarrow w]),
            \ldots,
            \chi_{k,G}^r(\mathbf v[1\leftarrow w])
        \bigr):w\in V(G)
    }.
\end{aligned}
\label{eq:k-wl-refinement}
\end{equation}
The same vertex $w$ is used in all $k$ substitutions, so each
element of the multiset records their colors jointly.
The order $k,\ldots,1$ is a fixed convention for listing these
substitutions. We refer to~\cite[Section~2.2]{kn} for further
background on the algorithm.

For $k=2$, we write $\chi_G^r=\chi_{2,G}^r$.
On an uncolored graph, there are three possible initial pair
types:
\begin{equation}
    \chi_G^0(u,v)=
    \begin{cases}
        \mathsf{diag},&u=v,\\
        \mathsf{edge},&\{u,v\}\in E(G),\\
        \mathsf{nonedge},&\text{otherwise}.
    \end{cases}
    \label{eq:two-wl-initial}
\end{equation}
With input colors, these types also record the colors of the
two endpoints and, for an edge, the colors of both orientations.

The general refinement rule specializes to
\begin{equation}
    \chi_G^{r+1}(u,v)=
    \left(
        \chi_G^r(u,v),
        \mult{
            \bigl(\chi_G^r(u,w),\chi_G^r(w,v)\bigr)
            :w\in V(G)
        }
    \right).
    \label{eq:two-wl-refinement}
\end{equation}

Intuitively, whereas $1$-WL gathers information about individual
vertices through their neighborhoods, $2$-WL gathers information
about pairs of vertices through their relations to all other
vertices of the graph.

For every pair of colors $a,b$, the new color of $(u,v)$ records
how many vertices $w$ simultaneously satisfy
$\chi_G^r(u,w)=a$ and $\chi_G^r(w,v)=b$.
It is important that the two colors are considered jointly:
the algorithm records not only how each endpoint relates to
other vertices, but also how both endpoints relate to the
same intermediate vertex.

Already the first refinement detects the number of common
neighbors of any two vertices. Indeed, for an uncolored graph,
this number is precisely the multiplicity of
$(\mathsf{edge},\mathsf{edge})$ in the multiset appearing in
\cref{eq:two-wl-refinement}.

Consider, for instance, the cycle $C_6$ and the disjoint union
of two triangles, denoted by $2K_3$. Every adjacent pair in
$C_6$ has no common neighbor, whereas every adjacent pair
in $2K_3$ has exactly one. Their edge colors therefore differ
after one round of $2$-WL.

In contrast, $1$-WL assigns the same color to all six vertices
in both graphs at every round: initially their colors agree,
and each vertex always has two neighbors of that same color.
Thus $1$-WL does not distinguish these two planar graphs.

At subsequent rounds, $2$-WL repeatedly applies the same
counting operation to the increasingly refined descriptions
of pairs. As we will see in the next subsection, this allows
the algorithm to recover information that goes far beyond
the number of common neighbors.

Colors are regarded as formal objects, with the same encoding
used for all graphs. Each round retains the previous color,
so color classes can split but cannot merge.
Since the number of $k$-tuples is finite, the partition of
$V(G)^k$ into color classes eventually stabilizes.
Stability refers to the partition rather than to the color
names themselves, which may continue to change according to
the recursive definition.

When comparing two graphs $G$ and $H$, we refine their colorings
in parallel, taking witnesses within each respective graph,
until equality of colors induces a stable partition of
\[
    V(G)^k\sqcup V(H)^k.
\]
We denote the resulting stable colorings by $\chi_{k,G}$ and
$\chi_{k,H}$. For $k=2$, we abbreviate $\chi_G=\chi_{2,G}$.

Every color-preserving isomorphism preserves the colors
computed by $k$-WL at every refinement round.
We say that two graphs $G$ and $H$ are \emph{$k$-WL equivalent},
written $G\equiv_{k\text{-}\mathrm{WL}}H$, if their multisets
of stable colors agree:
\begin{equation}
    \mult{
        \chi_{k,G}(\mathbf u):\mathbf u\in V(G)^k
    }
    =
    \mult{
        \chi_{k,H}(\mathbf v):\mathbf v\in V(H)^k
    }.
    \label{eq:wl-equivalence}
\end{equation}
Equivalently, these multisets agree at every refinement round.
If they differ, we say that $k$-WL \emph{distinguishes} $G$
and $H$, certifying that the two graphs are not isomorphic.

The algorithm $k$-WL \emph{identifies} a graph $G$ if, for
every finite graph $H$ over the same color alphabets,
\[
    G\equiv_{k\text{-}\mathrm{WL}}H
    \quad\Longrightarrow\quad
    G\cong H.
\]
Notice that the comparison graph $H$ is arbitrary.
In particular, when identifying a planar graph $G$, we do
not require $H$ to be planar.

The \emph{Weisfeiler--Leman dimension} of a graph $G$ is
the smallest positive integer $k$ such that $k$-WL identifies
$G$. Similarly, the Weisfeiler--Leman dimension of a graph
class $\mathcal C$ is defined as
\[
    \dim_{\mathrm{WL}}(\mathcal C)
    =
    \min\bigl\{
        k\geq 1:
        k\text{-WL identifies every }G\in\mathcal C
    \bigr\},
\]
with value $\infty$ if no such integer exists.

The example of $C_6$ and $2K_3$ discussed above establishes
a lower bound of two on the WL dimension of planar graphs.
To prove the matching upper bound, we must show that $2$-WL
identifies every planar graph.

Finally, besides identifying graphs, we will be interested
in the ability of $2$-WL to distinguish vertices within
a graph. Recall that the orbit of a vertex $u$ under the
automorphism group $\operatorname{Aut}(G)$ is the set
\[
    \{\varphi(u):\varphi\in\operatorname{Aut}(G)\},
\]
where automorphisms preserve all input colors.

Since automorphisms preserve stable pair colors, vertices
belonging to the same orbit necessarily have the same
diagonal color. Consequently, each diagonal color class
is a union of vertex orbits.

We say that $2$-WL \emph{determines the vertex orbits} of
$G$ if these classes are exactly the vertex orbits, that is,
if for every $u,v\in V(G)$,
\[
    \chi_G(u,u)=\chi_G(v,v)
    \quad\Longleftrightarrow\quad
    \exists\,\varphi\in\operatorname{Aut}(G)
    \text{ such that }\varphi(u)=v.
\]

The distinction between graph identification and orbit
determination will be important when reducing our main
theorem to the case of 3-connected planar graphs.

\subsection{Coherent configurations and coherent algebras}
\label{sec:coherent}

The stable coloring produced by $2$-WL has a regularity property:
pairs of the same color have the same number of intermediate
vertices realizing each combination of colors. Coherent
configurations describe this regularity in terms of relations,
while their associated algebras express the same information
through matrix operations. We refer to~\cite{chen-ponomarenko}
for background on coherent configurations.

A \emph{coherent configuration} on a finite set $V$ is a partition
$\mathcal R=\{R_c:c\in C\}$ of $V^2$ into nonempty relations,
called \emph{basis relations}, satisfying the following conditions:
\begin{enumerate}
    \item The diagonal $\Delta_V=\{(v,v):v\in V\}$ is a union
    of basis relations.

    \item For each $c\in C$, the transpose relation
    \[
        R_c^{\mathsf T}=\{(v,u):(u,v)\in R_c\}
    \]
    is a basis relation, denoted by $R_{c^*}$.

    \item For every $a,b,c\in C$, the number
    \[
        p_{ab}^{c}
        =
        \bigl|\{w\in V:
        (u,w)\in R_a,\ (w,v)\in R_b\}\bigr|
    \]
    is independent of the choice of $(u,v)\in R_c$.
\end{enumerate}
The integers $p_{ab}^{c}$ are called \emph{intersection numbers}.
They count the intermediate vertices realizing the pattern
$(a,b)$ between the endpoints of a pair in $R_c$.

For each diagonal basis relation $R_d$, the set
$F_d=\{v\in V:(v,v)\in R_d\}$ is called a \emph{fiber}.
The fibers partition $V$. Every basis relation is contained
in the Cartesian product of two fibers. Let $\chi_G$ be the stable $2$-WL coloring of a graph $G$,
and let $C_G$ be the set of colors occurring in $\chi_G$.
For each $c\in C_G$, define
\[
    R_c^G=\{(u,v)\in V(G)^2:\chi_G(u,v)=c\}.
\]

\begin{proposition}[{\cite{chen-ponomarenko}}]
\label{prop:wl-coherent-configuration}
The relations $\{R_c^G:c\in C_G\}$ form a coherent configuration,
whose fibers are precisely the vertex classes determined by
the diagonal colors of $\chi_G$.
\end{proposition}

We denote this coherent configuration by $\mathcal X_G$.
Its intersection numbers are precisely the multiplicities
recorded by the stable $2$-WL coloring. In particular,
the color of a pair $(u,v)$ determines the number of
vertices $w$ satisfying $\chi_G(u,w)=a$ and $\chi_G(w,v)=b$,
for any two colors $a,b$. We now express this information in matrix form. For each
$c\in C_G$, let $A_c^G$ be the indicator matrix of $R_c^G$,
that is,
\[
    (A_c^G)_{uv}
    =
    \begin{cases}
        1,&\chi_G(u,v)=c,\\
        0,&\text{otherwise}.
    \end{cases}
\]
When the graph is clear from the context, we write $A_c$
instead of $A_c^G$. We define
\[
    \mathcal A_G
    =
    \operatorname{span}_{\mathbb R}
    \{A_c:c\in C_G\}.
\]

A \emph{real coherent algebra} on a finite set $V$ is a
real matrix subalgebra of $\mathbb R^{V\times V}$ containing
the identity matrix $I$ and the all-ones matrix $J$, and
closed under transposition and the Hadamard product, defined
by $(M\circ N)_{uv}=M_{uv}N_{uv}$.

\begin{proposition}[{\cite{chen-ponomarenko}}]
\label{prop:coherent-algebra-closure}
The space $\mathcal A_G$ is a real coherent algebra.
In particular, $I,J\in\mathcal A_G$, and for every
$M,N\in\mathcal A_G$ and $\lambda,\mu\in\mathbb R$,
$\lambda M+\mu N$, $MN$, $M\circ N$, 
$M^{\mathsf T}$ belong to $\mathcal A_G$. Moreover, its basis matrices satisfy
\begin{equation}
    A_aA_b=\sum_{c\in C_G}p_{ab}^{c}A_c,
    \label{eq:intersection-product}
\end{equation}
as well as $A_c^{\mathsf T}=A_{c^*}$.
\end{proposition}

We call $\mathcal A_G$ the \emph{coherent algebra} of $G$.
By definition, a matrix $M$ belongs to $\mathcal A_G$ if and
only if its entries are constant on each basis relation,
that is,
\[
    \chi_G(u,v)=\chi_G(x,y)
    \quad\Longrightarrow\quad
    M_{uv}=M_{xy}.
\]
Thus membership in $\mathcal A_G$ means that the entry
$M_{uv}$ is determined by the stable $2$-WL color of $(u,v)$.
This observation is central to our approach: rather than
working directly with the refinement procedure, we construct
matrices in $\mathcal A_G$ using its closure properties.

In particular, the adjacency matrix of $G$ belongs to
$\mathcal A_G$, since adjacency is a union of stable color
classes. The same holds for the indicator matrices of
individual input arc colors.

We say that a relation on $V(G)$ is \emph{coherent} if it
is a union of basis relations, or equivalently, if its
indicator matrix belongs to $\mathcal A_G$. Similarly,
a vertex set $U$ is called coherent if it is a union of
fibers. For such a set, its diagonal indicator matrix
\[
    D_U=\operatorname{diag}
    \bigl(\mathbf 1_{u\in U}:u\in V(G)\bigr)
\]
belongs to $\mathcal A_G$. The subalgebra
$D_U\mathcal A_GD_U$, called a \emph{corner} of $\mathcal A_G$,
represents the restriction of its matrices to $U$,
while retaining the colors inherited from $G$.

We next describe how coherent algebras associated with
$2$-WL equivalent graphs are related. An \emph{algebraic
isomorphism} between two coherent configurations is a
bijection between their basis relations preserving all
intersection numbers.

\begin{proposition}[{See~\cite[Section~7.1 and Lemmas~5.1
and~5.3]{mancinska-roberson-varvitsiotis}}]
\label{prop:coherent-transport}
Suppose that $G\equiv_{2\text{-}\mathrm{WL}}H$.
The correspondence $R_c^G\mapsto R_c^H$ is an algebraic
isomorphism between $\mathcal X_G$ and $\mathcal X_H$.
It induces a linear bijection
$\Phi:\mathcal A_G\to\mathcal A_H$ given by
\[
    \Phi\left(\sum_{c\in C_G}m_cA_c^G\right)
    =
    \sum_{c\in C_G}m_cA_c^H.
\]
The map $\Phi$ preserves ordinary multiplication, Hadamard
multiplication, transposition, the identity, and the
all-ones matrix. More precisely, for every
$M,N\in\mathcal A_G$,
\[
\begin{aligned}
    \Phi(MN)&=\Phi(M)\Phi(N),\\
    \Phi(M\circ N)&=\Phi(M)\circ\Phi(N),\\
    \Phi(M^{\mathsf T})&=\Phi(M)^{\mathsf T},\\
    \Phi(I)&=I,\qquad \Phi(J)=J.
\end{aligned}
\]
Furthermore, $M$ and $\Phi(M)$ have the same trace and
characteristic polynomial. In particular, if $M$ is
symmetric, then $\Phi(M)$ is symmetric, has the same rank
as $M$, and
\[
    M\succeq0
    \quad\Longleftrightarrow\quad
    \Phi(M)\succeq0.
\]
\end{proposition}

Throughout the paper, we refer to $\Phi(M)$ as the
\emph{transport} of $M$ from $G$ to $H$.
By construction, for any two pairs $(u,v)\in V(G)^2$
and $(x,y)\in V(H)^2$ with $\chi_G(u,v)=\chi_H(x,y)$,
we have
\[
    M_{uv}=\Phi(M)_{xy}.
\]

The distinction between an algebraic isomorphism and a
graph isomorphism is crucial. While $2$-WL equivalence
provides a correspondence between basis relations, it does
not necessarily provide a correspondence between individual
vertices. Our goal will be to construct a bijection
$f:V(G)\to V(H)$ realizing this correspondence, namely,
\[
    \chi_H(f(u),f(v))=\chi_G(u,v)
    \qquad\text{for all }u,v\in V(G).
\]
Since the stable colors refine the initial colors, such a
bijection is necessarily a color-preserving graph isomorphism.

\subsection{Graph-theoretic preliminaries}
\label{sec:graph-preliminaries}

For a graph $G$ and a set $X\subseteq V(G)$, we write
$G[X]$ for the subgraph induced by $X$ and $G-X$ for the
subgraph induced by $V(G)\setminus X$. The neighborhood
of $X$ is defined as
\[
    N_G(X)=
    \{v\in V(G)\setminus X:
        \exists u\in X,\ \{u,v\}\in E(G)\}.
\]
A graph $G$ is $k$-connected if it has at least $k+1$
vertices and $G-X$ is connected for every set
$X\subseteq V(G)$ of size less than $k$.
In particular, if $G$ is $k$-connected and $S$ is a set
of at least $k$ vertices, then every connected component
$C$ of $G-S$ satisfies $|N_G(V(C))|\geq k$.

A graph $H$ is a \emph{minor} of $G$ if it can be obtained
from $G$ by deleting vertices, deleting edges, and
contracting edges. Equivalently, there is a family
$\{B_v:v\in V(H)\}$ of pairwise disjoint nonempty connected
vertex sets of $G$ such that, for every edge $\{u,v\}$
of $H$, there is an edge of $G$ between $B_u$ and $B_v$.
The sets $B_v$ are called \emph{branch sets}.
A class of graphs is \emph{minor-closed} if it contains
every minor of each of its members.

A \emph{planar embedding} of a graph represents its vertices by distinct points on the sphere and its edges by simple curves joining their endpoints, such that two distinct edges intersect only at common endpoints and no vertex lies in the interior of an edge. A graph is \emph{planar} if it admits such an embedding. We often identify an embedded graph with its geometric realization. The connected components of the complement of this realization are called its \emph{faces}.

We recall the following classical characterization
of planar graphs.

\begin{proposition}[Kuratowski--Wagner;
    {\cite[Theorem~4.4.6]{diestel}}]
\label{prop:kuratowski-wagner}
A graph is planar if and only if it contains neither
$K_5$ nor $K_{3,3}$ as a minor.
\end{proposition}

In particular, the class of planar graphs is minor-closed.
We will repeatedly use the exclusion of $K_{3,3}$ minors
to derive restrictions on how connected subgraphs can
attach to a given set of vertices.

We next recall some properties of planar embeddings.
A cycle is called \emph{facial} in a given embedding if
it is the boundary of a face.

\begin{proposition}[{\cite[Propositions~4.2.6 and~4.2.7]
    {diestel}}]
\label{prop:facial-cycles}
Let $G$ be a planar graph.
\begin{enumerate}
    \item If $G$ is $2$-connected, the boundary of every
    face of any planar embedding of $G$ is a cycle.

    \item If $G$ is $3$-connected, its facial cycles are
    precisely its induced cycles $C$ such that
    $G-V(C)$ is connected.
\end{enumerate}
\end{proposition}

Thus, although facial cycles are defined with respect to
an embedding, in a $3$-connected planar graph they are
determined by the abstract graph itself. More generally,
the entire embedding is determined up to equivalence.

\begin{proposition}[Whitney; {\cite[Theorem~4.3.2]{diestel}}]
\label{prop:whitney}
Every $3$-connected planar graph has a unique embedding
on the sphere up to homeomorphism.
\end{proposition}

We will also use the following consequence of the Jordan
curve theorem. Every embedded cycle separates the sphere
into two regions, each having the cycle as its boundary.

\begin{proposition}[{See \cite[Lemma~4.1.2(ii)]{diestel}}]
\label{prop:alternating-paths}
Let $C$ be a cycle in a planar embedding of a graph $G$,
and let $a,b,c,d$ be four distinct vertices appearing in
this cyclic order along $C$.
Let $P$ be an $a$--$c$ path and $Q$ a $b$--$d$ path,
both having their internal vertices outside $C$.
If the interiors of $P$ and $Q$ lie on the same side
of $C$, then $P$ and $Q$ intersect.
\end{proposition}

In particular, two vertex-disjoint paths contained on
the same side of a cycle cannot connect alternating
pairs of boundary vertices.

Finally, we recall Euler's formula and a standard
consequence for bipartite planar graphs.

\begin{proposition}[Euler's formula;
    {\cite[Theorem~4.2.9]{diestel}}]
\label{prop:euler}
Let $G$ be a nonempty connected graph embedded on the
sphere, with $n$ vertices, $m$ edges, and $f$ faces.
Then
\[
    n-m+f=2.
\]
\end{proposition}

\begin{proposition}[{\cite[Section~4.2]{diestel}}]
\label{prop:bipartite-planar}
Every simple bipartite planar graph with $n\geq 3$
vertices has at most $2n-4$ edges.
\end{proposition}

Throughout the paper, whenever we fix a planar embedding
of a graph $G$ and consider a subgraph $K$ of $G$, the
embedding of $K$ is the one inherited from $G$, unless
otherwise specified. In particular, every connected
component of $G-V(K)$ lies entirely within a single face
of $K$, and its neighbors in $K$ belong to the boundary
of that face.

\section{Reduction to 3-connected planar graphs}
\label{sec:reduction}

\subsection{Reduction to colored 3-connected graphs}
\label{sec:reduction-3-connected}

A fundamental property of the Weisfeiler--Leman algorithm is
its ability to detect the decomposition of a graph into
its connected, 2-connected, and 3-connected components.
Kiefer and Neuen~\cite{kn-decompose} showed that already
$2$-WL detects the separators needed for this decomposition.

The main difficulty in reducing graph identification to
the identification of 3-connected graphs is that the
isomorphism types of the individual components do not
suffice to determine the original graph. One must also
recover how these components are attached to each other.
This additional information can be encoded by vertex and
arc colors. In particular, when a part of the graph attached
to a separating pair $\{u,v\}$ is replaced by an edge,
its structure can be encoded in the colors of the arcs
$(u,v)$ and $(v,u)$.

Moreover, the 3-connected components obtained through this
decomposition are not necessarily subgraphs of the original
graph, but they are minors. Hence, for a minor-closed graph
class, the underlying graphs of the resulting colored
components still belong to the class.

To state the reduction, we need a class-wide notion of
orbit determination. We say that $k$-WL \emph{determines
vertex orbits on a class of colored graphs} $\mathcal H$
if, for every $G,H\in\mathcal H$ and every pair of vertices
$u\in V(G)$ and $v\in V(H)$, the equality
\[
    \chi_{k,G}(u,\ldots,u)
    =
    \chi_{k,H}(v,\ldots,v)
\]
implies that there exists a color-preserving isomorphism
$f:G\to H$ such that $f(u)=v$.
For $G=H$, this reduces to the notion of orbit determination
introduced in \Cref{sec:preliminaries-wl}.

We use the following reduction result, in its formulation
for graph identification rather than graph distinction
within a class.

\begin{proposition}[Kiefer; {\cite[Lemma~7.38]{thesis}}]
\label{prop:reduction-3-connected}
Let $\mathcal C$ be a minor-closed class of graphs and let
$k\geq 2$. Suppose that $k$-WL identifies every vertex- and
arc-colored 3-connected graph whose underlying graph
belongs to $\mathcal C$, and determines vertex orbits
on the class of all such colored graphs. Then the Weisfeiler--Leman dimension of $\mathcal C$
is at most $k$.
\end{proposition}

Since the class of planar graphs is minor-closed,
\Cref{prop:reduction-3-connected} reduces our main
result to the following statement.

\begin{theorem}
\label{thm:colored-3-connected}
Let $G$ be a vertex- and arc-colored 3-connected planar
graph, and let $H$ be an arbitrary vertex- and arc-colored
graph over the same color alphabets.
Suppose that $G\equiv_{2\text{-}\mathrm{WL}}H$.
Then, for every $u\in V(G)$ and $v\in V(H)$ satisfying $ \chi_G(u,u)=\chi_H(v,v),$ there exists a color-preserving isomorphism
$f:G\to H$ such that $f(u)=v$.
\end{theorem}

\Cref{thm:colored-3-connected} simultaneously
establishes the two requirements of the reduction.
Indeed, any two $2$-WL equivalent graphs have the same
multiset of diagonal colors, so identification follows
by choosing two vertices with the same diagonal color.
Furthermore, two graphs sharing a stable $2$-WL color
are necessarily $2$-WL equivalent
\cite[Lemma~3.4]{thesis}.
Thus the theorem also implies orbit determination on
the class of colored 3-connected planar graphs.

Notice that no planarity assumption is made on $H$.
This is essential, since our goal is to identify planar
graphs among all graphs, not merely to distinguish
non-isomorphic planar graphs from one another.

The remainder of the proof is devoted to establishing
\Cref{thm:colored-3-connected}.
Our starting point is the  classification of
stable $2$-WL colorings of 3-connected planar graphs
due to Kiefer and Neuen~\cite{kn}.

\subsection{The classification of Kiefer and Neuen}
\label{sec:classification}

Our proof relies on the classification of edge colors
in 3-connected planar graphs established by Kiefer and
Neuen~\cite{kn}. We introduce their classification using
the terminology and notation of the previous section.

Let $G$ be a vertex- and arc-colored 3-connected planar
graph, and let $\chi_G$ be its stable $2$-WL coloring.
We denote by
\[
    C_E(G)=\{\chi_G(u,v):\{u,v\}\in E(G)\}
\]
the set of stable colors occurring on arcs of $G$.
For each $c\in C_E(G)$, we define the graph $G[c]$ by
\begin{align*}
    E(G[c])
    &=
    \{\{u,v\}\in E(G):
        \chi_G(u,v)\in\{c,c^*\}\},\\
    V(G[c])
    &=
    \bigcup_{e\in E(G[c])}e,
\end{align*}
where $c^*$ denotes the transpose color of $c$.

We call $G[c]$ the \emph{skeleton} associated with $c$.
Notice that $G[c]=G[c^*]$ and that $G[c]$ is not
necessarily an induced subgraph of $G$. Indeed, two
vertices of $G[c]$ may be adjacent in $G$ through
an edge belonging to a different color class.

Recall from \Cref{sec:coherent} that every basis
relation is contained in the Cartesian product of two
fibers. Hence, the vertex set of $G[c]$ consists of
either one or two fibers of $\mathcal X_G$.
Following Kiefer and Neuen, we say that $G[c]$ is
\emph{unicolored} in the former case and
\emph{bicolored} in the latter case.

The adjacency relation of $G[c]$ is coherent, and the
degree of a vertex in $G[c]$ is determined by its
diagonal color. Consequently, every unicolored skeleton
is regular, whereas every bicolored skeleton is
bipartite and biregular, with its two fibers forming
the bipartition.

\paragraph{Types of edge colors.}

Kiefer and Neuen distinguish three types of edge colors
according to the number of faces of the connected
components of their associated skeletons.

For a connected graph $K$, let
\[
    \mu(K)=|E(K)|-|V(K)|+1
\]
denote its \emph{cyclomatic number}.
By Euler's formula, if $K$ is planar, then $\mu(K)+1$
is the number of faces in any embedding of $K$ on
the sphere.

Since $\chi_G$ is stable, all connected components of
$G[c]$ have the same number of vertices and the same
degree multiset~\cite[Section~4.1]{kn}. In particular,
they have the same cyclomatic number.

Following~\cite{kn}, we say that an edge color
$c\in C_E(G)$ is of:
\begin{itemize}
    \item \emph{Type I}, if $\mu(K)=0$ for every
    connected component $K$ of $G[c]$;

    \item \emph{Type II}, if $\mu(K)=1$ for every
    connected component $K$ of $G[c]$;

    \item \emph{Type III}, if $\mu(K)\geq 2$ for every
    connected component $K$ of $G[c]$.
\end{itemize}

Although this definition only concerns the cyclomatic
number of the connected components, the regularity
imposed by $2$-WL restricts the possible skeletons
considerably.

\begin{proposition}[{\cite[Section~4.1]{kn}}]
\label{prop:types-I-II}
Let $c\in C_E(G)$.
\begin{enumerate}
    \item If $c$ is of Type I, then $G[c]$ is a
    disjoint union of isomorphic stars.

    \item If $c$ is of Type II, then $G[c]$ is a
    disjoint union of cycles of the same length.
    Moreover, one of the following holds:
    \begin{enumerate}
        \item $G[c]$ is unicolored and $c=c^*$;

        \item $G[c]$ is unicolored and the arcs of
        color $c$ define a consistent orientation
        of each cycle;

        \item $G[c]$ is bicolored, with its two
        fibers alternating along each cycle.
    \end{enumerate}
\end{enumerate}
\end{proposition}

For colors of Type III, the 3-connectivity of the
ambient graph imposes additional restrictions.
In particular, their associated skeletons are
necessarily connected.

\begin{proposition}[{\cite[Lemma~12]{kn}}]
\label{prop:type-III-connected}
If $c\in C_E(G)$ is of Type III, then $G[c]$ is
connected. Moreover, for any two colors $c,d\in C_E(G)$
of Type III,
\[
    V(G[c])\cap V(G[d])\neq\emptyset.
\]
\end{proposition}

\paragraph{Skeletons of Type III.}

To describe the possible skeletons associated with
colors of Type III, we first introduce a generalization
of the usual subdivision operation.

For a graph $Q$ and an integer $s\geq 1$, the
\emph{$s$-subdivision} of $Q$, denoted by $Q^{(s)}$,
is obtained by replacing each edge $\{u,v\}$ of $Q$
with $s$ internally vertex-disjoint paths of length
two between $u$ and $v$. All internal vertices
introduced for distinct edges are distinct.

Thus, $Q^{(1)}$ is obtained by subdividing every edge
of $Q$ exactly once, whereas in $Q^{(2)}$ every edge
is replaced by two paths of length two.
We refer to the vertices inherited from $Q$ as
\emph{original vertices} and to the newly introduced
vertices as \emph{subdivision vertices}.

We denote by $\mathcal P$ the family consisting of
the graphs of the five Platonic solids:
the tetrahedron, the cube, the octahedron, the
dodecahedron, and the icosahedron.
Let $\mathcal R$ consist of the graphs of the
cuboctahedron and the icosidodecahedron.
Finally, let $\mathcal D$ consist of the graphs of
the cube, the rhombic dodecahedron, and the rhombic
triacontahedron.

The following proposition gives the complete list of
possible skeletons associated with colors of Type III.

\begin{proposition}[Kiefer and Neuen;
    {\cite[Theorem~13]{kn}}]
\label{prop:classification-type-III}
Let $G$ be a vertex- and arc-colored 3-connected
planar graph, and let $c\in C_E(G)$ be of Type III.
Then one of the following holds:
\begin{enumerate}
    \item $G[c]$ is bicolored and isomorphic to
    $K_{2,m}$ for some $m\geq 3$.

    \item $G[c]$ is bicolored and isomorphic to
    $C_m^{(2)}$ for some $m\geq 3$.

    \item $G[c]$ is bicolored and isomorphic to
    a graph in $\mathcal D$.

    \item $G[c]$ is unicolored and isomorphic to
    a graph in $\mathcal P\cup\mathcal R$.

    \item $G[c]$ is bicolored and isomorphic to
    $Q^{(1)}$ for some $Q\in\mathcal P\cup\mathcal R$.

    \item $G[c]$ is bicolored and isomorphic to
    $Q^{(2)}$ for some $Q\in\mathcal P$.
\end{enumerate}
\end{proposition}

We emphasize that the terms unicolored and bicolored
refer to the fibers of the coherent configuration
$\mathcal X_G$ of the ambient graph, rather than to
the coloring obtained by applying $2$-WL to the
skeleton in isolation.

In particular, in the first alternative of
\Cref{prop:classification-type-III}, the two
vertices of degree $m$ form one fiber, and the $m$
vertices of degree two form another.
Similarly, in the second, fifth, and sixth
alternatives, the original vertices form one fiber,
and the subdivision vertices form another.

The cube appears in both $\mathcal P$ and $\mathcal D$,
since it may occur either as a unicolored skeleton
or as a bicolored skeleton.

\paragraph{Types of graphs.}

Following Kiefer and Neuen, we define the type of a
3-connected planar graph according to the maximum
type of its edge colors:
\begin{itemize}
    \item $G$ is of \emph{Type I} if every color
    in $C_E(G)$ is of Type I.

    \item $G$ is of \emph{Type II} if $C_E(G)$
    contains a color of Type II but no color of
    Type III.

    \item $G$ is of \emph{Type III} if $C_E(G)$
    contains a color of Type III.
\end{itemize}

We prove \Cref{thm:colored-3-connected}
separately for these three types of graphs.
The case of graphs of Type I follows from a result
of Kiefer and Neuen and is addressed in the next
subsection for sake of completeness.

For graphs of Type II, we exploit the existence
of a skeleton consisting of disjoint cycles.
For graphs of Type III, we use the six alternatives
of \Cref{prop:classification-type-III}.
In both cases, our objective is to reconstruct
the entire graph from its stable $2$-WL coloring,
using the skeleton as a starting point.

\subsection{Case I: Star skeletons}
\label{sec:case-I}

We first consider graphs of Type I, for which every
edge color induces a disjoint union of isomorphic stars.
This case follows directly from the results of Kiefer
and Neuen~\cite{kn}.

The key observation is that, after coloring all ordered
pairs according to their stable $2$-WL colors, there
exists a vertex whose individualization suffices for
$1$-WL to produce a discrete vertex coloring.
Intuitively, the star-shaped skeletons allow the
individualization of a vertex to propagate to other
vertices through edges of appropriate colors.

As a consequence, Kiefer and Neuen established that
$2$-WL determines not only vertex orbits, but also
pair orbits, for graphs of Type I. We state their
result in our notation.

\begin{proposition}[{\cite[Corollary~10]{kn}}]
\label{prop:case-I}
Let $G$ be a vertex- and arc-colored 3-connected planar
graph of Type I, and let $H$ be an arbitrary vertex-
and arc-colored graph over the same color alphabets.
For every $u,v\in V(G)$ and $u',v'\in V(H)$ satisfying
\[
    \chi_G(u,v)=\chi_H(u',v'),
\]
there exists a color-preserving isomorphism
$f:G\to H$ such that $f(u)=u'$ and $f(v)=v'$.
\end{proposition}

By taking $u=v$ and $u'=v'$, we obtain precisely
the conclusion of \Cref{thm:colored-3-connected}
for graphs of Type I.

It therefore remains to prove \Cref{thm:colored-3-connected} for graphs of Types II and III. We first develop the geometric tools needed for both cases in \Cref{sec:geometric-tools}, and then address Types II and III in \cref{sec:case-II,sec:case-III}, respectively.

\section{Geometric tools}
\label{sec:geometric-tools}

We develop two tools that will be used in the treatment of Types II and III. First, we show how to recover hitting probabilities and construct harmonic representations whose Gram matrices belong to the coherent algebra. We then establish conditions under which such representations allow us to reconstruct the graph from its stable $2$-WL coloring.

\subsection{Hitting probabilities and harmonic embeddings}
\label{sec:harmonic-embeddings}

We begin by relating the stable $2$-WL coloring of a
graph to the behavior of random walks on it.
Our objective is to associate geometric coordinates
with the vertices of a graph in such a way that
information about these coordinates can be recovered
from stable pair colors.

\subsubsection{Hitting probabilities.}

Let $G$ be a finite graph and let $F\subseteq V(G)$
be a nonempty set of vertices.
Consider a simple random walk $(X_t)_{t\geq 0}$ on $G$,
which at each step moves from its current vertex to
a uniformly chosen neighbor. At an isolated vertex,
the walk stays at that vertex. We define the first hitting time of $F$ as
\[
    \tau_F=\inf\{t\geq 0:X_t\in F\}.
\]
For $x\in V(G)$ and $u\in F$, let
\[
    W_F(x,u)
    =
    \mathbb P_x(\tau_F<\infty,\ X_{\tau_F}=u),
\]
where $\mathbb P_x$ denotes the probability measure
of the random walk starting at $x$. Thus $W_F(x,u)$ is the probability that the first
vertex of $F$ visited by a random walk starting at
$x$ is $u$. In particular, if $x\in F$, then
\[
    W_F(x,u)=
    \begin{cases}
        1,&x=u,\\
        0,&x\neq u.
    \end{cases}
\]

If every connected component of $G$ intersects $F$,
then the walk eventually reaches $F$ with probability
one, and therefore
\[
    \sum_{u\in F}W_F(x,u)=1
\]
for every $x\in V(G)$.

We first establish that these probabilities can be
recovered from stable $2$-WL colors under suitable
assumptions on the possible target sets $F$.

Importantly, we do not require each target set to be
coherent, in the sense of \Cref{sec:coherent}.
Instead, we consider a coherent vertex set $S$ and a
partition of $S$ such that the equivalence relation
defined by this partition is coherent.
The individual classes of the partition need not be
unions of fibers.
This allows us to recover simultaneously the hitting
probabilities associated with several different target sets.

Let $G$ be a graph, let $S\subseteq V(G)$ be a
coherent vertex set, and let $\sim$ be a coherent
equivalence relation on $S$.
For each $u\in S$, denote its equivalence class by $[u]$.
We define the associated matrix of hitting probabilities
$W(G,S,\sim)\in\mathbb R^{V(G)\times V(G)}$ by
\[
    W(G,S,\sim)_{xu}=
    \begin{cases}
        W_{[u]}(x,u),&u\in S,\\
        0,&u\notin S.
    \end{cases}
\]
Let $M_\sim$ be the indicator matrix of $\sim$, extended
by zero outside $S\times S$, and let $D_S$ be the
diagonal indicator matrix of $S$.

\begin{lemma}
\label{lem:hitting-probabilities}
The matrix $W=W(G,S,\sim)$ belongs to $\mathcal A_G$.
Moreover, if $G\equiv_{2\text{-}\mathrm{WL}}H$ and
$\Phi:\mathcal A_G\to\mathcal A_H$ is the isomorphism
of \Cref{prop:coherent-transport}, then
\[
    \Phi(W)=W(H,S',\sim'),
\]
where $S'$ and $\sim'$ are the coherent vertex set
and equivalence relation with indicator matrices
$\Phi(D_S)$ and $\Phi(M_\sim)$, respectively.
\end{lemma}

\begin{proof}
Let $T$ be the transition matrix of the simple random
walk on $G$, defined by
\[
    T_{xy}=
    \begin{cases}
        1/\deg_G(x),&\{x,y\}\in E(G),\\
        1,&x=y\text{ and }\deg_G(x)=0,\\
        0,&\text{otherwise}.
    \end{cases}
\]
Since adjacency, equality, and the degree of $x$
are determined by the stable color of $(x,y)$,
we have $T\in\mathcal A_G$.

Let $J$ denote the all-ones matrix indexed by $V(G)$.
Since $S$ and $\sim$ are coherent, we have
$D_S,M_\sim\in\mathcal A_G$.
Moreover, $J\in\mathcal A_G$ by
\Cref{prop:coherent-algebra-closure}.
Observe that
\[
    (JD_S-M_\sim)_{xu}=
    \begin{cases}
        1,&u\in S\text{ and }x\notin[u],\\
        0,&\text{otherwise}.
    \end{cases}
\]

For every integer $t\geq 0$, define the matrix
$W^{(t)}$ by
\[
    W^{(t)}_{xu}=
    \begin{cases}
        \mathbb P_x(\tau_{[u]}\leq t,\
                     X_{\tau_{[u]}}=u),
            &u\in S,\\
        0,&u\notin S.
    \end{cases}
\]
Thus $W^{(t)}$ records the probabilities of first
reaching the corresponding target sets within at
most $t$ steps. We claim that
\begin{align}
    W^{(0)}&=D_S,
    \label{eq:hitting-initial}\\
    W^{(t+1)}
        &=D_S+(JD_S-M_\sim)\circ(TW^{(t)}).
    \label{eq:hitting-recurrence}
\end{align}
Indeed, for $u\in S$, if $x\in[u]$, the random
walk reaches its target set at time zero, and hence
$W^{(t)}_{xu}=\mathbf 1_{x=u}$ for every $t\geq 0$.
Otherwise, conditioning on the first step gives
\[
    W^{(t+1)}_{xu}
    =
    \sum_{y\in V(G)}T_{xy}W^{(t)}_{yu}
    =
    (TW^{(t)})_{xu}.
\]
Since $JD_S-M_\sim$ selects precisely the pairs $(x,u)$
with $u\in S$ and $x\notin[u]$, and all columns
indexed by vertices outside $S$ are zero, the
recurrence follows.

By \Cref{prop:coherent-algebra-closure}
and induction on $t$, we obtain
$W^{(t)}\in\mathcal A_G$ for every $t\geq 0$.
Furthermore,
\[
    W=\lim_{t\to\infty}W^{(t)},
\]
where convergence holds entrywise.
Since $\mathcal A_G$ is a finite-dimensional linear
subspace of $\mathbb R^{V(G)\times V(G)}$, it is
closed under limits. Therefore, $W\in\mathcal A_G$.

For the second assertion, suppose that
$G\equiv_{2\text{-}\mathrm{WL}}H$.
Since $\Phi$ maps basis matrices to basis matrices,
$\Phi(D_S)$ is the diagonal indicator matrix of a
coherent vertex set $S'$.
Similarly, $M'=\Phi(M_\sim)$ is a $\{0,1\}$-matrix.
The identities
\[
\begin{aligned}
    D_SM_\sim D_S&=M_\sim,\\
    M_\sim\circ I&=D_S,\\
    M_\sim^{\mathsf T}&=M_\sim,\\
    M_\sim\circ M_\sim^2&=M_\sim^2
\end{aligned}
\]
express, respectively, that the relation represented
by $M_\sim$ is contained in $S\times S$, is reflexive
on $S$, is symmetric, and is transitive.
Since $\Phi$ preserves these identities,
$M'$ represents a coherent equivalence relation
$\sim'$ on $S'$. Moreover, $\Phi(T)$ is the transition matrix of
the simple random walk on $H$, since corresponding
stable pair colors determine the same adjacency
information and vertex degrees.

Applying $\Phi$ to
\cref{eq:hitting-initial,eq:hitting-recurrence} therefore gives
the corresponding recurrence for the hitting
probabilities associated with $S'$ and $\sim'$
in $H$. Finally, by continuity of $\Phi$, we obtain
\[
    \Phi(W)
    =
    \lim_{t\to\infty}\Phi(W^{(t)})
    =
    W(H,S',\sim'),
\]
as desired.
\end{proof}

The key feature of \Cref{lem:hitting-probabilities}
is that the individual equivalence classes need not be
coherent vertex sets. We will exploit this property
when dealing with skeletons consisting of several
cycles, where the relation of belonging to the same
cycle is coherent, but the individual cycles need
not be coherent.

\subsubsection{Harmonic coordinates.}

We now use hitting probabilities to associate geometric coordinates with the vertices of a graph. Let $G$ be a graph and let $F\subseteq V(G)$ be a nonempty set intersecting every connected component of $G$. Suppose that each vertex $u\in F$ is assigned a point $p_u\in\mathbb R^d$. For every vertex $x\in V(G)$, define
\begin{equation}
    p_x=\sum_{u\in F}W_F(x,u)p_u.
    \label{eq:harmonic-coordinates}
\end{equation}
Thus the position of $x$ is the expected position of the first vertex of $F$ visited by a random walk starting at $x$. Since the hitting probabilities are nonnegative and sum to one, every point $p_x$ belongs to the convex hull of $\{p_u:u\in F\}$.

The assignment in \cref{eq:harmonic-coordinates} extends the prescribed positions on $F$. Moreover, for every $x\notin F$, conditioning on the first step of the random walk yields
\begin{equation}
    p_x=\frac{1}{\deg_G(x)}\sum_{y\in N_G(x)}p_y.
    \label{eq:harmonic-average}
\end{equation}
An assignment of points extending the prescribed positions on $F$ and satisfying \cref{eq:harmonic-average} at every vertex outside $F$ is called a \emph{harmonic extension}. We recall the standard uniqueness property of the discrete Dirichlet problem.

\begin{proposition}[{\cite[Proposition~9.1]{levin-peres}}]
\label{prop:harmonic-uniqueness}
Let $G$ be a graph and let $F\subseteq V(G)$ intersect every connected component of $G$. For any assignment of points $p_u\in\mathbb R^d$ to the vertices $u\in F$, there exists a unique harmonic extension to $V(G)$, given by \cref{eq:harmonic-coordinates}.
\end{proposition}

\subsubsection{Harmonic extension of Gram matrices.}

Given an assignment of points $p_x\in\mathbb R^d$ to the vertices of $G$, its \emph{Gram matrix} is the matrix $P\in\mathbb R^{V(G)\times V(G)}$ defined by $P_{xy}=\langle p_x,p_y\rangle$. Our objective is to construct assignments whose Gram matrices belong to $\mathcal A_G$, so that the scalar product $\langle p_x,p_y\rangle$ is determined by the stable color of $(x,y)$. The following lemma shows that this property is preserved by harmonic extension from a coherent vertex set.

For a vertex set $F$, we also write $W_F$ for the matrix of hitting probabilities, extended by zero on columns indexed by vertices outside $F$.

\begin{lemma}
\label{lem:harmonic-gram}
Let $G$ be a graph and let $S\subseteq V(G)$ be a coherent vertex set intersecting every connected component of $G$. Suppose that each $u\in S$ is assigned a point $p_u\in\mathbb R^d$ and that the Gram matrix $P_S$ of these points, extended by zero outside $S\times S$, belongs to $\mathcal A_G$. Then the Gram matrix $P$ of their harmonic extension belongs to $\mathcal A_G$ and has rank at most $d$.
\end{lemma}

\begin{proof}
By \Cref{lem:hitting-probabilities}, applied to the equivalence relation on $S$ consisting of a single class, we have $W_S\in\mathcal A_G$. By \cref{eq:harmonic-coordinates} and bilinearity of the scalar product,
\[
    \langle p_x,p_y\rangle
    =
    \sum_{u,v\in S}W_S(x,u)W_S(y,v)
    \langle p_u,p_v\rangle.
\]
In matrix notation, this gives
\begin{equation}
    P=W_SP_SW_S^{\mathsf T}.
    \label{eq:harmonic-gram}
\end{equation}
Since $W_S,P_S\in\mathcal A_G$, the closure properties of the coherent algebra imply $P\in\mathcal A_G$. Finally, $P$ is the Gram matrix of a family of vectors in $\mathbb R^d$, and hence $\operatorname{rank}(P)\leq d$.
\end{proof}

\Cref{lem:harmonic-gram} reduces the construction of a Gram matrix in $\mathcal A_G$ to the construction of such a matrix on a coherent subset of vertices. We will typically choose this subset to be the vertex set of a skeleton, whose geometry provides the initial coordinates.

\subsubsection{Planarity and harmonic embeddings.}

The preceding construction applies to arbitrary graphs. For planar graphs, harmonic coordinates enjoy additional properties that allow us to distinguish individual vertices. We use Tutte's embedding theorem~\cite{tutte-original} in its formulation with positive, possibly non-symmetric weights~\cite{tutte}.

\begin{proposition}[Tutte; {\cite[Theorem~4.1]{tutte}}]
\label{prop:tutte}
Let $G$ be a 3-connected plane graph whose outer face is bounded by a cycle $F$. Assign the vertices of $F$ to the vertices of a strictly convex polygon, respecting their cyclic order. Suppose that each remaining vertex $x$ is assigned a point $p_x\in\mathbb R^2$ satisfying
\[
    p_x=\sum_{y\in N_G(x)}\lambda_{xy}p_y,
    \qquad
    \sum_{y\in N_G(x)}\lambda_{xy}=1,
\]
where $\lambda_{xy}>0$ for every $y\in N_G(x)$. Then the straight-line drawing determined by these positions is a planar embedding of $G$.
\end{proposition}

We need a slightly more general formulation, since the cycles that we use as boundaries are not necessarily facial cycles of the ambient graph, and the subgraph lying on one side of such a cycle need not be 3-connected.

\begin{lemma}
\label{lem:tutte-disk}
Let $G$ be a 3-connected planar graph with a fixed embedding on the sphere, let $F$ be a cycle of $G$, and let $D$ be the subgraph of $G$ contained in the closure of one of the two regions bounded by $F$. Assign the vertices of $F$ to the vertices of a strictly convex polygon in $\mathbb R^2$, respecting their cyclic order. Then the harmonic extension of these positions to $D$ determines a straight-line planar embedding of $D$.
\end{lemma}

\begin{proof}
Write $F=(u_0,\ldots,u_{m-1})$, with indices taken modulo $m$. We augment $D$ by adding a new cycle $F'=(u'_0,\ldots,u'_{m-1})$ outside $F$ and the edges $\{u_i,u'_i\}$ for every $i$. Denote the resulting plane graph by $\widehat D$. The subgraph consisting of $F$, $F'$, and the edges joining corresponding vertices is a prism, and is therefore 3-connected.

We claim that $\widehat D$ is 3-connected. Let $Z\subseteq V(\widehat D)$ contain at most two vertices. The surviving vertices of the prism belong to a single connected component of $\widehat D-Z$. Since $G$ is 3-connected, every surviving vertex of $D$ outside $F$ can reach a surviving vertex of $F$ by a path avoiding $Z\cap V(G)$. Taking such a path up to its first vertex in $F$ gives a path entirely contained in $D-Z$. Consequently, every vertex of $\widehat D-Z$ can reach the surviving part of the prism, proving the claim.

Assign the vertices of $F'$ to a larger homothetic copy of the polygon determined by $F$, with the center of the homothety strictly inside the polygon. For each $i$, the point $p_{u_i}$ lies strictly inside the triangle with vertices $p_{u_{i-1}}$, $p_{u_{i+1}}$, and $p_{u'_i}$. Indeed, the ray from $p_{u_i}$ towards the center of the homothety lies strictly inside the angle formed by the two incident polygon edges, whereas $p_{u'_i}$ lies on the opposite ray.

It follows that $p_{u_i}$ can be expressed as a convex combination of the positions of all its neighbors in $\widehat D$, with strictly positive coefficients: assign sufficiently small positive coefficients to neighbors other than the three specified above and adjust the remaining three coefficients. Every vertex of $D$ outside $F$ already satisfies the harmonic equation, and its neighborhood is unchanged in $\widehat D$.

Thus all vertices of $\widehat D$ outside its outer face $F'$ satisfy the hypotheses of \Cref{prop:tutte}. The resulting straight-line drawing is a planar embedding of $\widehat D$, whose restriction to $D$ proves the claim.
\end{proof}

In particular, harmonic coordinates distinguish all vertices lying on the same side of a cycle whose vertices are placed on a strictly convex polygon. We will also use the following variant in dimension three. Suppose that the vertices of the boundary cycle are assigned points in $\mathbb R^3$ and that an affine map from $\mathbb R^3$ to $\mathbb R^2$ sends these points to the vertices of a strictly convex polygon in their cyclic order. Since affine maps commute with convex combinations, the images of the harmonic coordinates under this map form a harmonic embedding of the corresponding disk. In particular, the original harmonic coordinates are distinct for all vertices in that disk.

\subsubsection{Separation by supports.}

Although Tutte's theorem guarantees injectivity within each disk, vertices belonging to different disks may receive the same positions. To address this issue, we examine the supports of their hitting distributions.

Let $G$ be a graph and let $S\subseteq V(G)$ intersect every connected component of $G$. For each vertex $x$, define $\operatorname{supp}_S(x)=\{u\in S:W_S(x,u)>0\}$. If $x\in S$, then $\operatorname{supp}_S(x)=\{x\}$. Otherwise, its support is determined by the connected component of $G-S$ containing $x$.

\begin{lemma}
\label{lem:hitting-supports}
Let $C$ be a connected component of $G-S$. For every $x\in V(C)$, we have $\operatorname{supp}_S(x)=N_G(V(C))$.
\end{lemma}

\begin{proof}
For every $u\in S$, we have $W_S(x,u)>0$ if and only if there exists a path from $x$ to $u$ whose internal vertices belong to $V(C)$. Since $C$ is connected, this is equivalent to $u\in N_G(V(C))$.
\end{proof}

For 3-connected planar graphs, the exclusion of $K_{3,3}$ minors restricts the possible coincidences between the neighborhoods of components of $G-S$. A related observation is used by Kiefer and Neuen in their treatment of directed cycle skeletons~\cite{kn-full}. We state and prove the following formulation for arbitrary vertex sets $S$.

\begin{lemma}
\label{lem:equal-supports}
Let $G$ be a 3-connected planar graph and let $S\subseteq V(G)$ with $|S|\geq 3$. Suppose that $C_1$ and $C_2$ are distinct connected components of $G-S$ satisfying $N_G(V(C_1))=N_G(V(C_2))=T$. Then $T=S$ and $G-S$ has exactly two connected components.
\end{lemma}

\begin{proof}
By 3-connectivity, $|T|\geq 3$. Suppose first that $T\neq S$, and let $C_3$ be the connected component of $G-T$ containing some vertex $z\in S\setminus T$. Since $C_1$ and $C_2$ have neighborhood exactly $T$, they are also connected components of $G-T$. In particular, $C_3$ is disjoint from both of them. Again by 3-connectivity, $C_3$ has at least three distinct neighbors $a,b,c$ in $T$. Contracting each of $C_1$, $C_2$, and $C_3$ to a single vertex gives a minor containing $K_{3,3}$, with the other part formed by $a,b,c$, contradicting planarity. Hence $T=S$.

If $G-S$ contains a third connected component $C_3$, then $C_3$ has at least three neighbors in $S$. Since both $C_1$ and $C_2$ have neighborhood $S$, contracting these three components again produces a minor containing $K_{3,3}$, a contradiction.
\end{proof}

We can now formulate a criterion ensuring that the rows of a hitting probability matrix are distinct.

\begin{lemma}
\label{lem:support-separation}
Let $G$ be a 3-connected planar graph with a fixed embedding on the sphere, and let $K$ be a connected subgraph of $G$ with vertex set $S$. Suppose that every face of $K$ is bounded by a cycle omitting at least one vertex of $S$. Then the rows of $W_S$ are pairwise distinct.

Moreover, for any integer $d\geq 1$, let $(p_u)_{u\in S}$ be an assignment of points in $\mathbb R^d$, extended harmonically to $V(G)$. For any two distinct vertices $x,y\in V(G)$, if the family $(p_u)_{u\in\operatorname{supp}_S(x)\cup\operatorname{supp}_S(y)}$ is affinely independent, then $p_x\neq p_y$.
\end{lemma}

\begin{proof}
For every $x\in S$, the row indexed by $x$ is the indicator vector of $\{x\}$. In contrast, every vertex outside $S$ has at least three vertices in its support, by 3-connectivity and \Cref{lem:hitting-supports}. Thus the rows corresponding to vertices of $S$ are distinct from each other and from those corresponding to vertices outside $S$.

Consider two distinct vertices $x,y$ outside $S$. If they belong to the same connected component $C$ of $G-S$, then $C$ lies within a face of $K$ whose boundary is a cycle $F$. Assign the vertices of $F$ to the vertices of a strictly convex polygon in their cyclic order. For every vertex of $C$, the hitting distribution on $S$ is supported on $V(F)$ and coincides there with its hitting distribution on $V(F)$. By \Cref{lem:tutte-disk}, the corresponding harmonic coordinates of $x$ and $y$ are distinct, and hence their hitting distributions on $S$ are distinct as well.

If $x$ and $y$ belong to distinct connected components of $G-S$ and their rows in $W_S$ coincide, then their supports coincide. By \Cref{lem:hitting-supports,lem:equal-supports}, their common support must be the whole set $S$. However, every component of $G-S$ lies within a face of $K$, and its neighbors in $S$ belong to the boundary of that face, which omits at least one vertex of $S$. This is a contradiction.

For the second assertion, suppose that $p_x=p_y$. By the definition of harmonic coordinates and the fact that both hitting distributions sum to one,
\[
    \sum_{u\in S}(W_S(x,u)-W_S(y,u))p_u=0,
    \qquad
    \sum_{u\in S}(W_S(x,u)-W_S(y,u))=0.
\]
Only vertices in $\operatorname{supp}_S(x)\cup\operatorname{supp}_S(y)$ can have nonzero coefficients in these equalities. The assumed affine independence therefore implies $W_S(x,u)=W_S(y,u)$ for every $u\in S$, contradicting the fact that the corresponding rows of $W_S$ are distinct.
\end{proof}

The preceding lemmas provide two complementary ways of establishing injectivity of harmonic coordinates. Within a disk, injectivity follows from Tutte's theorem. To distinguish vertices belonging to different disks, we can instead exploit the supports of their hitting distributions and the affine independence of suitable boundary points.

In the following subsection, we establish how an injective assignment of points whose Gram matrix belongs to the coherent algebra can be used to reconstruct the graph.

\subsection{Geometric reconstruction from coherent Gram matrices}
\label{sec:geometric-reconstruction}

In the preceding subsection, we developed tools for constructing injective representations of graphs by points whose Gram matrices belong to their coherent algebras. We now establish conditions under which such representations allow us to recover the graph itself.

Throughout this subsection, let $G$ and $H$ be vertex- and arc-colored graphs satisfying $G\equiv_{2\text{-}\mathrm{WL}}H$. Write $\chi=\chi_G$ and $\chi'=\chi_H$, and let $\Phi:\mathcal A_G\to\mathcal A_H$ be the algebra isomorphism of \Cref{prop:coherent-transport}.

\subsubsection{Transport of geometric representations.}

We first establish that an injective representation of the vertices of $G$ by points whose Gram matrix belongs to $\mathcal A_G$ gives rise to an injective representation of the vertices of $H$. We formulate this observation for coherent subsets of vertices, since this additional generality will be useful later.

Let $Y\subseteq V(G)$ be a coherent vertex set, and let $Y'\subseteq V(H)$ be its corresponding coherent vertex set, defined by $\Phi(D_Y)=D_{Y'}$. Suppose that each vertex $x\in Y$ is assigned a point $p_x\in\mathbb R^d$. We say that this representation has a \emph{coherent Gram matrix} if its Gram matrix $P$, extended by zero outside $Y\times Y$, belongs to $\mathcal A_G$.

\begin{lemma}
\label{lem:transport-gram}
Let $(p_x)_{x\in Y}$ be a family of pairwise distinct points spanning $\mathbb R^d$ and having a coherent Gram matrix $P$. Then $\Phi(P)$ is the Gram matrix, extended by zero outside $Y'\times Y'$, of a family of pairwise distinct points $(p'_y)_{y\in Y'}$ spanning $\mathbb R^d$. Moreover, whenever $x,z\in Y$ and $x',z'\in Y'$ satisfy $\chi(x,z)=\chi'(x',z')$, we have $\langle p_x,p_z\rangle=\langle p'_{x'},p'_{z'}\rangle$ and $\|p_x-p_z\|=\|p'_{x'}-p'_{z'}\|$.
\end{lemma}

\begin{proof}
Since $P$ is positive semidefinite and has rank $d$, the same holds for $\Phi(P)$ by \Cref{prop:coherent-transport}. Moreover, since $D_YPD_Y=P$, we have $D_{Y'}\Phi(P)D_{Y'}=\Phi(P)$. Thus the restriction $M$ of $\Phi(P)$ to $Y'\times Y'$ is positive semidefinite and has rank $d$. By the spectral theorem, $M$ admits a factorization $M=BB^{\mathsf T}$, where $B\in\mathbb R^{Y'\times d}$ has rank $d$. Taking $p'_y$ to be the row of $B$ indexed by $y$ gives the desired Gram representation, whose points span $\mathbb R^d$.

By the definition of $\Phi$, corresponding stable pair colors determine the same scalar products. Furthermore, the stable color of a pair determines the diagonal colors of its endpoints, and hence the squared norms of the corresponding points. Therefore, the squared distance $\|p_x-p_z\|^2=\|p_x\|^2+\|p_z\|^2-2\langle p_x,p_z\rangle$ is also determined by $\chi(x,z)$, with the same value for pairs of the corresponding color in $H$.

Since equality of vertices is determined by stable pair colors and the points representing $Y$ are pairwise distinct, the points representing $Y'$ must also be pairwise distinct.
\end{proof}

Notice that the preceding lemma does not provide a bijection between $Y$ and $Y'$. It only establishes that corresponding stable pair colors encode the same geometric information in both representations.

We will also use intersection numbers restricted to coherent vertex sets. For any coherent set $U\subseteq V(G)$, stable colors $r,s$, and vertices $x,y\in V(G)$, the number of vertices $z\in U$ satisfying $\chi(x,z)=r$ and $\chi(z,y)=s$ is the entry $(A_rD_UA_s)_{xy}$. Since $A_rD_UA_s\in\mathcal A_G$, this number is determined by $\chi(x,y)$ and is preserved under transport. In particular, all intersection counts restricted to $Y$ are preserved in the corresponding set $Y'$.

\subsubsection{Alignment of labeled rows.}

Suppose that $Y$ is represented by pairwise distinct points $(p_x)_{x\in Y}$ with a coherent Gram matrix. For a vertex $a\in Y$, we label each point $p_x$ by the stable color $\chi(a,x)$. We refer to the resulting labeled point configuration as the \emph{labeled row of $a$}. Thus the labels partition the points according to their stable colors relative to $a$.

The corresponding definition applies to vertices of $Y'$, using the points obtained by transporting the Gram matrix.

Our next objective is to show that, in dimension at most three, equality of stable pair colors suffices to align two labeled rows by an orthogonal transformation. The geometric part of the proof adapts the reconstruction argument of Delle Rose et al.~\cite[Section~3]{cloud}, while retaining the stable pair colors as labels and prescribing the correspondence between two vertices.

\begin{lemma}
\label{lem:row-alignment}
Let $(p_x)_{x\in Y}$ be a family of pairwise distinct points spanning $\mathbb R^d$, where $1\leq d\leq 3$, and having a coherent Gram matrix $P$. Let $(p'_y)_{y\in Y'}$ be a Gram representation of $\Phi(P)$. For every $a,b\in Y$ and $a',b'\in Y'$ satisfying $p_a\neq 0$ and $\chi(a,b)=\chi'(a',b')$, there exist an orthogonal transformation $T$ of $\mathbb R^d$ and a bijection $f:Y\to Y'$ such that $f(a)=a'$, $f(b)=b'$, and, for every $x\in Y$,
\[
    T(p_x)=p'_{f(x)},\qquad
    \chi(a,x)=\chi'(a',f(x)).
\]
\end{lemma}

\begin{proof}
By \Cref{lem:transport-gram}, we have $\|p_a\|=\|p'_{a'}\|>0$. Let $e=p_a/\|p_a\|$ and $e'=p'_{a'}/\|p'_{a'}\|$. For every $x\in Y$, decompose $p_x$ as $p_x=t_xe+q_x$, where $t_x=\langle p_x,e\rangle$ and $q_x$ is orthogonal to $e$. Define $t'_y$ and $q'_y$ analogously for every $y\in Y'$.

The label $\chi(a,x)$ determines both $\|p_x\|$ and $\langle p_a,p_x\rangle$, and hence determines the coordinate $t_x$ and the projected norm $\|q_x\|$. Corresponding labels in the two configurations determine the same values.

Moreover, the restricted intersection numbers associated with $\chi(a,b)$ determine the multiset $\mult{(\chi(a,x),\chi(x,b)):x\in Y}$. Since $\chi(x,b)$ determines $\langle p_x,p_b\rangle$, and since $\langle q_x,q_b\rangle=\langle p_x,p_b\rangle-t_xt_b$, we obtain
\begin{equation}
    \mult{(\chi(a,x),\langle q_x,q_b\rangle):x\in Y}
    =
    \mult{(\chi'(a',y),\langle q'_y,q'_{b'}\rangle):y\in Y'}.
    \label{eq:projected-row-histograms}
\end{equation}
In particular, for each row label, the two configurations have the same multiset of scalar products with the projected vector corresponding to $b$ and $b'$, respectively.

We first consider the case where $q_b\neq 0$. Since $\chi(a,b)=\chi'(a',b')$, we have $\|q_b\|=\|q'_{b'}\|$. By applying an orthogonal transformation to the second configuration, we may assume that $e=e'$ and $q_b=q'_{b'}$. Thus $p_a=p'_{a'}$ and $p_b=p'_{b'}$, and both projected configurations lie in the same subspace $e^\perp$.

Suppose first that every projected vector $q_x$ is collinear with $q_b$. This property is determined by the data in \cref{eq:projected-row-histograms}, since collinearity is equivalent to $|\langle q_x,q_b\rangle|=\|q_x\|\|q_b\|$. Consequently, every projected vector $q'_y$ is also collinear with $q_b$. In this case, the scalar product with $q_b$ determines the projected vector uniquely. Since the row label determines the coordinate along $e$, the equality in \cref{eq:projected-row-histograms} implies that the two labeled configurations coincide.

Suppose now that some projected vector is not collinear with $q_b$. Since $d\leq 3$, the subspace $e^\perp$ is two-dimensional. Choose a vertex $v\in Y$ such that the smaller angle $\theta$ between $q_b$ and $q_v$ is minimum among all angles strictly between $0$ and $\pi$ formed by $q_b$ and a nonzero projected vector.

By the restricted intersection numbers associated with $\chi(a,b)$, there exists $v'\in Y'$ satisfying $\chi'(a',v')=\chi(a,v)$ and $\chi'(v',b')=\chi(v,b)$. These equalities imply that $\|q'_{v'}\|=\|q_v\|$ and $\langle q'_{v'},q_b\rangle=\langle q_v,q_b\rangle$. Hence $q'_{v'}$ is either equal to $q_v$ or is its reflection across the line spanned by $q_b$. Applying this reflection in $e^\perp$, if necessary, we may assume that $q'_{v'}=q_v$, without changing the already aligned vectors $p_a$ and $p_b$.

We may now apply the argument leading to \cref{eq:projected-row-histograms} to the pairs $(a,v)$ and $(a',v')$. Thus, for every row label, the multisets of scalar products of the projected vectors with $q_v$ also coincide.

We show that these two multisets of scalar products, together with the row labels and projected norms, uniquely determine the labeled configurations. Choose angular coordinates in $e^\perp$ such that $q_b$ has angle zero and $q_v$ has angle $\theta$. Fix a row label $\gamma$ whose corresponding projected norm is positive. All projected vectors having this label lie on a common circle centered at the origin.

For every angle $\varphi\in\mathbb R/(2\pi\mathbb Z)$, let $\delta(\varphi)$ be the difference between the number of points of label $\gamma$ having projected angle $\varphi$ in the first configuration and the corresponding number in the second configuration. Since scalar products with $q_b$ distinguish angles up to reflection across the line spanned by $q_b$, the equality in \cref{eq:projected-row-histograms} implies $\delta(-\varphi)=-\delta(\varphi)$. Similarly, the equality of the multisets of scalar products with $q_v$ implies $\delta(2\theta-\varphi)=-\delta(\varphi)$.

Combining these two identities gives
\begin{equation}
    \delta(\varphi+2\theta)=\delta(\varphi)
    \qquad\text{for every }\varphi.
    \label{eq:angular-periodicity}
\end{equation}

By the minimality of $\theta$, no nonzero projected vector of the first configuration has an angle strictly between $0$ and $\theta$. The same holds for the second configuration, since the angle with $q_b$ is determined by the projected norm and the scalar product with $q_b$. Consequently, $\delta(\varphi)=0$ for every $\varphi\in(0,\theta)$. The reflection identities also imply $\delta(0)=\delta(\theta)=0$. Reflecting the interval $[0,\theta]$ across the line of angle $\theta$ gives $\delta(\varphi)=0$ throughout $[\theta,2\theta]$.

By \cref{eq:angular-periodicity}, the function $\delta$ is zero on every translate of $[0,2\theta]$ by an integer multiple of $2\theta$. These intervals cover the real line, and hence $\delta$ is identically zero. Therefore, the projected vectors of label $\gamma$ coincide in both configurations, including their multiplicities.

This argument applies to every row label with positive projected norm. Points with projected norm zero are already determined by their coordinate along $e$, which is determined by their row label. We conclude that the two labeled configurations coincide.

It remains to consider the case $q_b=0$. If some $v\in Y$ satisfies $q_v\neq 0$, choose $v'\in Y'$ with $\chi'(a',v')=\chi(a,v)$ and apply the preceding argument to the pairs $(a,v)$ and $(a',v')$. Since $q_b=q'_{b'}=0$ and $t_b=t'_{b'}$, the resulting alignment also maps $p_b$ to $p'_{b'}$. If every projected vector is zero, then every point is determined uniquely by its coordinate along $e$. The multiplicities of the row labels, which are preserved by the intersection numbers associated with $\chi(a,a)$, suffice to align the configurations in this case.

Finally, by \Cref{lem:transport-gram}, the points of both configurations are pairwise distinct. Thus the alignment induces a unique bijection $f:Y\to Y'$ with the stated properties.
\end{proof}

\subsubsection{Stabilizers of labeled rows.}

Given a representation $(p_x)_{x\in Y}$ as above and a vertex $a\in Y$, we define the \emph{stabilizer of the labeled row of $a$}, denoted by $\Stab(a)$, as the group of orthogonal transformations $T$ of $\mathbb R^d$ for which there exists a permutation $\pi$ of $Y$ satisfying $T(p_x)=p_{\pi(x)}$ and $\chi(a,x)=\chi(a,\pi(x))$ for every $x\in Y$.

In particular, every transformation in $\Stab(a)$ fixes $p_a$, since $\chi(a,a)$ is the only diagonal color occurring in the labeled row of $a$. Moreover, each transformation in $\Stab(a)$ maps every class of equally labeled points to itself.

The converse, in the following sense, is an immediate consequence of \Cref{lem:row-alignment}. If $p_a\neq 0$ and $x,y\in Y$ satisfy $\chi(a,x)=\chi(a,y)$, then applying \Cref{lem:row-alignment} to the pairs $(a,x)$ and $(a,y)$ in the same graph gives a transformation $T\in\Stab(a)$ satisfying $T(p_x)=p_y$. Consequently, the classes of equally labeled points in the row of $a$ are precisely the orbits of $\Stab(a)$ acting on the point configuration.

This observation connects the geometric symmetries of a labeled row with the information contained in stable pair colors. In particular, if the stabilizer is trivial, every row label identifies a unique vertex. If the stabilizer consists of the identity and a reflection, every class contains either a single vertex or two vertices whose points are reflections of one another.

\begin{lemma}
\label{lem:small-stabilizer}
Let $(p_x)_{x\in Y}$ be a family of pairwise distinct points spanning $\mathbb R^d$, where $1\leq d\leq 3$, and having a coherent Gram matrix. Suppose that one of the following conditions holds:
\begin{enumerate}
    \item $d\leq 2$;
    \item $d=3$ and there exists a vertex $a\in Y$ with $p_a\neq 0$ such that $\Stab(a)$ is either trivial or consists of the identity and a reflection across a linear plane.
\end{enumerate}
Then, for every $x_0\in Y$ and $x'_0\in Y'$ satisfying $\chi(x_0,x_0)=\chi'(x'_0,x'_0)$, there exists a bijection $f:Y\to Y'$ with $f(x_0)=x'_0$ satisfying $\chi(x,y)=\chi'(f(x),f(y))$ for all $x,y\in Y$.
\end{lemma}

\begin{proof}
We first show that under either condition there exists a vertex $a\in Y$ with $p_a\neq 0$ whose stabilizer is either trivial or consists of the identity and a reflection across a linear hyperplane. If $d=3$, this is precisely our hypothesis. If $d\leq 2$, choose any vertex $a$ with $p_a\neq 0$, which exists since the points span $\mathbb R^d$. By definition, every transformation in $\Stab(a)$ fixes $p_a$. In dimension one, the only orthogonal transformation fixing a nonzero vector is the identity. In dimension two, the only such transformations are the identity and the reflection across the line spanned by that vector. Hence the desired property holds in both cases.

Let $(p'_y)_{y\in Y'}$ be the representation given by \Cref{lem:transport-gram}. Since $\chi(x_0,x_0)=\chi'(x'_0,x'_0)$, the restricted intersection numbers associated with this diagonal color ensure that there exists $a'\in Y'$ satisfying $\chi'(a',x'_0)=\chi(a,x_0)$. By \Cref{lem:row-alignment}, there exists an orthogonal transformation $T$ inducing a bijection $f:Y\to Y'$ such that $f(a)=a'$, $f(x_0)=x'_0$, and $\chi(a,x)=\chi'(a',f(x))$ for every $x\in Y$.

Using $T$ to identify the two point configurations, we may assume that $p_x=p'_{f(x)}$ for every $x\in Y$. It remains to show that $f$ preserves all stable pair colors.

For every stable color $\gamma$, let $L_\gamma=\{z\in Y:\chi(a,z)=\gamma\}$. The restricted intersection numbers associated with $\chi(x,a)$ determine the multiset of colors $\chi(x,z)$ for $z\in L_\gamma$: the multiplicity of a color $r$ is the number of vertices $z\in Y$ satisfying $\chi(x,z)=r$ and $\chi(z,a)=\gamma^*$. Since $f$ preserves the labeled row of $a$, we obtain
\begin{equation}
    \mult{\chi(x,z):z\in L_\gamma}
    =
    \mult{\chi'(f(x),f(z)):z\in L_\gamma}.
    \label{eq:row-class-color-multiset}
\end{equation}

If $\Stab(a)$ is trivial, every nonempty class $L_\gamma$ contains exactly one vertex. Taking $\gamma=\chi(a,y)$ in \cref{eq:row-class-color-multiset} immediately gives $\chi(x,y)=\chi'(f(x),f(y))$.

Suppose now that $\Stab(a)=\{\mathrm{Id},\sigma\}$, where $\sigma$ is the reflection across a linear hyperplane $\Pi$. Let $\pi$ be the permutation of $Y$ induced by $\sigma$. Every nonempty class $L_\gamma$ is either a singleton or a pair $\{y,\pi(y)\}$.

Consider two vertices $x,y\in Y$. If the class containing $y$ is a singleton, then \cref{eq:row-class-color-multiset} directly implies that $\chi(x,y)=\chi'(f(x),f(y))$. If the class containing $x$ is a singleton, the same argument applied to the reversed pair gives the desired equality.

It remains to consider the case where both vertices belong to classes of size two. In particular, neither $p_x$ nor $p_y$ belongs to $\Pi$. Let $n$ be a unit vector orthogonal to $\Pi$. Since $p_{\pi(y)}=p_y-2\langle p_y,n\rangle n$, we have
\[
    \langle p_x,p_y\rangle-\langle p_x,p_{\pi(y)}\rangle
    =2\langle p_x,n\rangle\langle p_y,n\rangle\neq 0.
\]
Thus the scalar products with $p_x$ distinguish the two points in the class containing $y$. By \cref{eq:row-class-color-multiset}, the multiset consisting of the two colors $\chi(x,y)$ and $\chi(x,\pi(y))$ is preserved by $f$. Since each color determines its corresponding scalar product, and the two scalar products are distinct, there is only one possible assignment of these colors to the two points. Consequently, $\chi(x,y)=\chi'(f(x),f(y))$, completing the proof.
\end{proof}

In particular, when $Y=V(G)$, the bijection obtained in \Cref{lem:small-stabilizer} is a color-preserving isomorphism between $G$ and $H$. Moreover, the lemma allows us to prescribe the image of any vertex according to its diagonal color, as required by \Cref{thm:colored-3-connected}.

\subsubsection{Planar configurations with at most two exceptional vertices.}

The preceding lemma applies directly to injective representations in dimension at most two. We now show that it also suffices to have such a representation of a coherent subset containing all but at most two vertices of the graph.

The idea is to first reconstruct all stable pair colors between vertices of this subset and then extend the resulting correspondence to the remaining vertices using the intersection numbers of the ambient graph.

\begin{lemma}
\label{lem:planar-two-exceptions}
Let $Y\subseteq V(G)$ be a coherent vertex set such that $|V(G)\setminus Y|\leq 2$. Suppose that the vertices of $Y$ admit an injective representation by points in $\mathbb R^2$ with a coherent Gram matrix.

Then, for every $x\in V(G)$ and $x'\in V(H)$ satisfying $\chi(x,x)=\chi'(x',x')$, there exists a color-preserving isomorphism $f:G\to H$ such that $f(x)=x'$. Moreover, $f$ preserves all stable pair colors.
\end{lemma}

\begin{proof}
Let $Y'\subseteq V(H)$ be the coherent set corresponding to $Y$, and write $Z=V(G)\setminus Y$ and $Z'=V(H)\setminus Y'$. Since $Y$ and $Y'$ are corresponding unions of fibers, we have $|Y|=|Y'|$ and $|Z|=|Z'|\leq 2$.

By restricting the representation of $Y$ to the linear span of its points, we obtain a representation in dimension at most two. If this dimension is positive, \Cref{lem:small-stabilizer} gives a bijection $f_Y:Y\to Y'$ preserving all stable pair colors on $Y\times Y$. Moreover, the image of any vertex of $Y$ may be prescribed according to its diagonal color. If the dimension is zero, injectivity implies $|Y|\leq 1$, and the same conclusion holds trivially.

Our objective is to extend $f_Y$ to a bijection $f:V(G)\to V(H)$ preserving all stable pair colors. We first show how to extend any such bijection and then explain how to prescribe the image of a vertex of $Z$.

For each vertex $y\in Y$, the intersection numbers associated with $\chi(y,y)$ determine the multiset of colors $\mult{\chi(y,z):z\in Z}$. Since $Z$ is coherent and $f_Y$ preserves diagonal colors, we have
\begin{equation}
    \mult{\chi(y,z):z\in Z}
    =
    \mult{\chi'(f_Y(y),z'):z'\in Z'}.
    \label{eq:exceptional-vertex-color-multisets}
\end{equation}

If $Z$ is empty, there is nothing to prove. If $Z$ contains exactly one vertex, then the unique bijection from $Z$ to $Z'$ preserves its diagonal color, and \cref{eq:exceptional-vertex-color-multisets} ensures that it also preserves all colors between $Y$ and $Z$, as well as their transposes.

Suppose henceforth that $Z=\{z_1,z_2\}$. We distinguish two cases according to whether some vertex of $Y$ has different stable colors to $z_1$ and $z_2$.

Suppose first that there exists $y_0\in Y$ such that $\chi(y_0,z_1)\neq\chi(y_0,z_2)$. By \cref{eq:exceptional-vertex-color-multisets}, there is a unique bijection $f_Z:Z\to Z'$ satisfying $\chi'(f_Y(y_0),f_Z(z))=\chi(y_0,z)$ for every $z\in Z$.

We claim that this bijection preserves the colors between every vertex of $Y$ and every vertex of $Z$. Indeed, for each $y\in Y$, the restricted intersection numbers associated with $\chi(y_0,y)$ determine the multiset $\mult{(\chi(y_0,z),\chi(z,y)):z\in Z}$. Taking the transpose of the second color in each pair yields
\[
    \mult{(\chi(y_0,z),\chi(y,z)):z\in Z}
    =
    \mult{(\chi'(f_Y(y_0),z'),\chi'(f_Y(y),z')):z'\in Z'}.
\]
Since the first colors distinguish the two vertices of $Z$, the definition of $f_Z$ and this equality imply $\chi(y,z)=\chi'(f_Y(y),f_Z(z))$ for every $y\in Y$ and $z\in Z$. Moreover, $f_Z$ preserves the diagonal colors of $Z$, since these are determined by the colors of the pairs involving $y_0$.

Suppose now that $\chi(y,z_1)=\chi(y,z_2)$ for every $y\in Y$. In this case, \cref{eq:exceptional-vertex-color-multisets} implies that every bijection $f_Z:Z\to Z'$ preserves the colors between $Y$ and $Z$. We choose any such bijection preserving diagonal colors, which exists since $Z$ and $Z'$ are corresponding coherent sets.

In both cases, it remains to verify that $f_Z$ preserves the colors of the pairs within $Z$. Since the diagonal colors are preserved, the restricted intersection numbers associated with $\chi(z,z)$ determine the same multiset of colors from $z$ to $Z$ and from $f_Z(z)$ to $Z'$. Removing the diagonal color from these multisets determines the color of the pair from $z$ to the unique other vertex of $Z$. Consequently, all stable pair colors within $Z$ are preserved as well.

We conclude that the bijection $f:V(G)\to V(H)$ defined by $f|_Y=f_Y$ and $f|_Z=f_Z$ preserves all stable pair colors, and is therefore a color-preserving graph isomorphism.

Finally, we show that the construction allows us to prescribe $f(x)=x'$ whenever $\chi(x,x)=\chi'(x',x')$. Since $Y$ and $Y'$ are corresponding coherent sets, either $x\in Y$ and $x'\in Y'$, or $x\in Z$ and $x'\in Z'$.

In the former case, we simply choose $f_Y$ satisfying $f_Y(x)=x'$, as established at the beginning of the proof. In the latter case, if $Z$ contains only one vertex, or if no vertex of $Y$ distinguishes the two vertices of $Z$, we can choose the diagonal-color-preserving bijection $f_Z$ so that $f_Z(x)=x'$.

Otherwise, let $y_0\in Y$ be a vertex distinguishing the two vertices of $Z$. Since $\chi(x,x)=\chi'(x',x')$, the restricted intersection numbers associated with this diagonal color ensure that there exists $y'_0\in Y'$ satisfying $\chi'(y'_0,x')=\chi(y_0,x)$. In particular, $\chi(y_0,y_0)=\chi'(y'_0,y'_0)$. We may therefore choose $f_Y$ satisfying $f_Y(y_0)=y'_0$. The unique extension $f_Z$ determined by the colors in the row of $y_0$ then satisfies $f_Z(x)=x'$, as desired.
\end{proof}

The preceding results reduce graph reconstruction to the construction of suitable geometric representations with coherent Gram matrices. In dimension at most three, it suffices to find a nonzero point whose labeled row has a trivial stabilizer or a stabilizer generated by a reflection. Alternatively, it suffices to represent a coherent set containing all but at most two vertices in dimension at most two. We will use both criteria in the following sections.

\section{Case II: Cycle skeletons}
\label{sec:case-II}

Throughout this section, let $G$ be a vertex- and arc-colored 3-connected planar graph of Type II, and let $H$ be an arbitrary vertex- and arc-colored graph satisfying $G\equiv_{2\text{-}\mathrm{WL}}H$. Write $\chi=\chi_G$ and $\chi'=\chi_H$. By \cref{prop:types-I-II}, there exists an edge color $c$ such that $G[c]$ consists of a disjoint union of cycles of the same length $m\geq 3$.

Our starting point is the geometric argument developed
by Kiefer, Ponomarenko, and Schweitzer~\cite{kps}
to establish that the WL dimension of planar graphs
is at most three.
Their argument exploits a connection between color
refinement and Tutte's spring embedding theorem.

More precisely, they consider three vertices lying
on a common face of a 3-connected planar graph,
assign them three non-collinear positions in the plane,
and iteratively move every other vertex to the
barycenter of its neighbors.
An important observation is that, after individualizing
the three prescribed vertices, the position of each
vertex at every iteration is determined by its color
under $1$-WL.
Since the limiting positions are pairwise distinct,
the resulting stable vertex coloring is discrete.

This argument yields an upper bound of four on the
WL dimension.
To improve this bound to three, Kiefer, Ponomarenko,
and Schweitzer show that, except for a collection of
graphs that can be handled separately, individualizing
two suitably chosen vertices suffices to obtain a
discrete coloring under $1$-WL.
The additional coordinate of $3$-WL allows the
algorithm to distinguish vertices while keeping
track of the two individualized vertices.

Kiefer and Neuen~\cite{kn} subsequently investigated
whether a similar approach could be used to obtain
a bound of two.
In particular, they showed that, after coloring
all ordered pairs according to their stable
$2$-WL colors, individualizing a single vertex
suffices for certain 3-connected planar graphs.
As discussed in \cref{sec:case-I}, this resolves the case of graphs of Type I.

Kiefer and Neuen also established that $2$-WL determines pair orbits whenever an edge color defines a disjoint union of directed cycles~\cite[Corollary~15]{kn}. In contrast, the argument developed below applies uniformly to all Type II skeletons.

Our approach also relies on harmonic embeddings,
but differs in how the geometric information is
obtained and used.
Rather than individualizing vertices and analyzing
the subsequent refinement, we recover geometric
information directly from the stable $2$-WL coloring.

The key observation, established in \cref{lem:hitting-probabilities}, is that the stable color of a pair $(x,u)$ can determine the probability that a random walk starting at $x$ first reaches a prescribed boundary at $u$.
In particular, when the boundary is a cycle of
a skeleton, these probabilities can be recovered
even if the cycle itself is not distinguished
from the other cycles by $2$-WL.

Let $F=(u_0,\ldots,u_{m-1})$ be a cycle of $G[c]$.
By placing its vertices on a regular polygon,
we associate with every vertex $x$ the position
\[
    q_x=\sum_{i=0}^{m-1}W_F(x,u_i)q_{u_i},
\]
where $W_F(x,u_i)$ is the probability of first
reaching $F$ at $u_i$.

Rather than encoding the position of $x$ by a
single vertex color obtained after individualization,
we recover it from the sequence
\[
    w_x=
    \bigl(\chi_G(x,u_0),\ldots,
          \chi_G(x,u_{m-1})\bigr).
\]
Thus, the geometric coordinates are encoded in
the relations between $x$ and the vertices of
the reference cycle.

There are two main difficulties with this approach.
First, unlike in the argument of Kiefer, Ponomarenko,
and Schweitzer, the boundary need not be the
boundary of a face of $G$.
Vertices lying on opposite sides of the cycle may
therefore receive the same harmonic coordinates.
We show that the stable pair colors nevertheless
allow us to distinguish these vertices, except
in a particular configuration that we handle
by extending the representation to three dimensions.

Second, even if the sequences $w_x$ distinguish
all vertices of $G$, this does not immediately
imply that $2$-WL identifies $G$.
We still need to establish a correspondence
between the vertices of $G$ and $H$, and to show
that this correspondence preserves adjacency.

To overcome this difficulty, we exploit the fact
that the stable $2$-WL coloring constrains the
possible sequences of colors along the reference
cycle.
In particular, two consecutive colors determine
the entire sequence, while a single color
determines it up to reflection.
Consequently, matching an oriented edge of the
reference cycle with an edge of the same stable
color in $H$ suffices to establish a correspondence
between the color sequences in the two graphs.
This does not require individualizing the endpoints
of the edge or running an additional refinement.

Finally, we show that any discrepancy between
the adjacencies of the two graphs would force
the existence of two vertex-disjoint connected
subgraphs whose harmonic drawings are reflections
of one another.
The rotational symmetries imposed by the stable
pair colors force these drawings to intersect,
contradicting the planarity of $G$.

In this way, we retain the geometric approach
underlying the previous upper bound of three,
but replace the individualization-refinement
argument by a reconstruction based entirely
on stable pair colors.

We first study when the cyclic color words distinguish the vertices of $G$ (\cref{sec:cycle-reconstruction}). We then handle the exceptional configuration using the geometric reconstruction criteria of \cref{sec:geometric-reconstruction,sec:exceptional-configuration}. Finally, in \cref{sec:cyclic-word-reconstruction}, we reconstruct the graph when the color words are injective.

\subsection{Encoding vertices by cyclic color words}
\label{sec:cycle-reconstruction}

Let $S=V(G[c])$, and let $B$ denote the adjacency matrix of $G[c]$, extended by zero outside~$S\times S$.

\subsubsection{Choosing a reference cycle.}

Since the skeleton is defined by the stable colors $c$ and $c^*$, we have $B\in\mathcal A_G$, and $S$ is a coherent vertex set. Let $\sim$ be the equivalence relation on $S$ of belonging to the same cycle of the skeleton, and let $M_\sim$ be its indicator matrix, extended by zero outside $S\times S$. Writing $n=|V(G)|$, we have
\[
    (M_\sim)_{uv}=1
    \quad\Longleftrightarrow\quad
    ((D_S+B)^n)_{uv}>0.
\]
Indeed, the diagonal entries of $D_S$ allow any walk within a cycle to be extended to length $n$. Since $(D_S+B)^n\in\mathcal A_G$, its positive entries form a coherent relation, and hence $M_\sim\in\mathcal A_G$.

By \Cref{lem:hitting-probabilities}, for every $u\in S$, the stable color $\chi(x,u)$ determines the probability of first reaching the cycle containing $u$ at $u$. We now select one of these cycles as a reference.

\begin{lemma}
\label{lem:reference-cycle}
If $G[c]$ contains more than one cycle, then it contains a cycle $F$ such that all other cycles of $G[c]$ belong to the same connected component of $G-V(F)$.
\end{lemma}

\begin{proof}
Consider the auxiliary graph whose vertices are the cycles of $G[c]$, where two distinct cycles are adjacent if there exists a path in $G$ with one endpoint in each cycle and all its internal vertices outside $S$. Since $G$ is connected, this auxiliary graph is connected. Choose a spanning tree of the auxiliary graph and let $F$ be a leaf of this tree. Deleting $F$ leaves a connected tree, each of whose edges corresponds to a path in $G$ avoiding $V(F)$. Consequently, all cycles other than $F$ belong to the same connected component of $G-V(F)$.
\end{proof}

If $G[c]$ consists of a single cycle, we choose that cycle as $F$. Otherwise, we choose $F$ according to \Cref{lem:reference-cycle}. Write $F=(u_0,\ldots,u_{m-1})$, with indices taken in $\mathbb Z/m\mathbb Z$. We also use $F$ to denote its vertex set when no ambiguity arises.

\subsubsection{Harmonic coordinates and color words.}

For each vertex $x\in V(G)$, define the \emph{color word} of $x$ with respect to $F$ as the function $w_x:\mathbb Z/m\mathbb Z\to C_G$ given by $w_x(i)=\chi(x,u_i)$. Our objective is to show that, except in a configuration treated separately below, these words distinguish all vertices of $G$.

Assign the vertices of $F$ to the vertices of a regular polygon of radius one centered at the origin, setting $q_{u_i}=(\cos(2\pi i/m),\sin(2\pi i/m))$. For every vertex $x\in V(G)$, define its harmonic coordinates with respect to $F$ by
\begin{equation}
    q_x=\sum_{i=0}^{m-1}W_F(x,u_i)q_{u_i}.
    \label{eq:cycle-harmonic-coordinates}
\end{equation}
By \Cref{lem:hitting-probabilities}, each probability $W_F(x,u_i)$ is determined by $\chi(x,u_i)=w_x(i)$. Consequently, the word $w_x$ determines both $q_x$ and $\operatorname{supp}_F(x)$. Furthermore, by \Cref{lem:tutte-disk}, distinct vertices lying on the same side of $F$ receive distinct harmonic coordinates. In particular, distinct vertices belonging to the same connected component of $G-F$ have distinct color words.

To distinguish vertices belonging to different components of $G-F$, we need additional information. Suppose that $S\neq F$ and define $L=D_SJD_S-M_\sim\in\mathcal A_G$. Thus $L_{uv}=1$ if and only if $u,v\in S$ belong to different cycles of the skeleton. By \Cref{lem:hitting-probabilities}, we also have $W_S\in\mathcal A_G$. For every $x\in V(G)$ and $u_i\in F$,
\begin{equation}
    (W_SL)_{xu_i}
    =\sum_{v\in S}W_S(x,v)L_{vu_i}
    =\sum_{v\in S\setminus F}W_S(x,v).
    \label{eq:other-cycle-hitting}
\end{equation}
This is the probability that a random walk starting at $x$ reaches another cycle of the skeleton before reaching $F$. For $x\notin F$, let $\eta(x)=\mathbf 1_{(W_SL)_{xu_0}>0}$. Since $W_SL\in\mathcal A_G$ and the expression in \cref{eq:other-cycle-hitting} does not depend on $i$, the value of $\eta(x)$ is determined by any letter of $w_x$.

By our choice of $F$, all other cycles of $G[c]$ belong to a single connected component $C_0$ of $G-F$. Consequently,
\begin{equation}
    \eta(x)=1\quad\Longleftrightarrow\quad x\in V(C_0).
    \label{eq:cycle-component-indicator}
\end{equation}
Indeed, a vertex of $C_0$ can reach $S\setminus F$ along a path avoiding $F$, whereas a vertex of any other component must first visit $F$.

\begin{lemma}
\label{lem:cycle-word-injectivity}
Suppose that at least one of the following conditions holds:
\begin{enumerate}
    \item $G[c]$ contains more than one cycle;
    \item $G[c]$ consists of a single cycle $F$, and no two connected components of $G-F$ have neighborhood $F$.
\end{enumerate}
Then the map $x\mapsto w_x$ is injective.
\end{lemma}

\begin{proof}
Let $x,y\in V(G)$ be distinct vertices. If $x\in F$, then the letter of $w_x$ corresponding to $x$ is a diagonal color, which cannot occur at that position in $w_y$. Thus $w_x\neq w_y$. If both vertices belong to the same connected component of $G-F$, then \Cref{lem:tutte-disk} gives $q_x\neq q_y$, and hence $w_x\neq w_y$.

Suppose now that $x$ and $y$ belong to distinct connected components $C_x$ and $C_y$ of $G-F$ and that $w_x=w_y$. Their hitting distributions coincide, and by \Cref{lem:hitting-supports},
\[
    N_G(V(C_x))
    =\operatorname{supp}_F(x)
    =\operatorname{supp}_F(y)
    =N_G(V(C_y)).
\]
By \Cref{lem:equal-supports}, both components have neighborhood $F$, and $G-F$ has exactly two connected components. Under the second condition of the statement, this is a contradiction. Under the first condition, exactly one of these components contains all the other cycles of $G[c]$, so $\eta(x)\neq\eta(y)$. Since $\eta(x)$ is determined by $w_x$, we again obtain a contradiction.
\end{proof}

\subsection{The exceptional configuration}
\label{sec:exceptional-configuration}

Suppose that $G[c]$ consists of a single cycle $F$ and that two connected components of $G-F$ have neighborhood $F$. By \Cref{lem:equal-supports}, these are the only two components of $G-F$. Denote them by $C_+$ and $C_-$.

In this configuration, the harmonic coordinates with respect to $F$ need not distinguish vertices belonging to different components. We overcome this difficulty by introducing an additional coordinate that separates the two components, while ensuring that the resulting Gram matrix belongs to $\mathcal A_G$. We then apply the reconstruction criteria established in \Cref{sec:geometric-reconstruction}.

\begin{lemma}
\label{lem:exceptional-opposite-sides}
In any planar embedding of $G$ on the sphere, the components $C_+$ and $C_-$ are contained in distinct connected components of the complement of the geometric realization of $F$.
\end{lemma}

\begin{proof}
Fix a planar embedding of $G$ on the sphere. By the Jordan curve theorem, the geometric realization of $F$ separates the sphere into two connected regions. Suppose that $C_+$ and $C_-$ are contained in the same region. Consider the embedded subgraph consisting of $F$, the two components, and the edges joining them to $F$. Choose three distinct vertices $a,b,c\in F$. Since the other region is empty in this subgraph, we can add a new vertex $z$ in that region and join it to $a,b,c$ without creating crossings. Since both components have neighborhood $F$, contracting each of them to a single vertex produces a graph containing $K_{3,3}$ as a subgraph, with one part consisting of the two contracted vertices and $z$, and the other consisting of $a,b,c$. This contradicts \Cref{prop:kuratowski-wagner}.
\end{proof}

Recall that the harmonic coordinates $q_x\in\mathbb R^2$ defined in \cref{eq:cycle-harmonic-coordinates} are obtained by placing the vertices of $F$ on a regular polygon centered at the origin. By \Cref{lem:tutte-disk}, the restriction of $x\mapsto q_x$ to each of $V(C_+)$ and $V(C_-)$ is injective. However, two vertices belonging to different components may receive the same coordinates.

To distinguish such vertices, we introduce a height function $h:V(G)\to\{-1,0,1\}$ by setting $h_x=0$ for $x\in F$, $h_x=1$ for $x\in V(C_+)$, and $h_x=-1$ for $x\in V(C_-)$. For every vertex $x\in V(G)$, define $p_x=(q_x,h_x)\in\mathbb R^3$. Thus the vertices of $F$ remain in the horizontal plane, while the vertices of the two components are placed in two parallel planes.

The assignment of positive and negative heights to the two components is arbitrary. In particular, we do not require the individual vertex sets of these components to be coherent. The following lemma shows that, nevertheless, the resulting Gram matrix is coherent.

\begin{lemma}
\label{lem:exceptional-gram}
The points $(p_x)_{x\in V(G)}$ are pairwise distinct and span $\mathbb R^3$. Moreover, their Gram matrix $P$ belongs to $\mathcal A_G$.
\end{lemma}

\begin{proof}
Vertices belonging to different sets among $F$, $V(C_+)$, and $V(C_-)$ have different heights. Within $F$, the points are distinct by construction, while within each of the two components they are distinct by \Cref{lem:tutte-disk}. Hence the representation is injective. Moreover, the points corresponding to $F$ span the horizontal plane, and the remaining points have nonzero heights. Consequently, the whole family spans $\mathbb R^3$.

Let $Q$ be the Gram matrix of the horizontal coordinates, defined by $Q_{xy}=\langle q_x,q_y\rangle$. Since $p_x=(q_x,h_x)$, we have $P=Q+hh^{\mathsf T}$, where $h$ is regarded as a column vector. We show that both terms belong to $\mathcal A_G$.

Since $G[c]$ consists of a single cycle, we have $F=S$, and hence $F$ is a coherent vertex set. Let $P_F$ be the Gram matrix of the regular polygon representing $F$, extended by zero outside $F\times F$. For every $u_i,u_j\in F$, we have $(P_F)_{u_i u_j}=\cos(2\pi(i-j)/m)$. This scalar product depends only on the distance between $u_i$ and $u_j$ in the cycle.

Recall that $B$ denotes the adjacency matrix of the skeleton. For any two vertices $u,v\in F$, their distance in the cycle is the smallest integer $t\geq 0$ for which $((D_F+B)^t)_{uv}>0$. Since $B,D_F\in\mathcal A_G$, this distance is determined by $\chi(u,v)$. Furthermore, since $F$ is coherent, the stable color of a pair determines whether both endpoints belong to $F$. Thus $P_F\in\mathcal A_G$. By \Cref{lem:harmonic-gram}, we obtain $Q=W_FP_FW_F^{\mathsf T}\in\mathcal A_G$.

It remains to show that $hh^{\mathsf T}\in\mathcal A_G$. Let $U=V(G)\setminus F$, and let $M_U$ be the indicator matrix of the equivalence relation on $U$ defined by belonging to the same connected component of $G[U]$, extended by zero outside $U\times U$. Since $U$ is coherent, the matrix $D_U+D_UAD_U$ belongs to $\mathcal A_G$, where $A$ is the adjacency matrix of $G$. This matrix represents adjacency within $G[U]$, together with a loop at every vertex of $U$.

Writing $n=|V(G)|$, we have $(M_U)_{xy}=1$ if and only if $((D_U+D_UAD_U)^n)_{xy}>0$. Indeed, two vertices of $U$ belong to the same connected component if and only if they can be joined by a walk in $G[U]$, which can be extended to length $n$ using the diagonal entries of $D_U$. Hence $M_U\in\mathcal A_G$.

Let $J_U=D_UJD_U$ be the matrix whose entries are one on $U\times U$ and zero elsewhere. For two vertices $x,y\in U$, the product $h_xh_y$ is one if they belong to the same component and minus one otherwise. If at least one of them belongs to $F$, this product is zero. Therefore, $hh^{\mathsf T}=2M_U-J_U$, and we conclude that
\[
    P=W_FP_FW_F^{\mathsf T}+2M_U-J_U
    \in\mathcal A_G.
\]
\end{proof}

Notice that, although the height function depends on an arbitrary choice of signs, the matrix $hh^{\mathsf T}$ is independent of this choice. This is what allows us to distinguish the two components geometrically while preserving the coherence of the Gram matrix.

We next investigate the stabilizers of the labeled rows associated with this representation, as defined in \Cref{sec:geometric-reconstruction}. Our objective is to find a vertex satisfying the hypotheses of \Cref{lem:small-stabilizer}.

\begin{lemma}
\label{lem:exceptional-stabilizer}
For every vertex $a\notin F$ such that $q_a\neq 0$, the stabilizer $\Stab(a)$ is either trivial or consists of the identity and a reflection across a linear plane. If no such vertex exists, then both $C_+$ and $C_-$ consist of a single vertex.
\end{lemma}

\begin{proof}
Let $a\notin F$ be a vertex such that $q_a\neq 0$, and let $T\in\Stab(a)$. Since $\chi(a,x)$ determines the diagonal color $\chi(x,x)$, and since $F$ is a coherent vertex set, every transformation in $\Stab(a)$ preserves the set of points $\{p_u:u\in F\}$.

Let $\Pi=\mathbb R^2\times\{0\}$ denote the horizontal plane. The points corresponding to $F$ span $\Pi$, so $T$ preserves $\Pi$. Since $T$ is orthogonal, it also preserves the orthogonal complement $\Pi^\perp$. Consequently, there exist an orthogonal transformation $R$ of $\mathbb R^2$ and a sign $\varepsilon\in\{-1,1\}$ such that $T(q,h)=(R(q),\varepsilon h)$ for every $(q,h)\in\mathbb R^2\times\mathbb R$.

By the definition of the stabilizer, $T$ fixes $p_a=(q_a,h_a)$. Therefore, $R(q_a)=q_a$ and $\varepsilon h_a=h_a$. Since $h_a\neq 0$, we obtain $\varepsilon=1$. Moreover, since $q_a\neq 0$, the only orthogonal transformations of $\mathbb R^2$ fixing $q_a$ are the identity and the reflection across the line spanned by $q_a$. It follows that $T$ is either the identity or the reflection across the plane spanned by $(q_a,0)$ and $(0,0,1)$.

Suppose now that no such vertex $a$ exists, that is, $q_x=0$ for every $x\notin F$. Since the horizontal coordinates are injective within each of $V(C_+)$ and $V(C_-)$, and both components are nonempty, each must consist of exactly one vertex.
\end{proof}

We can now complete the reconstruction in the exceptional configuration. By \Cref{lem:exceptional-gram}, the points $(p_x)_{x\in V(G)}$ form an injective representation in $\mathbb R^3$ with a coherent Gram matrix.

If there exists a vertex $a\notin F$ such that $q_a\neq 0$, then $p_a\neq 0$ and, by \Cref{lem:exceptional-stabilizer}, its labeled row has a trivial stabilizer or a stabilizer generated by a reflection across a linear plane. Applying \Cref{lem:small-stabilizer} with $Y=V(G)$ yields the conclusion of \Cref{thm:colored-3-connected}.

Otherwise, by \Cref{lem:exceptional-stabilizer}, there are exactly two vertices outside $F$. The coherent vertex set $F$ is represented by distinct points in $\mathbb R^2$, whose Gram matrix, extended by zero outside $F\times F$, is $D_FPD_F\in\mathcal A_G$. Thus \Cref{lem:planar-two-exceptions}, applied with $Y=F$, again yields the conclusion of \Cref{thm:colored-3-connected}.

This completes the proof in the exceptional configuration.

\subsection{Reconstruction from cyclic color words}
\label{sec:cyclic-word-reconstruction}

Having treated the exceptional configuration in \cref{sec:exceptional-configuration}, we assume throughout this subsection that the hypotheses of \cref{lem:cycle-word-injectivity} hold. In particular, the map $x\mapsto w_x$ is injective. We now show that these color words determine a color-preserving isomorphism from $G$ to $H$ and allow us to prescribe the image of any vertex according to its diagonal color.

\subsubsection{Matching cyclic color words.}

We next show that color words with respect to $F$ determine a bijection between the vertex sets of $G$ and $H$. The first observation is that consecutive letters of a word are not independent. For every vertex $x$ and every index $i$, the stable color $\chi(x,u_i)$ determines the multiset
\begin{equation}
    \mult{w_x(i-1),w_x(i+1)}.
    \label{eq:neighbor-letters}
\end{equation}
Indeed, for each stable color $a$, its multiplicity in this multiset is $\sum_{b\in\{c,c^*\}}p_{ab}^{\chi(x,u_i)}$, which counts the vertices $u$ satisfying $\chi(x,u)=a$ and adjacent to $u_i$ in the skeleton. Hence, knowing the letters at positions $i-1$ and $i$ determines the letter at position $i+1$: it is obtained by removing the letter at position $i-1$ from the multiset in \cref{eq:neighbor-letters}.

\begin{lemma}
\label{lem:cycle-word-extension}
The color word $w_x$ is determined by any two consecutive letters. Moreover, if two color words $w_x,w_y$ satisfy $w_x(i)=w_y(i)$ for some index $i$, then either $w_y=w_x$, or $w_y(j)=w_x(2i-j)$ for every index $j$.
\end{lemma}

\begin{proof}
The first assertion follows by repeatedly applying \cref{eq:neighbor-letters} to determine the next letter from the previous two. For the second assertion, $w_x(i)=w_y(i)$ implies that $\mult{w_x(i-1),w_x(i+1)}=\mult{w_y(i-1),w_y(i+1)}$. Hence either $w_x(i+1)=w_y(i+1)$ or $w_x(i-1)=w_y(i+1)$. In the first case, the first assertion implies $w_x=w_y$. In the second case, applying it to $w_y$ and the word obtained from $w_x$ by reversing its order around position $i$ yields $w_y(j)=w_x(2i-j)$ for every $j$.
\end{proof}

The argument of \Cref{lem:cycle-word-extension} also applies to words obtained by rotating or reflecting realized color words, even if the resulting words are not themselves realized by vertices. Indeed, rotations and reflections preserve the unordered pair of neighboring positions.

Consider now the corresponding skeleton in $H$, defined by the stable colors $c$ and $c^*$. The transport of $B$ is its adjacency matrix, and the transport of $M_\sim$ is its component equivalence relation, since the latter is determined by the positive entries of $(D_S+B)^n$. The identities $BJ=2D_SJ$ and $M_\sim J=mD_SJ$ are preserved by transport. Consequently, the skeleton in $H$ also consists of disjoint cycles of length $m$.

Choose two vertices $u'_0,u'_1$ in $H$ satisfying
\begin{equation}
    \chi'(u'_0,u'_1)=\chi(u_0,u_1).
    \label{eq:matching-cycle-edge}
\end{equation}
Such vertices exist because $G$ and $H$ have the same stable color histogram. Starting with $u'_0,u'_1$, traverse the corresponding cycle of the skeleton in $H$ to obtain $F'=(u'_0,\ldots,u'_{m-1})$. For every $y\in V(H)$, define $w'_y(i)=\chi'(y,u'_i)$.

For any two stable colors $a,b$, the number of vertices $x\in V(G)$ satisfying $w_x(0)=a$ and $w_x(1)=b$ is the intersection number $p_{a^*b}^{\chi(u_0,u_1)}$. By \cref{eq:matching-cycle-edge}, this is also the number of vertices $y\in V(H)$ satisfying $w'_y(0)=a$ and $w'_y(1)=b$. Furthermore, the rule \cref{eq:neighbor-letters} is the same in $G$ and $H$, since their intersection numbers coincide. By \Cref{lem:cycle-word-extension}, two consecutive letters determine the entire word in both graphs. We conclude that $\mult{w_x:x\in V(G)}=\mult{w'_y:y\in V(H)}$.

Since the words $w_x$ are pairwise distinct by \Cref{lem:cycle-word-injectivity}, the same holds for the words $w'_y$. Hence there exists a unique bijection $f:V(G)\to V(H)$ such that
\begin{equation}
    w'_{f(x)}=w_x
    \qquad\text{for every }x\in V(G).
    \label{eq:word-bijection}
\end{equation}
In particular, $f(u_i)=u'_i$ for every $i$, since $u_i$ is the unique vertex whose word has a diagonal color at position $i$. It remains to show that $f$ preserves the input arc colors.

\subsubsection{Recovering the colors of arcs.}

Let $\mathcal W_0$ denote the set of realized color words in $G$. By \cref{eq:word-bijection}, we can use $\mathcal W_0$ as a common indexing set for the vertices of $G$ and $H$. Fix an input arc color $\lambda\in\Sigma_E$, and let $R_G^\lambda$ and $R_H^\lambda$ denote the indicator matrices of arcs of input color $\lambda$ in $G$ and $H$, respectively, indexed by $\mathcal W_0$. Define the discrepancy matrix $\Delta=R_G^\lambda-R_H^\lambda$. Our objective is to show that $\Delta=0$.

The diagonal of $\Delta$ is zero, since both graphs are simple. Moreover, all rows and columns corresponding to vertices of $F$ are zero, since the letter $w_x(i)$ determines adjacency and the input colors of both arcs between $x$ and $u_i$.

For every index $i$, let $s_i$ denote the reflection of $\mathbb Z/m\mathbb Z$ given by $s_i(j)=2i-j$. For a permutation $g$ of the indices and a word $w$, define $(gw)(j)=w(g^{-1}(j))$. In particular, $(s_iw)(j)=w(2i-j)$. Let $\mathcal W$ be the closure of $\mathcal W_0$ under all rotations and reflections of the indices. We extend $\Delta$ to a matrix indexed by $\mathcal W$ by setting $\Delta(w,v)=0$ whenever either $w$ or $v$ does not belong to $\mathcal W_0$.

\begin{lemma}[Reflection identities]
\label{lem:cycle-reflection-identities}
For every $w,v\in\mathcal W$ and every index $i$,
\begin{align}
    \Delta(w,s_iv)&=-\Delta(w,v),
    \label{eq:column-reflection}\\
    \Delta(s_iw,v)&=-\Delta(w,v).
    \label{eq:row-reflection}
\end{align}
\end{lemma}

\begin{proof}
Fix a realized word $w=w_x$ and an index $i$. For any stable color $a$, the color $\chi(x,u_i)$ determines the number of outgoing arcs of input color $\lambda$ from $x$ to vertices $y$ satisfying $\chi(y,u_i)=a$. Indeed, this number is obtained by summing the intersection numbers $p_{ba}^{\chi(x,u_i)}$ over all stable colors $b$ describing arcs of input color $\lambda$. The corresponding number is the same for $f(x)$ in $H$, since $\chi(x,u_i)=\chi'(f(x),u'_i)$. Therefore,
\begin{equation}
    \sum_{\substack{v\in\mathcal W\\v(i)=a}}\Delta(w,v)=0.
    \label{eq:discrepancy-letter-sum}
\end{equation}

Fix a word $v\in\mathcal W$ and take $a=v(i)$. By \Cref{lem:cycle-word-extension} and the observation following its proof, the only words in $\mathcal W$ with letter $a$ at position $i$ are $v$ and $s_iv$. If $v\neq s_iv$, then \cref{eq:discrepancy-letter-sum} gives $\Delta(w,v)+\Delta(w,s_iv)=0$. If $v=s_iv$, it gives $\Delta(w,v)=0$, and the same identity follows. This proves \cref{eq:column-reflection} for realized words $w$. For unrealized words $w$, the identity holds trivially by the extension of $\Delta$.

The proof of \cref{eq:row-reflection} is analogous, counting incoming arcs of color $\lambda$ instead of outgoing arcs.
\end{proof}

Let $\rho$ denote the rotation given by $\rho(j)=j+2$. Since $\rho=s_1s_0$, applying \Cref{lem:cycle-reflection-identities} twice yields
\begin{equation}
    \Delta(\rho w,v)=\Delta(w,v)=\Delta(w,\rho v)
    \label{eq:rotation-invariance}
\end{equation}
for all $w,v\in\mathcal W$. Thus $\Delta$ is invariant under rotations by two positions in either argument and changes sign under reflections in either argument. We show that these identities, together with planarity, force $\Delta$ to vanish.

\begin{lemma}
\label{lem:cycle-no-discrepancy}
The discrepancy matrix $\Delta$ is zero.
\end{lemma}

\begin{proof}
Suppose towards a contradiction that $\Delta\neq 0$. Since its entries belong to $\{-1,0,1\}$, the reflection identities imply that there exist words $w,v$ such that $\Delta(w,v)=1$. Let $P$ and $Q$ be the orbits of $w$ and $v$, respectively, under the action of $\rho$, and write $s=s_0$. By \cref{eq:rotation-invariance} and \Cref{lem:cycle-reflection-identities}, for all $p\in P$ and $q\in Q$,
\[
\begin{array}{ll}
    \Delta(p,q)=1, & \Delta(sp,sq)=1,\\
    \Delta(sp,q)=-1, & \Delta(p,sq)=-1.
\end{array}
\]
In particular, every word belonging to $P$, $Q$, $sP$, or $sQ$ is realized, since it occurs in a nonzero entry of $\Delta$. Furthermore, these four sets are pairwise disjoint: an intersection between $P$ and $sP$, or between $Q$ and $sQ$, would contradict the opposite signs of the corresponding entries, while any intersection between one of $P,sP$ and one of $Q,sQ$ would give a nonzero diagonal entry of $\Delta$.

Since every entry in $P\times Q$ is positive, every vertex represented by a word in $P$ is adjacent in $G$ to every vertex represented by a word in $Q$. The same holds for $sP$ and $sQ$. Let $X_+$ and $X_-$ be the subgraphs of $G$ consisting of these two complete bipartite graphs, with bipartitions $(P,Q)$ and $(sP,sQ)$, respectively. Both subgraphs are connected and vertex-disjoint. Since the rows and columns of $\Delta$ corresponding to $F$ are zero, neither subgraph contains a vertex of $F$.

We claim that $X_+$ and $X_-$ belong to the same connected component of $G-F$. Let $C_+$ be the component containing $X_+$ and let $T=N_G(V(C_+))$. By \Cref{lem:hitting-supports}, the support of the hitting distribution of every vertex of $X_+$ is exactly $T$. Identifying subsets of $F$ with the corresponding subsets of $\mathbb Z/m\mathbb Z$, we observe that rotating a word by $\rho$ rotates its support by the same permutation, since hitting probabilities are determined by individual letters. As $P$ is invariant under $\rho$, we obtain $\rho T=T$. Every orbit of $\rho$ consists of all indices in a fixed residue class modulo $\gcd(2,m)$. Each such orbit is preserved by the reflection $s:j\mapsto-j$, so $sT=T$. It follows that the vertices of $X_-$ also have hitting distributions with support $T$.

If $G[c]$ consists of a single cycle, the hypotheses of \Cref{lem:cycle-word-injectivity,lem:equal-supports} imply that distinct components of $G-F$ have distinct neighborhoods. Hence $X_-$ belongs to $C_+$. If $G[c]$ contains more than one cycle, recall that the indicator $\eta$ defined in \cref{eq:cycle-component-indicator} is determined by any letter of a word, and is therefore unchanged by reflection. Thus the vertices of $X_+$ and $X_-$ have the same support and the same value of $\eta$. As in the proof of \Cref{lem:cycle-word-injectivity}, these two pieces of information determine their component of $G-F$. Hence $X_-$ again belongs to $C_+$, proving the claim.

Consider now the harmonic drawing of the side of $F$ containing $C_+$. By \Cref{lem:tutte-disk}, this drawing is a planar straight-line embedding. For a word $z\in\mathcal W_0$, write $q_z$ for the harmonic coordinates of its corresponding vertex. Since the coefficients in \cref{eq:cycle-harmonic-coordinates} are determined by individual letters, rotations and reflections of words induce the corresponding isometries of the regular polygon. In particular, if $\sigma$ denotes the reflection of $\mathbb R^2$ fixing the line $\ell$ through the origin and $q_{u_0}$, then $q_{sz}=\sigma(q_z)$ whenever both $z$ and $sz$ are realized.

Consequently, the geometric realizations of $X_+$ and $X_-$ are reflections of one another. Since the drawing is planar and the two subgraphs are vertex-disjoint, their geometric realizations are disjoint. If the realization of $X_+$ intersected $\ell$, then its reflection would contain the same point of intersection, a contradiction. By connectivity, the realization of $X_+$ must therefore be contained entirely in one of the two open half-planes bounded by $\ell$.

On the other hand, since $P$ is an orbit under $\rho$, the corresponding points $\{q_p:p\in P\}$ are invariant under rotation by angle $4\pi/m$ around the origin. Since $m\geq 3$, this rotation is nontrivial, and hence its only fixed point is the origin. The barycenter of these points, being invariant under the rotation, must therefore be the origin. However, all these points belong to the same open half-plane bounded by $\ell$. By convexity, their barycenter also belongs to that half-plane, contradicting the fact that the origin lies on $\ell$. We conclude that $\Delta=0$.
\end{proof}

Since the input arc color $\lambda$ was chosen arbitrarily, \Cref{lem:cycle-no-discrepancy} implies that $f$ preserves all input arc colors, and hence adjacency. Moreover, the stable color of any pair determines the input colors of its endpoints, so \cref{eq:word-bijection} also implies that $f$ preserves the input vertex colors. Consequently, $f$ is a color-preserving isomorphism between $G$ and $H$.

\subsubsection{Determining vertex orbits.}

It remains to show that the isomorphism can be chosen to map any prescribed vertex $x\in V(G)$ to any vertex $x'\in V(H)$ satisfying $\chi(x,x)=\chi'(x',x')$. Recall that the construction of $f$ starts by choosing an oriented edge $(u'_0,u'_1)$ in the skeleton of $H$ with the same stable color as $(u_0,u_1)$. We show that this edge can be chosen so that
\begin{equation}
    \chi'(x',u'_0)=\chi(x,u_0),
    \qquad
    \chi'(x',u'_1)=\chi(x,u_1).
    \label{eq:prescribed-word-letters}
\end{equation}

Let $a=\chi(x,u_0)$, $b=\chi(x,u_1)$, and $d=\chi(u_0,u_1)$. Since $u_0$ realizes the pattern $(a,a^*)$ in the intersection table of $(x,x)$, and $\chi(x,x)=\chi'(x',x')$, there exists a vertex $u'_0$ satisfying $\chi'(x',u'_0)=a$. Similarly, $u_1$ realizes the pattern $(b,d^*)$ in the intersection table of $(x,u_0)$. Since $\chi(x,u_0)=\chi'(x',u'_0)$, there exists a vertex $u'_1$ satisfying $\chi'(x',u'_1)=b$ and $\chi'(u'_1,u'_0)=d^*$. The latter equality implies $\chi'(u'_0,u'_1)=d$.

Thus the oriented edge $(u'_0,u'_1)$ satisfies both \cref{eq:matching-cycle-edge,eq:prescribed-word-letters}. The words $w_x$ and $w'_{x'}$ therefore agree at positions zero and one. By \Cref{lem:cycle-word-extension}, they agree at every position. Consequently, the isomorphism obtained from \cref{eq:word-bijection} satisfies $f(x)=x'$.

The preceding argument establishes the desired reconstruction whenever the hypotheses of \Cref{lem:cycle-word-injectivity} hold. The only remaining configuration is the one treated in \Cref{sec:exceptional-configuration}. Combining the two arguments, we obtain the following theorem.

\begin{theorem}
\label{thm:case-II}
Let $G$ be a vertex- and arc-colored 3-connected planar graph of Type II, and let $H$ be an arbitrary colored graph such that $G\equiv_{2\text{-}\mathrm{WL}}H$. For every $x\in V(G)$ and $x'\in V(H)$ satisfying $\chi_G(x,x)=\chi_H(x',x')$, there exists a color-preserving isomorphism $f:G\to H$ such that $f(x)=x'$.
\end{theorem}

This completes the proof of \Cref{thm:colored-3-connected} for graphs of Type II.

\section{Case III: Connected skeletons}
\label{sec:case-III}

We now consider vertex- and arc-colored 3-connected planar graphs of Type III. Throughout this section, let $G$ be such a graph and let $H$ be an arbitrary vertex- and arc-colored graph satisfying $G\equiv_{2\text{-}\mathrm{WL}}H$. As before, we write $\chi=\chi_G$ and $\chi'=\chi_H$. Our objective is to establish the conclusion of \Cref{thm:colored-3-connected}.

By \Cref{prop:type-III-connected,prop:classification-type-III}, there exists a stable edge color $c$ whose associated skeleton $G[c]$ is connected and belongs to one of six explicitly described families of graphs. The classification of Kiefer and Neuen~\cite{kn} therefore provides a precise description of a subgraph of $G$ that can be recovered from its stable $2$-WL coloring.

Kiefer and Neuen also show~\cite[discussion following Theorem~13]{kn} that every automorphism of $G$ is uniquely determined by its restriction to $G[c]$. In particular, the automorphism group of $G$ is isomorphic to a subgroup of the automorphism group of the skeleton. However, controlling the automorphisms of $G$ does not by itself establish that $2$-WL identifies $G$.

In the introduction of their article, Kiefer and Neuen suggest an inductive approach based on removing the vertices of the skeleton, identifying the resulting connected components, and combining the corresponding partial isomorphisms with an isomorphism of the skeleton. The main difficulty of this approach is to ensure that these partial isomorphisms are compatible with the way in which the components are attached to the skeleton. Although planarity and the regularity imposed by $2$-WL severely restrict these attachments, establishing the required compatibility for all possible skeletons remains a nontrivial task.

Our approach uses the same classification but avoids reconstructing the connected components independently. Instead, we construct a geometric representation of the entire graph, starting from a suitable representation of the skeleton. The positions of the vertices outside the skeleton are obtained simultaneously by harmonic extension. Thus the relations between these vertices and the skeleton are encoded directly in their geometric coordinates.

More precisely, let $S=V(G[c])$. For each possible skeleton, we first assign points in $\mathbb R^3$ to the vertices of $S$ in such a way that their Gram matrix belongs to $\mathcal A_G$. Since $S$ is coherent, \Cref{lem:harmonic-gram} ensures that the Gram matrix of the harmonic extension to $V(G)$ also belongs to~$\mathcal A_G$.

The main geometric difficulty is to establish that this extension is injective. Every connected component of $G-S$ is contained in a face of the skeleton. We can therefore use \Cref{lem:tutte-disk} to distinguish vertices within individual faces, provided that the prescribed positions of their boundary vertices admit an affine image forming a strictly convex polygon. To distinguish vertices belonging to different faces, we exploit the relative positions of the faces and the supports of the hitting distributions, using \Cref{lem:support-separation}.

Once an injective representation with a coherent Gram matrix has been obtained, we apply the reconstruction criteria of \Cref{sec:geometric-reconstruction}. In several cases, it suffices to exhibit a vertex whose labeled row has a trivial stabilizer or a stabilizer generated by a single reflection. For the remaining polyhedral configurations, we develop additional arguments that exploit the symmetries of the skeleton and the information contained in the intersection numbers.

In this way, the skeleton is not merely a subgraph to be identified separately from the rest of the graph. It serves as the boundary of a geometric representation in which the vertices of all connected components of $G-S$ are considered simultaneously. This allows us to construct a global isomorphism directly, without induction on the number of vertices.

We organize the proof into three cases. We first consider complete bipartite skeletons $K_{2,m}$, then doubled-cycle skeletons $C_m^{(2)}$, and finally the remaining four alternatives of \Cref{prop:classification-type-III}, which correspond to polyhedral graphs and their subdivisions.

\paragraph{The contact relation.}

Before considering these cases, we introduce a relation that describes how the vertices of a skeleton are connected through the rest of the graph. Given a vertex set $S\subseteq V(G)$, we say that two distinct vertices $u,v\in S$ are \emph{in contact with respect to $S$} if there exists a path from $u$ to $v$ whose internal vertices belong to $V(G)\setminus S$. In particular, adjacent vertices of $S$ are in contact, since a path of length one has no internal vertices.

We denote by $R_S$ the relation on $V(G)$ consisting of all ordered pairs of vertices in contact with respect to $S$. Equivalently, two distinct vertices of $S$ are in contact if they are adjacent in $G$ or if they have neighbors in a common connected component of $G-S$.

\begin{lemma}
\label{lem:contact-relation}
Let $G$ be a graph and let $S\subseteq V(G)$ be a coherent vertex set. Then the contact relation $R_S$ is coherent.
\end{lemma}

\begin{proof}
Let $A$ be the adjacency matrix of $G$, let $U=V(G)\setminus S$, and write $n=|V(G)|$. Since $S$ is coherent, so is $U$. Consequently, the matrix $D_U+D_UAD_U$ belongs to $\mathcal A_G$. For any two vertices $x,y\in U$, the entry of $(D_U+D_UAD_U)^n$ indexed by $(x,y)$ is positive if and only if $x$ and $y$ belong to the same connected component of $G[U]$.

Consider the matrix
\[
    M=D_S\bigl(A+A(D_U+D_UAD_U)^nA\bigr)D_S.
\]
For two distinct vertices $u,v\in S$, we have $M_{uv}>0$ if and only if $u$ and $v$ are adjacent or have neighbors in a common connected component of $G[U]$. Thus $(u,v)\in R_S$ if and only if $u\neq v$ and $M_{uv}>0$.

Since $M\in\mathcal A_G$, its entries are determined by stable pair colors. Moreover, stable pair colors distinguish diagonal from off-diagonal pairs. It follows that $R_S$ is a union of basis relations, and is therefore coherent.
\end{proof}

The relevance of the contact relation comes from the restrictions imposed by planarity. Fix a planar embedding of $G$ and let $K$ be a connected subgraph with vertex set $S$. Every path between vertices of $S$ whose internal vertices lie outside $S$ is contained in the closure of a face of $K$, unless it consists of a single edge of $K$. Consequently, two vertices of $S$ can be in contact only if they belong to the boundary of a common face of $K$.

Combining this observation with \Cref{lem:contact-relation}, we can recover information about the facial arrangement of the skeleton directly from the stable $2$-WL coloring, even when its planar embedding is not unique. This will be particularly useful for complete bipartite and doubled-cycle skeletons.

\subsection{Complete bipartite skeletons}
\label{sec:complete-bipartite}

We first consider the case where the skeleton $G[c]$ is a complete bipartite graph $K_{2,m}$ with $m\geq 3$. Let $S=V(G[c])$ and fix a planar embedding of $G$ on the sphere. We denote by $a_1,a_2$ the two vertices of degree $m$ in the skeleton, and by $b_0,\ldots,b_{m-1}$ its vertices of degree two, indexed according to the cyclic order of their incident edges around $a_1$. Thus every face of the skeleton is bounded by a cycle $(a_1,b_i,a_2,b_{i+1})$, where indices are taken modulo $m$. Our objective is to show that $2$-WL identifies $G$ and determines its vertex orbits, regardless of the way in which the remaining vertices and edges of $G$ are distributed among these faces.

The main difficulty in this case is that the abstract graph $K_{2,m}$ does not determine a cyclic order of its vertices of degree two, although this order determines the quadrilateral faces to which the components of $G-S$ may attach. Recovering this cyclic order from the stable $2$-WL coloring is therefore essential for constructing a geometric representation of the entire graph.

Our approach avoids reconstructing the components independently. Instead, we construct a geometric representation of the entire graph in which the positions of the vertices outside the skeleton encode information about their attachments to it. More precisely, we represent $a_1$ and $a_2$ as the two poles of a bipyramid and the vertices $b_0,\ldots,b_{m-1}$ as the vertices of a regular $m$-gon in the equatorial plane. The cyclic order of these vertices determines their relative positions and, consequently, their scalar products. Although the skeleton alone does not provide this information, we show that the contact relation, together with the 3-connectivity and planarity of the ambient graph, determines exactly which pairs of vertices of degree two are consecutive.

Once this representation of the skeleton has been constructed, we extend it harmonically to all vertices of $G$. Each quadrilateral face of the skeleton determines a tetrahedron whose four vertices correspond to its boundary vertices. Since every connected component of $G-S$ is contained in a face of the skeleton, the harmonic coordinates of its vertices belong to the corresponding tetrahedron. The four boundary points are affinely independent and hence admit an affine image forming a strictly convex quadrilateral in the plane. This allows us to apply \Cref{lem:tutte-disk} to distinguish vertices belonging to the closure of the same face. However, the tetrahedra associated with different faces intersect along parts of their boundaries, so additional arguments are needed to establish global injectivity.

The proof is organized into four steps, corresponding to the following four subsubsections.

\begin{itemize}
    \item \textbf{Recovering the cyclic order.} We show that the contact relation restricted to the vertices of degree two in the skeleton defines a cycle. This recovers their cyclic order from the stable $2$-WL coloring, up to rotation and reversal.

    \item \textbf{Constructing a coherent Gram matrix.} Using the recovered cyclic order, we show that the scalar products between the vertices of the bipyramidal representation are determined by their stable pair colors. By \Cref{lem:harmonic-gram}, the Gram matrix of the harmonic extension to all vertices of $G$ also belongs to $\mathcal A_G$.

    \item \textbf{Establishing injectivity.} We first apply \Cref{lem:tutte-disk} to distinguish vertices belonging to the same face of the skeleton. To distinguish vertices belonging to different faces, we examine their horizontal projections and show that any potential coincidence restricts the supports of their hitting distributions to a family of affinely independent boundary points. We then apply \Cref{lem:support-separation}. We also establish that the two poles are the only vertices represented by points on the vertical axis.

    \item \textbf{Reconstructing the graph.} We distinguish two cases according to the geometry of the resulting representation. If some vertex is represented by a point lying neither in the equatorial plane nor on the vertical axis, the stabilizer of its labeled row satisfies the hypotheses of \Cref{lem:small-stabilizer}. Otherwise, all vertices except the two poles are represented by points in the equatorial plane. Since these vertices form a coherent set, we can apply \Cref{lem:planar-two-exceptions}.
\end{itemize}

\subsubsection{Recovering the cyclic order}

Let $S_a=\{a_1,a_2\}$ and $S_b=\{b_0,\ldots,b_{m-1}\}$. Since the skeleton is bicolored, these two sets are fibers of the coherent configuration of $G$ and are therefore coherent vertex sets. Recall that two vertices of $S$ are in contact if they are joined by a path whose internal vertices lie outside $S$. We define the \emph{contact graph} $L$ on vertex set $S_b$ by joining two distinct vertices whenever they are in contact with respect to $S$.

\begin{lemma}
\label{lem:bipartite-contact-cycle}
The contact graph $L$ is precisely the cycle $(b_0,\ldots,b_{m-1})$.
\end{lemma}

\begin{proof}
We first show that $L$ is a subgraph of the cycle $(b_0,\ldots,b_{m-1})$. If $b_i$ and $b_j$ are in contact, then there exists a path joining them whose internal vertices lie outside $S$. By planarity, this path is contained in the closure of a face of the skeleton. Since every face is bounded by a cycle of the form $(a_1,b_k,a_2,b_{k+1})$, its boundary contains exactly two vertices of $S_b$, which are consecutive in the cyclic order. Consequently, two vertices of $S_b$ can be adjacent in $L$ only if they are consecutive in this order.

Since $G$ is 3-connected, the graph $G-S_a$ is connected. Consider any two vertices $b_i,b_j\in S_b$ and a path between them in $G-S_a$. Let $v_0=b_i,v_1,\ldots,v_\ell=b_j$ be the sequence of vertices of $S_b$ encountered along this path. Since the path avoids $S_a$, the subpath between any two consecutive vertices of this sequence has all its internal vertices outside $S$. Hence $v_k$ and $v_{k+1}$ are adjacent in $L$, proving that $L$ is connected.

By \Cref{lem:contact-relation}, the adjacency relation of $L$ is coherent, since it is the restriction of the contact relation to the coherent set $S_b$. As $S_b$ is a single fiber, every vertex of $L$ has the same degree. Thus $L$ is a connected regular spanning subgraph of a cycle of length $m\geq 3$. The only such subgraph is the cycle itself.
\end{proof}

Thus the cyclic arrangement of the vertices of $S_b$ can be recovered from the stable $2$-WL coloring, even though it is not determined by the abstract skeleton alone.

\subsubsection{A coherent Gram matrix for the skeleton}

We assign points in $\mathbb R^3$ to the vertices of $S$ by setting $p_{a_1}=(0,0,1)$, $p_{a_2}=(0,0,-1)$, and
\[
    p_{b_i}=\left(\cos\frac{2\pi i}{m},
                 \sin\frac{2\pi i}{m},0\right).
\]
The resulting point configuration consists of the vertices of a bipyramid. Although its construction depends on the choice of a cyclic enumeration of $S_b$ and on which vertex of $S_a$ is assigned to each pole, its Gram matrix is independent of these choices, provided that the enumeration agrees with the contact graph $L$.

\begin{lemma}
\label{lem:bipartite-gram}
The Gram matrix $P_S$ of the points $(p_u)_{u\in S}$, extended by zero outside $S\times S$, belongs to $\mathcal A_G$.
\end{lemma}

\begin{proof}
Since $S_a$ and $S_b$ are coherent vertex sets, the stable color of a pair determines whether each of its endpoints belongs to $S_a$, to $S_b$, or to neither of these sets. If at least one endpoint lies outside $S$, the corresponding entry of $P_S$ is zero. Similarly, if one endpoint belongs to $S_a$ and the other belongs to $S_b$, the corresponding scalar product is zero. For two vertices of $S_a$, the scalar product is one if the vertices coincide and minus one otherwise. Since stable pair colors distinguish diagonal from off-diagonal pairs, all these entries are determined by stable pair colors.

It remains to consider pairs of vertices of $S_b$. By \Cref{lem:bipartite-contact-cycle}, their scalar products satisfy $\langle p_{b_i},p_{b_j}\rangle=\cos(2\pi\operatorname{dist}_L(b_i,b_j)/m)$, where $\operatorname{dist}_L$ denotes the graph distance in $L$. Let $B_L$ be the adjacency matrix of $L$, extended by zero outside $S_b\times S_b$. Since the adjacency relation of $L$ is coherent, we have $B_L\in\mathcal A_G$. For any $u,v\in S_b$, their distance in $L$ is the smallest integer $t\geq 0$ such that $((D_{S_b}+B_L)^t)_{uv}>0$. Since every such matrix belongs to $\mathcal A_G$, the distance between $u$ and $v$ in $L$ is determined by $\chi(u,v)$, and hence so is the scalar product $\langle p_u,p_v\rangle$.

We conclude that every entry of $P_S$ is determined by the stable color of its corresponding pair of vertices, and therefore $P_S\in\mathcal A_G$.
\end{proof}

We now extend the prescribed positions on $S$ harmonically to all vertices of $G$, setting $p_x=\sum_{u\in S}W_S(x,u)p_u$ for every $x\in V(G)$. By \Cref{lem:harmonic-gram,lem:bipartite-gram}, the Gram matrix $P$ of the resulting representation satisfies $P=W_SP_SW_S^{\mathsf T}\in\mathcal A_G$. It remains to establish that this representation is injective.

\subsubsection{Injectivity of the harmonic extension}

For each $i\in\mathbb Z/m\mathbb Z$, let $F_i=(a_1,b_i,a_2,b_{i+1})$ be the cycle bounding the corresponding face of the skeleton, and let $G_i$ be the subgraph of $G$ contained in the closure of this face. In particular, every vertex of $G$ belongs to at least one of the subgraphs $G_i$. We first establish that the harmonic coordinates distinguish all vertices belonging to the same subgraph $G_i$.

\begin{lemma}
\label{lem:bipartite-face-injectivity}
For every $i\in\mathbb Z/m\mathbb Z$, the restriction of the map $x\mapsto p_x$ to $V(G_i)$ is injective.
\end{lemma}

\begin{proof}
The four points $p_{a_1},p_{b_i},p_{a_2},p_{b_{i+1}}$ are affinely independent. Indeed, the vector $p_{a_2}-p_{a_1}$ is vertical, while the horizontal projections of $p_{b_i}-p_{a_1}$ and $p_{b_{i+1}}-p_{a_1}$ are linearly independent, since the angle between them is $2\pi/m\in(0,\pi)$. Consequently, there exists an affine map from $\mathbb R^3$ to $\mathbb R^2$ sending these four points to the four vertices of a square, in the cyclic order determined by $F_i$.

Every vertex of $G_i$ outside $F_i$ has all its neighbors in $G_i$. Hence the restriction of the harmonic coordinates to $G_i$ is the harmonic extension of the prescribed positions on $F_i$. Since affine maps commute with convex combinations, applying the above affine map to these coordinates gives the harmonic extension of the square representing $F_i$. By \Cref{lem:tutte-disk}, this extension determines a planar embedding of $G_i$. In particular, the images of its vertices are pairwise distinct, and therefore so are their original positions in $\mathbb R^3$.
\end{proof}

To distinguish vertices belonging to different faces of the skeleton, we consider their horizontal projections. For every $x\in V(G)$, let $q_x\in\mathbb R^2$ be the projection of $p_x$ onto the horizontal plane. In particular, $q_{a_1}=q_{a_2}=0$ and $q_{b_i}=(\cos(2\pi i/m),\sin(2\pi i/m))$. For each $i\in\mathbb Z/m\mathbb Z$, define the closed cone $\Gamma_i=\{\alpha q_{b_i}+\beta q_{b_{i+1}}:\alpha,\beta\geq 0\}$. Since the points $q_{b_i}$ form a regular polygon centered at the origin, these cones cover $\mathbb R^2$ and have pairwise disjoint interiors. Two distinct cones intersect either in the origin alone or in a common boundary ray.

\begin{lemma}
\label{lem:bipartite-projection}
For every $x\in V(G_i)$, we have $q_x\in\Gamma_i$. Moreover, the following properties hold:
\begin{enumerate}
    \item If $q_x=0$, then $\operatorname{supp}_S(x)\subseteq\{a_1,a_2\}$.
    \item If $q_x$ belongs to the boundary ray of $\Gamma_i$ generated by $q_{b_j}$, where $j\in\{i,i+1\}$, then $\operatorname{supp}_S(x)\subseteq\{a_1,a_2,b_j\}$.
\end{enumerate}
\end{lemma}

\begin{proof}
Since $x\in V(G_i)$, the support of its hitting distribution is contained in $\{a_1,a_2,b_i,b_{i+1}\}$. Indeed, a random walk starting at a vertex of $G_i$ outside $F_i$ must reach the boundary of this face before visiting any other vertex of the skeleton. The same assertion holds trivially for vertices of $F_i$. By the definition of harmonic coordinates and the fact that both poles have zero horizontal projection, we obtain
\[
    q_x=W_S(x,b_i)q_{b_i}
        +W_S(x,b_{i+1})q_{b_{i+1}}.
\]
Since hitting probabilities are nonnegative, we have $q_x\in\Gamma_i$. Furthermore, since $q_{b_i}$ and $q_{b_{i+1}}$ are linearly independent, their coefficients in this expression are uniquely determined by $q_x$. If $q_x=0$, both coefficients must be zero, so only the two poles can belong to $\operatorname{supp}_S(x)$. Similarly, if $q_x$ belongs to the ray generated by one of these two vectors, then the coefficient of the other vector must be zero.
\end{proof}

The preceding lemma restricts the possible supports of vertices belonging to different faces and having identical horizontal projections. We use these restrictions together with \Cref{lem:support-separation} to establish injectivity in $\mathbb R^3$.

\begin{lemma}
\label{lem:bipartite-injectivity}
The points $(p_x)_{x\in V(G)}$ are pairwise distinct.
\end{lemma}

\begin{proof}
Suppose towards a contradiction that two distinct vertices $x,y\in V(G)$ satisfy $p_x=p_y$. Choose indices $i,j$ such that $x\in V(G_i)$ and $y\in V(G_j)$. By \Cref{lem:bipartite-face-injectivity}, we must have $i\neq j$. Since their horizontal projections coincide, \Cref{lem:bipartite-projection} implies that their common projection belongs to $\Gamma_i\cap\Gamma_j$.

If $q_x=q_y=0$, then $\operatorname{supp}_S(x)\cup\operatorname{supp}_S(y)\subseteq\{a_1,a_2\}$. Since the positions of the two poles are distinct, they form an affinely independent family. Otherwise, the cones $\Gamma_i$ and $\Gamma_j$ share a boundary ray generated by some $q_{b_k}$, and their common projection belongs to that ray. By \Cref{lem:bipartite-projection}, we have $\operatorname{supp}_S(x)\cup\operatorname{supp}_S(y)\subseteq\{a_1,a_2,b_k\}$. The positions of these three vertices are affinely independent, since the two poles lie on the vertical axis and $p_{b_k}$ does not.

In both cases, the positions corresponding to the union of the two supports are affinely independent. Moreover, every face of the skeleton is bounded by a cycle of length four, whereas $|S|=m+2\geq 5$. Thus every facial boundary omits at least one vertex of $S$, and the hypotheses of \Cref{lem:support-separation} are satisfied. Consequently, $p_x\neq p_y$, a contradiction.
\end{proof}

We also establish the following property of the representation, which will be useful when applying the geometric reconstruction criteria.

\begin{lemma}
\label{lem:bipartite-axis}
The only vertices whose horizontal projection is zero are $a_1$ and $a_2$.
\end{lemma}

\begin{proof}
By construction, among the vertices of $S$ only the two poles have zero horizontal projection. Suppose that some vertex $x\notin S$ satisfies $q_x=0$. By \Cref{lem:bipartite-projection}, its hitting distribution is supported on $\{a_1,a_2\}$. On the other hand, if $C$ is the connected component of $G-S$ containing $x$, then $\operatorname{supp}_S(x)=N_G(V(C))$ by \Cref{lem:hitting-supports}. Since $G$ is 3-connected, this set contains at least three vertices, a contradiction.
\end{proof}

\subsubsection{Reconstruction of the graph}

We now combine the preceding lemmas with the reconstruction criteria established in \Cref{sec:geometric-reconstruction}.

\begin{lemma}
\label{lem:bipartite-reconstruction}
Let $G$ be a vertex- and arc-colored 3-connected planar graph having a skeleton $G[c]$ isomorphic to $K_{2,m}$ for some $m\geq 3$, and let $H$ be an arbitrary vertex- and arc-colored graph such that $G\equiv_{2\text{-}\mathrm{WL}}H$. Then, for every $x\in V(G)$ and $x'\in V(H)$ satisfying $\chi_G(x,x)=\chi_H(x',x')$, there exists a color-preserving isomorphism $f:G\to H$ such that $f(x)=x'$.
\end{lemma}

\begin{proof}
By \Cref{lem:bipartite-gram,lem:harmonic-gram,lem:bipartite-injectivity}, the points $(p_x)_{x\in V(G)}$ are pairwise distinct and their Gram matrix $P$ belongs to $\mathcal A_G$. Moreover, these points span $\mathbb R^3$, since the vertices of $S_b$ span the horizontal plane and the two poles lie outside this plane. Let $\Pi=\mathbb R^2\times\{0\}$ denote the horizontal plane, and write $p_x=(q_x,h_x)$ for every $x\in V(G)$, where $h_x$ is the vertical coordinate of $p_x$.

Suppose first that there exists a vertex $a$ such that $q_a\neq 0$ and $h_a\neq 0$. Let $T\in\Stab(a)$. Since the label $\chi(a,x)$ determines the diagonal color $\chi(x,x)$, and since $S_b$ is a fiber, $T$ preserves the set of points $\{p_b:b\in S_b\}$. These points span $\Pi$, so $T$ preserves both $\Pi$ and its orthogonal complement $\Pi^\perp$. Consequently, $T$ has the form $T(q,h)=(R(q),\varepsilon h)$, where $R$ is an orthogonal transformation of $\mathbb R^2$ and $\varepsilon\in\{-1,1\}$.

Since $T$ fixes $p_a$, we have $R(q_a)=q_a$ and $\varepsilon h_a=h_a$. As $h_a\neq 0$, we obtain $\varepsilon=1$. Moreover, since $q_a\neq 0$, the transformation $R$ is either the identity or the reflection across the line spanned by $q_a$. Thus $T$ is either the identity or the reflection across the plane spanned by $(q_a,0)$ and $(0,0,1)$. Consequently, $\Stab(a)$ is either trivial or consists of the identity and a single reflection. Applying \Cref{lem:small-stabilizer} with $Y=V(G)$ yields the desired isomorphism, with the image of any prescribed vertex fixed according to its diagonal color.

Suppose now that no such vertex exists. Then every point $p_x$ belongs either to $\Pi$ or to the vertical axis $\Pi^\perp$. By \Cref{lem:bipartite-axis}, the only vertices represented by points on the vertical axis are the two poles $a_1$ and $a_2$. Let $Y=V(G)\setminus S_a$. Since $S_a$ is a fiber, $Y$ is a coherent vertex set. Furthermore, all points corresponding to vertices of $Y$ lie in $\Pi$ and are pairwise distinct. Identifying $\Pi$ with $\mathbb R^2$, we obtain an injective representation of $Y$ whose Gram matrix, extended by zero outside $Y\times Y$, is $D_YPD_Y\in\mathcal A_G$. Since $|V(G)\setminus Y|=2$, \Cref{lem:planar-two-exceptions} again yields the desired isomorphism, completing the proof.
\end{proof}

\subsection{Doubled-cycle skeletons}
\label{sec:doubled-cycles}

We now consider the case where the skeleton $G[c]$ is isomorphic to $C_m^{(2)}$ for some $m\geq 3$. Recall that $C_m^{(2)}$ is obtained from a cycle of length $m$ by replacing each of its edges with two internally vertex-disjoint paths of length two. Let $a_0,\ldots,a_{m-1}$ denote the original vertices of the cycle, and let $B_i$ denote the set of the two subdivision vertices adjacent to both $a_i$ and $a_{i+1}$, where indices are taken modulo $m$. Write $S_a=\{a_0,\ldots,a_{m-1}\}$, $S_b=\bigcup_{i=0}^{m-1}B_i$, and $S=S_a\cup S_b$. Since the skeleton is bicolored, $S_a$ and $S_b$ are fibers of the coherent configuration of $G$. Let $B$ denote the adjacency matrix of the skeleton, extended by zero outside $S\times S$.

As in the preceding subsection, our strategy is to construct an injective geometric representation of the entire graph rather than reconstructing the connected components of $G-S$ independently. The difficulty here is that the abstract skeleton admits independent exchanges of the two subdivision vertices in each set $B_i$. However, in a planar embedding of the skeleton, these choices are related: one subdivision vertex from each set $B_i$ belongs to the boundary of one of the two large faces, while the other belongs to the boundary of the other large face. Recovering this information from stable pair colors is essential for constructing a suitable geometric representation.

The main combinatorial argument of this subsection establishes that the contact relation distinguishes these two families of subdivision vertices. More precisely, we consider contacts between subdivision vertices belonging to different sets $B_i$, and show that the equivalence relation generated by these contacts has exactly two classes, corresponding to the two large faces of the skeleton. The individual classes need not be coherent vertex sets, but their equivalence relation is coherent. As in the exceptional configuration of Case II, this allows us to assign opposite heights to the two classes while preserving the coherence of the Gram matrix.

Our geometric construction places the original vertices $a_i$ on a regular polygon in the horizontal plane. Initially, the two subdivision vertices in $B_i$ are placed at the midpoint of the segment joining the positions of $a_i$ and $a_{i+1}$. We then perturb their positions in two directions: horizontally, away from the center of the polygon, and vertically, according to the equivalence classes to which they belong. The horizontal perturbation ensures that the projections of the two large facial boundaries form strictly convex polygons, while the vertical perturbation distinguishes the two subdivision vertices associated with each original edge.

The proof is organized into four steps.

\begin{itemize}
    \item \textbf{Recovering the two large faces.} We characterize the faces of the skeleton and establish that the equivalence relation generated by contacts between subdivision vertices of different sets $B_i$ has exactly two classes. The main ingredients are 3-connectivity, the exclusion of sufficiently dense bipartite planar minors, and the intersection numbers of the coherent configuration.

    \item \textbf{Constructing a coherent Gram matrix.} We assign coordinates to the original vertices and the subdivision vertices, using the two equivalence classes to determine the signs of the vertical coordinates. We show that the Gram matrix of this representation belongs to $\mathcal A_G$, and extend it harmonically to all vertices of $G$.

    \item \textbf{Establishing injectivity.} For sufficiently small perturbations, we apply \Cref{lem:tutte-disk} to distinguish vertices within each face of the skeleton. We distinguish vertices belonging to the two large faces by their vertical coordinates, and handle the remaining possible coincidences using \Cref{lem:support-separation} and the continuity of the harmonic coordinates.

    \item \textbf{Reconstructing the graph.} Every subdivision vertex of the skeleton is represented by a point lying neither in the horizontal plane nor on its orthogonal axis. Since the original vertices form a coherent set spanning the horizontal plane, we show that the stabilizer of the labeled row of such a subdivision vertex satisfies the hypotheses of \Cref{lem:small-stabilizer}.
\end{itemize}

\subsubsection{Recovering the two large faces}

Fix a planar embedding of $G$ on the sphere, and consider the embedding of the skeleton $G[c]$ inherited from it. For every $i$, the two subdivision vertices in $B_i$, together with $a_i$ and $a_{i+1}$, form a cycle of length four. We first describe the facial boundaries of the skeleton.

\begin{lemma}
\label{lem:doubled-face-structure}
The skeleton $G[c]$ has exactly $m+2$ faces. For each $i$, the cycle formed by $a_i$, $a_{i+1}$, and the two vertices of $B_i$ bounds a face. The remaining two faces are bounded by cycles of length $2m$, each containing all original vertices and exactly one subdivision vertex from each set $B_i$.
\end{lemma}

\begin{proof}
The skeleton is 2-connected. Indeed, deleting a subdivision vertex leaves at least one path of length two between each pair of consecutive original vertices. Deleting an original vertex leaves a connected path of original vertices, together with subdivision vertices adjacent to at least one of the surviving original vertices. Consequently, by \Cref{prop:facial-cycles}, every face of the skeleton is bounded by a cycle.

Consider the cycle of length four formed by $a_i$, $a_{i+1}$, and the two vertices of $B_i$. Deleting these four vertices from the skeleton leaves a connected graph: the remaining original vertices form a subdivided path, and every remaining subdivision vertex is adjacent to at least one of them. By the Jordan curve theorem, all these remaining vertices lie in the same connected region of the complement of the cycle. Moreover, the cycle has no chords in the skeleton. It follows that the other region contains no vertex or edge of the skeleton, and hence is a face.

Since the skeleton has $3m$ vertices and $4m$ edges, \Cref{prop:euler} implies that it has $m+2$ faces. We have already identified $m$ faces bounded by cycles of length four. Every other cycle of the skeleton must contain all original vertices and exactly one subdivision vertex from each set $B_i$: indeed, a cycle not contained in one of the sets $\{a_i,a_{i+1}\}\cup B_i$ must traverse the entire cycle of original vertices. Thus the remaining two faces are bounded by cycles of length $2m$. Finally, each edge belongs to the boundary of exactly one of the quadrilateral faces and exactly one of the two remaining faces. Hence the two remaining facial boundaries contain different subdivision vertices from each set $B_i$.
\end{proof}

We refer to the $m$ quadrilateral faces identified in \Cref{lem:doubled-face-structure} as the \emph{lens faces}, and to the remaining two faces as the \emph{large faces}. Denote the large faces by $D_+$ and $D_-$, and let $S_b^+$ and $S_b^-$ be the sets of subdivision vertices on their respective boundaries. Thus $S_b=S_b^+\cup S_b^-$, and each of these two sets contains exactly one vertex from each $B_i$. At this point, the distinction between $S_b^+$ and $S_b^-$ depends on the chosen planar embedding. Our objective is to recover the equivalence relation on $S_b$ whose classes are these two sets.

Let $L$ be the graph with vertex set $S_b$ in which two subdivision vertices are adjacent if they belong to different sets $B_i$ and are in contact with respect to $S$. By \Cref{lem:contact-relation}, the contact relation is coherent. Furthermore, two subdivision vertices belong to the same set $B_i$ if and only if they have the same two neighbors in the skeleton. This property is determined by the corresponding entry of the square of the adjacency matrix of the skeleton. Consequently, the adjacency relation of $L$ is coherent.

Let $\sim_b$ be the equivalence relation on $S_b$ defined by belonging to the same connected component of $L$, and let $M_b$ denote its indicator matrix, extended by zero outside $S_b\times S_b$. If $B_L$ denotes the adjacency matrix of $L$, also extended by zero, then $(M_b)_{uv}=1$ if and only if $((D_{S_b}+B_L)^n)_{uv}>0$, where $n=|V(G)|$. Thus $M_b\in\mathcal A_G$, and $\sim_b$ is coherent. Since $S_b$ is a single fiber, all equivalence classes of $\sim_b$ have the same cardinality, which we denote by $k$.

\begin{lemma}
\label{lem:doubled-contact-classes}
The equivalence relation $\sim_b$ has exactly two classes, namely $S_b^+$ and $S_b^-$.
\end{lemma}

\begin{proof}
We first show that every equivalence class of $\sim_b$ is contained in either $S_b^+$ or $S_b^-$. Indeed, if two subdivision vertices belonging to different sets $B_i$ are in contact, then a path realizing this contact is contained in the closure of a face of the skeleton. Since the only subdivision vertices on the boundary of a lens face belong to the same set $B_i$, this face must be one of the two large faces. Consequently, every edge of $L$ joins two vertices of $S_b^+$ or two vertices of $S_b^-$. The same therefore holds for every connected component of $L$. In particular, $1\leq k\leq m$.

We will show that neither $k=1$ nor $1<k<m$ is possible.

\smallskip
\noindent\emph{Case 1: $k=1$.}
In this case, no two subdivision vertices belonging to different sets $B_i$ are in contact. We first establish that every subdivision vertex $u\in B_i$ is in contact with some vertex of $S\setminus(B_i\cup\{a_i,a_{i+1}\})$.

Since $G$ is 3-connected, deleting $a_i$ and $a_{i+1}$ leaves a connected graph. Consider a path in this graph from a vertex of $B_i$ to an original vertex different from $a_i$ and $a_{i+1}$. Let $v$ be the first vertex of this path belonging to $S\setminus B_i$, and let $u$ be the last vertex of $B_i$ preceding $v$. The subpath from $u$ to $v$ has all its internal vertices outside $S$. Hence at least one vertex of $B_i$ is in contact with a vertex outside $B_i\cup\{a_i,a_{i+1}\}$.

Whether a pair $(u,v)$ satisfies this contact property is determined by its stable color: the contact relation is coherent, belonging to the same set $B_i$ is a coherent relation, and adjacency in the skeleton is coherent. Since $S_b$ is a single fiber, the number of such contacts is the same for every subdivision vertex. It follows that every subdivision vertex has at least one such contact.

Under the assumption $k=1$, this contact cannot be with a subdivision vertex belonging to another set $B_j$. Consequently, for every subdivision vertex $u\in B_i$, we can choose an original vertex $a_j\notin\{a_i,a_{i+1}\}$ and a path $P_u$ from $u$ to $a_j$ whose internal vertices lie outside $S$.

We claim that the paths $P_u$ are pairwise internally vertex-disjoint. Suppose that two such paths, corresponding to distinct subdivision vertices $u$ and $v$, have a common internal vertex. Then their internal vertices belong to the same connected component $C$ of $G-S$. In particular, $u$ and $v$ are both neighbors of $C$ and are therefore in contact. Since $k=1$, they must belong to the same set $B_i$. But the only face of the skeleton whose boundary contains both vertices of $B_i$ is the corresponding lens face. Consequently, $C$ is contained in this face, and its neighbors in $S$ belong to $B_i\cup\{a_i,a_{i+1}\}$. This contradicts the choice of the path $P_u$.

Consider now the subgraph consisting of the skeleton and the paths $P_u$, for every $u\in S_b$. Since these paths are internally vertex-disjoint and have no internal vertices in $S$, we can contract their internal vertices into their respective subdivision endpoints. This produces a simple bipartite planar minor with bipartition $(S_a,S_b)$. Every subdivision vertex has its two original neighbors in the skeleton and at least one additional original neighbor. Thus this minor has $3m$ vertices and at least $6m$ edges, contradicting the upper bound of $6m-4$ given by \Cref{prop:bipartite-planar}. We conclude that $k\neq 1$.

\smallskip
\noindent\emph{Case 2: $1<k<m$.}
Consider the partition of $S_b^+$ into equivalence classes of $\sim_b$, and the cyclic order of its vertices along the boundary of $D_+$. We first show that this partition is noncrossing, meaning that there do not exist four distinct subdivision vertices $u,v,u',v'$ occurring in this cyclic order, with $u,u'$ in one equivalence class and $v,v'$ in another.

Suppose towards a contradiction that such vertices exist. Since $u$ and $u'$ belong to the same connected component of $L$, there is a path in $L$ between them. The vertices $v,v'$ divide the cyclic order into two intervals, one containing $u$ and the other containing $u'$. Hence some edge of this path joins vertices $w,w'$ belonging to different intervals. In particular, $w,w'$ separate $v$ and $v'$ in the cyclic order. Applying the same argument to a path in $L$ from $v$ to $v'$, we obtain an edge joining vertices $z,z'$ such that $w,z,w',z'$ occur in alternating cyclic order.

The two edges of $L$ correspond to contacts realized by paths in the closure of $D_+$ whose internal vertices lie outside $S$. These paths must intersect by \Cref{prop:alternating-paths}. Since their endpoints belong to distinct equivalence classes, this intersection must occur outside $S$. But then their internal vertices belong to a common connected component of $G-S$, implying a contact between subdivision vertices of the two distinct equivalence classes. Since each large facial boundary contains exactly one vertex from each set $B_i$, these subdivision vertices belong to different sets $B_i$ and are therefore adjacent in $L$. This contradicts the assumption that the two equivalence classes are distinct.

We next show that a noncrossing partition of $S_b^+$ into classes of size $k$, with $1<k<m$, contains a class consisting of $k$ consecutive subdivision vertices in the cyclic order. To see this, cut the cyclic order at an arbitrary position and consider the resulting linear order. Choose an equivalence class whose first and last vertices have minimum distance in this linear order. Suppose that some vertex belonging to another class occurs between two consecutive members of the chosen class. By the noncrossing property, every vertex of this other class must occur between these two members; otherwise the two classes would have alternating vertices. But this other class would then have a strictly smaller distance between its first and last vertices, a contradiction. Hence the chosen class consists of consecutive vertices.

Since $1<k<m$, there exists a subdivision vertex $u\in S_b^+$ such that exactly one of its two neighboring subdivision vertices in the cyclic order belongs to its equivalence class. Suppose that $u\in B_i$. Let $a_i$ and $a_{i+1}$ be its two neighbors in the skeleton. The subdivision vertices of $S_b^+$ adjacent to $a_i$ in the skeleton are $u$ and the preceding subdivision vertex in the cyclic order, whereas those adjacent to $a_{i+1}$ are $u$ and the following subdivision vertex.

Consequently, one of $a_i,a_{i+1}$ has exactly two neighbors in the equivalence class of $u$, while the other has exactly one.  By definition, the entry $(M_bB)_{ua}$ counts the vertices in the equivalence class of $u$ that are adjacent to $a$ in the skeleton. Thus $(M_bB)_{u a_i}$ and $(M_bB)_{u a_{i+1}}$ are different.

On the other hand, the skeleton is bicolored and its arcs from $S_b$ to $S_a$ all have the same stable color. In particular, $\chi(u,a_i)=\chi(u,a_{i+1})$. Since $M_bB\in\mathcal A_G$, the two entries must be equal, a contradiction.

We have excluded all possibilities other than $k=m$. Since every equivalence class is contained in either $S_b^+$ or $S_b^-$, and both sets have cardinality $m$, these two sets are precisely the equivalence classes of $\sim_b$.
\end{proof}

The preceding lemma allows us to distinguish the two large facial boundaries without requiring their subdivision vertices to form different fibers. For every $i$, we can now write $B_i=\{u_i^+,u_i^-\}$, where $u_i^+\in S_b^+$ and $u_i^-\in S_b^-$. The boundaries of the two large faces are therefore the cycles $(a_0,u_0^+,a_1,u_1^+,\ldots,a_{m-1},u_{m-1}^+)$ and $(a_0,u_0^-,a_1,u_1^-,\ldots,a_{m-1},u_{m-1}^-)$. Although the choice of which class receives the positive sign is arbitrary, the relation determining whether two subdivision vertices receive the same sign is coherent.

\subsubsection{A coherent Gram matrix for the skeleton}

We now construct a family of geometric representations depending on a real parameter $t\geq 0$. For each $i$, let $v_i=(\cos(2\pi i/m),\sin(2\pi i/m))\in\mathbb R^2$, and let $r_i=(v_i+v_{i+1})/2$. We assign positions in $\mathbb R^3$ to the vertices of the skeleton by setting
\begin{equation}
    p_{a_i}(t)=(v_i,0),\qquad
    p_{u_i^\pm}(t)=((1+t)r_i,\pm t).
    \label{eq:doubled-boundary-positions}
\end{equation}

At $t=0$, the original vertices form a regular polygon, and the two subdivision vertices corresponding to each original edge coincide at its midpoint. For $t>0$, the subdivision vertices are displaced horizontally away from the center of the polygon and vertically in opposite directions. The parameter $t$ will eventually be chosen sufficiently small to ensure that the resulting harmonic extension is injective.

\begin{lemma}
\label{lem:doubled-gram}
For every $t\geq 0$, the Gram matrix $P_S(t)$ of the points $(p_u(t))_{u\in S}$, extended by zero outside $S\times S$, belongs to $\mathcal A_G$.
\end{lemma}

\begin{proof}
We first consider the horizontal coordinates of the original vertices. Define a graph $L_a$ on vertex set $S_a$ by joining two distinct original vertices if they have a common neighbor in the skeleton. By the definition of $C_m^{(2)}$, this graph is precisely the cycle $(a_0,\ldots,a_{m-1})$. Moreover, its adjacency relation is coherent, since having a common neighbor in the skeleton is determined by the corresponding entry of $B^2$.

Let $P_a$ be the Gram matrix of the points $(v_i)_{i=0}^{m-1}$, extended by zero outside $S_a\times S_a$. As in the proof of \Cref{lem:bipartite-gram}, the distance between two vertices in the cycle $L_a$ is determined by their stable pair color. Since $\langle v_i,v_j\rangle=\cos(2\pi\operatorname{dist}_{L_a}(a_i,a_j)/m)$, and since $S_a$ is coherent, we obtain $P_a\in\mathcal A_G$.

The horizontal coordinates of each subdivision vertex are obtained by taking the average of the coordinates of its two neighbors in the skeleton and multiplying by $1+t$. Let $T_t=D_{S_a}+\frac{1+t}{2}D_{S_b}BD_{S_a}$. The rows of $T_t$ indexed by original vertices preserve their coordinates, while those indexed by subdivision vertices give the coefficients of the corresponding scaled averages. Thus the Gram matrix of the horizontal coordinates of all vertices of $S$, extended by zero outside $S\times S$, is $T_tP_aT_t^{\mathsf T}$. Since $T_t,P_a\in\mathcal A_G$, this matrix belongs to $\mathcal A_G$.

It remains to consider the vertical coordinates. Let $s$ be the column vector indexed by $V(G)$ whose entries are $1$ on $S_b^+$, $-1$ on $S_b^-$, and zero outside $S_b$. By \Cref{lem:doubled-contact-classes}, the matrix $M_b$ indicates whether two subdivision vertices belong to the same one of these two sets. Consequently, $ss^{\mathsf T}=2M_b-J_b$, where $J_b=D_{S_b}JD_{S_b}$. Since both $M_b$ and $J_b$ belong to $\mathcal A_G$, so does $ss^{\mathsf T}$.

Combining the contributions of the horizontal and vertical coordinates, we obtain
\[
    P_S(t)=T_tP_aT_t^{\mathsf T}+t^2(2M_b-J_b)
    \in\mathcal A_G.
\]
\end{proof}

For every $t\geq 0$, we extend the positions prescribed in \cref{eq:doubled-boundary-positions} harmonically to all vertices of $G$, defining $p_x(t)=\sum_{u\in S}W_S(x,u)p_u(t)$. By \Cref{lem:harmonic-gram,lem:doubled-gram}, the Gram matrix $P(t)$ of the resulting representation satisfies $P(t)=W_SP_S(t)W_S^{\mathsf T}\in\mathcal A_G$. Notice also that the hitting probabilities do not depend on $t$. Consequently, the coordinates $p_x(t)$ of every vertex are continuous functions of $t$. We will exploit this property when establishing injectivity.

\subsubsection{Injectivity of the harmonic extension}

We first study the geometry of the positions assigned to the vertices on the boundary of each face of the skeleton. Recall that the lens face corresponding to the original edge between $a_i$ and $a_{i+1}$ is bounded by the cycle $(a_i,u_i^+,a_{i+1},u_i^-)$. Each of the two large faces, on the other hand, is bounded by a cycle alternating between original vertices and subdivision vertices with the same sign.

\begin{lemma}
\label{lem:doubled-face-injectivity}
For all sufficiently small $t>0$, the restriction of the map $x\mapsto p_x(t)$ to the vertices of $G$ contained in the closure of any face of the skeleton is injective.
\end{lemma}

\begin{proof}
Consider first the lens face bounded by $(a_i,u_i^+,a_{i+1},u_i^-)$. We show that the four points assigned to its boundary vertices are affinely independent for every $t>0$. The difference between the points representing the two original vertices is $(v_{i+1}-v_i,0)$, while the difference between the points representing the two subdivision vertices is $(0,0,2t)$. Furthermore, the difference between the midpoint of the two subdivision points and the midpoint of the two original points is $(tr_i,0)$. Since $m\geq 3$, the vector $r_i$ is nonzero and is orthogonal to $v_{i+1}-v_i$. Hence these three difference vectors are linearly independent, proving the affine independence of the four boundary points.

Consequently, there exists an affine map from $\mathbb R^3$ to $\mathbb R^2$ sending these four points to the four vertices of a square in the cyclic order of the facial boundary. Applying \Cref{lem:tutte-disk} to the harmonic coordinates after this affine map establishes injectivity for all vertices contained in the closure of the lens face.

Consider now either of the two large faces. The horizontal projections of its boundary points form the polygon with cyclically ordered vertices $v_0,(1+t)r_0,v_1,(1+t)r_1,\ldots,v_{m-1},(1+t)r_{m-1}$. We claim that this polygon is strictly convex for all sufficiently small $t>0$.

Let $\theta=\pi/m$. Each original vertex has distance one from the origin, while each projected subdivision vertex has distance $(1+t)\cos\theta$. The directions of consecutive boundary points differ by the angle $\theta$. In particular, each polygon edge lies in the angular sector between its two endpoints, and these sectors have pairwise disjoint interiors. Hence the polygon is simple.

At a subdivision vertex, the segment joining its two neighboring original vertices intersects its radial ray at distance $\cos\theta$ from the origin. Since $(1+t)\cos\theta>\cos\theta$, the subdivision vertex lies strictly beyond this segment along its radial ray. At an original vertex, the segment joining its two neighboring subdivision vertices intersects its radial ray at distance $(1+t)\cos^2\theta$. For sufficiently small $t>0$, we have $(1+t)\cos^2\theta<1$. Hence the original vertex also lies strictly beyond the segment joining its neighbors. These inequalities show that every interior angle of the simple polygon is strictly smaller than $\pi$. Thus the polygon is strictly convex.

The horizontal projection is an affine map and therefore commutes with harmonic extension. By \Cref{lem:tutte-disk}, the projected coordinates distinguish all vertices contained in the closure of the large face. In particular, their original positions in $\mathbb R^3$ are also distinct.

Since the argument applies to every lens face and to both large faces, the desired injectivity holds within each face for all sufficiently small $t>0$.
\end{proof}

We next distinguish vertices belonging to different faces of the skeleton. For the two large faces, we will use the signs of the vertical coordinates. Although every subdivision vertex on the boundary of a large face has the same sign, the original vertices have vertical coordinate zero. We must therefore exclude the possibility that a vertex inside a large face has a hitting distribution supported entirely on original vertices.

\begin{lemma}
\label{lem:doubled-large-face-contacts}
Let $C$ be a connected component of $G-S$ contained in one of the two large faces of the skeleton. Then $N_G(V(C))$ contains at least one subdivision vertex.
\end{lemma}

\begin{proof}
Suppose that $C$ is contained in $D_+$ and that all its neighbors in $S$ belong to $S_a$. By 3-connectivity, $C$ has at least three neighbors in $S$. Choose two distinct such neighbors $a_i,a_j$, and let $P$ be a path from $a_i$ to $a_j$ whose internal vertices belong to $V(C)$.

Since the boundary of $D_+$ alternates between original vertices and subdivision vertices, each of the two boundary paths between $a_i$ and $a_j$ contains at least one vertex of $S_b^+$. By \Cref{lem:doubled-contact-classes}, the vertices of $S_b^+$ form a connected component of the contact graph $L$. Hence there exists an edge of $L$ joining a subdivision vertex $u$ on one of these boundary paths to a subdivision vertex $v$ on the other.

Let $Q$ be a path realizing the contact between $u$ and $v$. Since $u,v$ belong to different sets $B_i$ and both lie on the boundary of $D_+$, the path $Q$ is contained in the closure of $D_+$ and has all its internal vertices outside $S$. Moreover, $Q$ cannot intersect $C$, since otherwise at least one of its subdivision endpoints would be a neighbor of $C$, contradicting our assumption.

Thus $P$ and $Q$ are vertex-disjoint paths contained in the closure of the same face, joining alternating pairs of vertices on its boundary. This contradicts \Cref{prop:alternating-paths}. The argument for $D_-$ is analogous.
\end{proof}

An immediate consequence of \Cref{lem:doubled-large-face-contacts} is that, for every $t>0$, all vertices contained in the closure of $D_+$ other than the original vertices have strictly positive vertical coordinates. Indeed, their hitting distributions are supported on the boundary of $D_+$ and assign positive probability to at least one subdivision vertex of $S_b^+$. Since all these subdivision vertices have vertical coordinate $t$, while the original vertices have vertical coordinate zero, the corresponding harmonic coordinates have strictly positive vertical components. Similarly, every vertex contained in the closure of $D_-$ other than the original vertices has a strictly negative vertical coordinate.

We now establish global injectivity by combining this separation of the two large faces with an argument based on the unperturbed configuration at $t=0$.

\begin{lemma}
\label{lem:doubled-injectivity}
For all sufficiently small $t>0$, the points $(p_x(t))_{x\in V(G)}$ are pairwise distinct.
\end{lemma}

\begin{proof}
By \Cref{lem:doubled-face-injectivity}, for all sufficiently small $t>0$, two distinct vertices contained in the closure of a common face receive distinct positions. Furthermore, every vertex in the closure of $D_+$ other than the original vertices has strictly positive vertical coordinate, whereas every vertex in the closure of $D_-$ other than the original vertices has strictly negative vertical coordinate. Since the original vertices have zero vertical coordinate and are represented by pairwise distinct points, no coincidence can occur between distinct vertices belonging to the closures of the two large faces. It remains to distinguish vertices belonging to different faces when at least one of these faces is a lens face.

Let $x,y$ be distinct vertices, and suppose that $x$ belongs to the closure of the lens face bounded by $(a_i,u_i^+,a_{i+1},u_i^-)$. We examine their positions at $t=0$. In this unperturbed configuration, all vertices of $G$ are represented by points in the regular polygon determined by the original vertices. Moreover, since the hitting distribution of $x$ is supported on the boundary of its lens face, the point $p_x(0)$ belongs to the segment joining $(v_i,0)$ and $(v_{i+1},0)$.

If $p_x(0)\neq p_y(0)$, then the continuity of the coordinates implies that $p_x(t)\neq p_y(t)$ for all sufficiently small $t>0$.

Suppose therefore that $p_x(0)=p_y(0)$. The common position belongs to an edge of the regular polygon. Since this edge is an exposed face of the polygon, any convex combination of points of the polygon belonging to that edge can only assign positive coefficients to points that themselves belong to that edge. More explicitly, there exists a linear functional attaining its maximum over the polygon precisely on the segment joining $(v_i,0)$ and $(v_{i+1},0)$. If a convex combination attains this maximum, then every point with a positive coefficient must also attain it.

In the unperturbed configuration, the only vertices of $S$ represented by points on this segment are $a_i,a_{i+1},u_i^+,u_i^-$. Since both $p_x(0)$ and $p_y(0)$ are convex combinations of the prescribed boundary positions, it follows that $\operatorname{supp}_S(x)\cup\operatorname{supp}_S(y)\subseteq\{a_i,a_{i+1},u_i^+,u_i^-\}$.

As established in the proof of \Cref{lem:doubled-face-injectivity}, the points representing these four vertices are affinely independent for every $t>0$. Furthermore, every facial boundary of the skeleton omits at least one vertex of $S$: the lens faces have boundaries of length four, the large faces have boundaries of length $2m$, and $|S|=3m$. Thus the hypotheses of \Cref{lem:support-separation} are satisfied. Applying this lemma to the perturbed boundary positions yields $p_x(t)\neq p_y(t)$ for every $t>0$.

We have therefore shown that every pair of distinct vertices receives distinct positions for all sufficiently small positive values of $t$. Since $G$ is finite, we may choose a common positive upper bound on $t$ for which this property holds simultaneously for every pair of vertices.
\end{proof}

Notice that the unperturbed representation need not be injective, since the two subdivision vertices of every set $B_i$ have the same position at $t=0$. Nevertheless, the unperturbed representation is useful for determining which vertices may coincide after a small perturbation. In particular, coincidences involving a lens face can only occur at positions supported on its four boundary vertices, whose affine independence is restored as soon as $t>0$.

\subsubsection{Reconstruction of the graph}

By \Cref{lem:doubled-gram,lem:doubled-injectivity}, choosing $t>0$ sufficiently small gives an injective representation of the entire graph with a coherent Gram matrix. Unlike in the preceding subsection, we do not need to distinguish two cases according to the existence of a vertex with a sufficiently small stabilizer. Indeed, every subdivision vertex of the skeleton has both a nonzero horizontal projection and a nonzero vertical coordinate. Together with the coherence of $S_a$, this provides the required property directly.

\begin{lemma}
\label{lem:doubled-reconstruction}
Let $G$ be a vertex- and arc-colored 3-connected planar graph having a skeleton $G[c]$ isomorphic to $C_m^{(2)}$ for some $m\geq 3$, and let $H$ be an arbitrary vertex- and arc-colored graph such that $G\equiv_{2\text{-}\mathrm{WL}}H$. Then, for every $x\in V(G)$ and $x'\in V(H)$ satisfying $\chi_G(x,x)=\chi_H(x',x')$, there exists a color-preserving isomorphism $f:G\to H$ such that $f(x)=x'$.
\end{lemma}

\begin{proof}
Fix a sufficiently small $t>0$ such that the representation constructed above is injective. Its Gram matrix belongs to $\mathcal A_G$ by \Cref{lem:harmonic-gram,lem:doubled-gram}. Moreover, the points representing the original vertices span the horizontal plane $\Pi=\mathbb R^2\times\{0\}$, and the subdivision vertices have nonzero vertical coordinates. Hence the entire point configuration spans $\mathbb R^3$.

Choose any subdivision vertex $u\in S_b$. By \cref{eq:doubled-boundary-positions}, we have $p_u(t)=((1+t)r_i,\pm t)$ for some $i$. Since $m\geq 3$, both its horizontal projection and its vertical coordinate are nonzero. Let $T\in\Stab(u)$, where the stabilizer is taken with respect to the representation of all vertices of $G$. Since $S_a$ is coherent, and since the row label $\chi(u,x)$ determines the diagonal color $\chi(x,x)$, the transformation $T$ preserves the set of points representing $S_a$. Consequently, $T$ preserves their linear span $\Pi$ and, by orthogonality, also preserves $\Pi^\perp$.

Since $T$ fixes $p_u(t)$ and preserves the decomposition $\mathbb R^3=\Pi\oplus\Pi^\perp$, it fixes both the horizontal and the vertical components of $p_u(t)$. These two components are nonzero and linearly independent. Thus $T$ fixes pointwise the plane generated by them. The only orthogonal transformations of $\mathbb R^3$ fixing a plane pointwise are the identity and the reflection across that plane. Consequently, $\Stab(u)$ is either trivial or consists of the identity and a single reflection. Applying \Cref{lem:small-stabilizer} with $Y=V(G)$ yields the desired color-preserving isomorphism, with the image of any prescribed vertex fixed according to its diagonal color.
\end{proof}

\subsection{Polyhedral skeletons and their subdivisions}
\label{sec:polyhedral-skeletons}

We now consider the four remaining alternatives of \Cref{prop:classification-type-III}. Unlike the skeletons studied in the preceding two subsections, these skeletons are obtained from the graphs of convex polyhedra, either directly or by replacing their edges with paths of length two. More precisely, the underlying polyhedra are the five Platonic solids, the cuboctahedron, the icosidodecahedron, the rhombic dodecahedron, and the rhombic triacontahedron.

We treat all these alternatives within a common framework. Let $K=G[c]$ and let $S=V(K)$. We denote by $K_0$ the graph of the underlying polyhedron and by $s\in\{0,1,2\}$ the number of subdivision vertices introduced for each edge of $K_0$. Thus, if $s=0$, we have $K=K_0$, whereas if $s\geq 1$, we have $K=K_0^{(s)}$ in the notation of \Cref{sec:classification}. We refer to the vertices inherited from $K_0$ as original vertices and denote their set by $S_0$. The remaining vertices of the skeleton are called subdivision vertices, and their set is denoted by $S_1=S\setminus S_0$.

The classification of Kiefer and Neuen specifies which combinations of $K_0$ and $s$ may occur. If $s=0$, the graph $K_0$ belongs to $\mathcal P\cup\mathcal R\cup\mathcal D$. If $s=1$, it belongs to $\mathcal P\cup\mathcal R$, and if $s=2$, it belongs to $\mathcal P$. In particular, whenever subdivision vertices are present, the underlying polyhedron has regular polygonal faces. Throughout this subsection, we fix a planar embedding of $G$ on the sphere and consider the embedding of the skeleton inherited from it.

Our strategy again consists in constructing a geometric representation of the entire graph by harmonic extension from the skeleton. However, the construction of an appropriate Gram matrix is substantially more involved than in the preceding cases. For complete bipartite and doubled-cycle skeletons, the geometric coordinates could be recovered from distances in suitable cycles. For polyhedral skeletons, we instead use a matrix associated with the underlying convex polyhedron, whose kernel encodes the Euclidean coordinates of its vertices. The symmetries of the polyhedron ensure that this matrix belongs to the coherent algebra, allowing us to recover the Gram matrix of its geometric realization.

The subdivision vertices require additional care. Placing them at the midpoints of the corresponding original edges is sufficient to obtain a preliminary representation, but not to apply Tutte's theorem: the resulting facial boundaries contain consecutive collinear points, and, in the case of double subdivisions, two distinct vertices receive the same position. We overcome these difficulties by perturbing the midpoint positions. As in the case of doubled-cycle skeletons, the perturbations must preserve the coherence of the Gram matrix while ensuring that the boundary of each face admits an affine image forming a strictly convex polygon.

The reconstruction step also differs from the preceding cases. Although an injective representation with a coherent Gram matrix can be obtained for every polyhedral skeleton, the stabilizers of its labeled rows need not satisfy the hypotheses of \Cref{lem:small-stabilizer}. This difficulty is particularly relevant for highly symmetric polyhedra, where nontrivial rotations may preserve the labeled row of every vertex. Rather than attempting to eliminate all these symmetries geometrically, we exploit them to recover the colors of pairs of vertices. In particular, we show how the information contained in one labeled row can be propagated to other rows, and how suitable reflection symmetries determine the colors of individual arcs.

The proof is organized into four steps.

\begin{itemize}
    \item \textbf{Constructing coherent Gram matrices for the underlying polyhedra.} We use a theorem of Izmestiev to express the Euclidean coordinates of the original vertices in terms of the kernel of a matrix belonging to the coherent algebra. This provides a common construction for all nine possible polyhedra, including those that are not vertex-transitive.

    \item \textbf{Representing the subdivision vertices.} We construct perturbed midpoint positions for the subdivision vertices. In the case of double subdivisions, we use the contact relation to distinguish the two subdivision vertices corresponding to each original edge. We then show that the resulting Gram matrix belongs to $\mathcal A_G$.

    \item \textbf{Establishing injectivity.} We combine \Cref{lem:tutte-disk,lem:support-separation} with the geometry of the polyhedron and a continuity argument. This establishes the injectivity of the harmonic extension for sufficiently small perturbations.

    \item \textbf{Reconstructing the graph.} For double subdivisions, we show that a subdivision vertex satisfies the hypotheses of \Cref{lem:small-stabilizer}. For the remaining cases, we develop additional reconstruction arguments based on the orthogonal symmetries of the underlying polyhedron and the intersection numbers of the coherent configuration.
\end{itemize}

\subsubsection{Coherent Gram matrices for polyhedral cores}
\label{sec:polyhedral-gram}

We first recover the graph $K_0$ of the underlying polyhedron from the stable $2$-WL coloring. If $s=0$, its vertex set is the coherent set $S$. If $s\geq 1$, the skeleton is bicolored, and the sets $S_0$ and $S_1$ are its two fibers. Thus $S_0$ is coherent in every case, and so is $S_1$.

Let $A_K$ denote the adjacency matrix of the skeleton, extended by zero outside $S\times S$. We also denote by $A_0$ the adjacency matrix of $K_0$, extended by zero outside $S_0\times S_0$.

\begin{lemma}
\label{lem:polyhedral-core-adjacency}
The matrix $A_0$ belongs to $\mathcal A_G$.
\end{lemma}

\begin{proof}
If $s=0$, then $A_0=A_K$, so the assertion follows from the definition of the skeleton. Suppose that $s\geq 1$. Two distinct original vertices are adjacent in $K_0$ if and only if they have a common neighbor in $K$. Since $S_0$ is coherent and $A_K^2\in\mathcal A_G$, this property is determined by their stable pair color. Consequently, the adjacency relation of $K_0$ is coherent, and hence $A_0\in\mathcal A_G$.
\end{proof}

Let $Q\subseteq\mathbb R^3$ be the usual symmetric convex realization of the polyhedron whose graph is $K_0$, centered at the origin. For every $u\in S_0$, denote by $v_u\in\mathbb R^3$ the corresponding vertex of $Q$. Let $V$ be the matrix in $\mathbb R^{S_0\times 3}$ whose row indexed by $u$ is $v_u^{\mathsf T}$.

Our objective is to show that the Gram matrix $VV^{\mathsf T}$, extended by zero outside $S_0\times S_0$, belongs to $\mathcal A_G$. To this end, we use a result of Izmestiev relating the coordinates of a convex polyhedron to a matrix supported on the edges of its graph.

For a convex polyhedron $Q$ containing the origin in its interior, its \emph{polar polyhedron} is defined by $Q^\circ=\{z\in\mathbb R^3:\langle v_u,z\rangle\leq 1\text{ for every }u\in S_0\}$. More generally, for a vector $\mathbf r=(r_u)_{u\in S_0}$ sufficiently close to the all-ones vector $\mathbf 1$, let
\[
    Q^\circ(\mathbf r)
    =
    \{z\in\mathbb R^3:
      \langle v_u,z\rangle\leq r_u
      \text{ for every }u\in S_0\}.
\]
Thus $Q^\circ(\mathbf 1)=Q^\circ$, and varying the coordinates of $\mathbf r$ moves the supporting planes of the polar polyhedron while preserving their normal directions.

The \emph{Izmestiev matrix} $L_Q$ of $Q$ is the negative Hessian of the volume of $Q^\circ(\mathbf r)$ evaluated at $\mathbf r=\mathbf 1$, that is,
\[
    (L_Q)_{uv}
    =
    -\left.
    \frac{\partial^2\operatorname{vol}(Q^\circ(\mathbf r))}
         {\partial r_u\partial r_v}
    \right|_{\mathbf r=\mathbf 1}.
\]

We use the following properties of this matrix.

\begin{proposition}[Izmestiev; {\cite[Theorem~2.4]{izm}}]
\label{prop:izmestiev}
Let $Q$ be a full-dimensional convex polyhedron in $\mathbb R^3$ containing the origin in its interior, let $K_0$ be its graph, and let $V$ be the matrix whose rows are the coordinates of its vertices. Then the Izmestiev matrix $L_Q$ is symmetric, $(L_Q)_{uv}=0$ whenever $u\neq v$ and $\{u,v\}\notin E(K_0)$, and $\ker L_Q=\operatorname{col}(V)$.
\end{proposition}

Here $\operatorname{col}(V)$ denotes the column space of $V$. In particular, since $Q$ is full-dimensional, the kernel of $L_Q$ has dimension three.

The crucial feature of the Izmestiev matrix is that its nonzero off-diagonal entries occur only on edges of the polyhedron, while its kernel contains precisely the three-dimensional information required to recover the vertex coordinates. We next show that, for the polyhedra under consideration, its entries are determined by stable pair colors.

Let $\mathcal O(Q)$ denote the group of orthogonal transformations of $\mathbb R^3$ preserving $Q$. The nine polyhedra appearing in our classification are all edge-transitive under their orthogonal symmetry groups; see~\cite{goering-winter}. The five Platonic solids, the cuboctahedron, and the icosidodecahedron are also vertex-transitive. The rhombic dodecahedron and the rhombic triacontahedron each have two vertex orbits, distinguished by their degrees in $K_0$.

Recall that the cuboctahedron and the icosidodecahedron can be obtained by taking the convex hull of the edge midpoints of a regular cube and a regular dodecahedron, respectively. This operation is called \emph{rectification}. The rhombic dodecahedron and the rhombic triacontahedron are their respective polar duals. The vertices of these two dual polyhedra correspond to the faces of the rectified polyhedra, which have two different sizes. In particular, the vertex orbits of the rhombic dodecahedron have degrees three and four, whereas those of the rhombic triacontahedron have degrees three and five.

\begin{lemma}
\label{lem:polyhedral-izmestiev-coherent}
The Izmestiev matrix $L_Q$, extended by zero outside $S_0\times S_0$, belongs to $\mathcal A_G$.
\end{lemma}

\begin{proof}
Every transformation in $\mathcal O(Q)$ induces a permutation of the vertices of $Q$. The corresponding permutation of the coordinates of $\mathbf r$ preserves the function $\mathbf r\mapsto\operatorname{vol}(Q^\circ(\mathbf r))$, since orthogonal transformations preserve volume. Consequently, the entries of its Hessian at $\mathbf 1$ are invariant under the induced action of $\mathcal O(Q)$ on ordered pairs of vertices.

Since $L_Q$ is symmetric and $Q$ is edge-transitive, all off-diagonal entries of $L_Q$ corresponding to edges of $K_0$ have a common value $\beta$. By \Cref{prop:izmestiev}, all other off-diagonal entries are zero. Furthermore, the diagonal entries are constant on vertex orbits of $\mathcal O(Q)$. For the polyhedra under consideration, these orbits are determined by the degree of a vertex in $K_0$.

For each degree $j$ occurring in $K_0$, let $U_j=\{u\in S_0:\deg_{K_0}(u)=j\}$. Since $A_0\in\mathcal A_G$ by \Cref{lem:polyhedral-core-adjacency}, the degree of an original vertex in $K_0$ is determined by its diagonal color. Hence every $U_j$ is coherent. We can therefore write
\[
    L_Q=\beta A_0+\sum_j\alpha_jD_{U_j},
\]
where $\alpha_j$ is the common diagonal entry associated with vertices of degree $j$. All matrices appearing in this expression belong to $\mathcal A_G$, proving the assertion.
\end{proof}

It remains to recover the Gram matrix of the original vertices from the kernel of $L_Q$. In general, knowing the column space of a coordinate matrix does not determine its Gram matrix. For the symmetric realizations considered here, however, the symmetries of the polyhedron imply that the three coordinate directions are equivalent in the following precise sense.

\begin{lemma}
\label{lem:polyhedral-isotropic}
There exists a real number $\alpha>0$ such that $V^{\mathsf T}V=\alpha I_3$.
\end{lemma}

\begin{proof}
Let $T\in\mathcal O(Q)$. Since $T$ permutes the vertices of $Q$, we have $T(V^{\mathsf T}V)T^{\mathsf T}=V^{\mathsf T}V$. Thus the symmetric matrix $V^{\mathsf T}V$ commutes with every orthogonal symmetry of $Q$.

Suppose that $V^{\mathsf T}V$ is not a scalar multiple of the identity. Since it is a real symmetric matrix of order three, it has an eigenspace of dimension one. This eigenspace must be invariant under every transformation in $\mathcal O(Q)$.

However, each of the nine polyhedra admits rotations of order three around at least two distinct axes. For the Platonic solids this follows from their usual rotational symmetries, and for their rectifications and polar duals these symmetries are inherited from the corresponding regular polyhedra. The only invariant real line of a rotation of order three is its rotation axis. Consequently, two such rotations around distinct axes have no common invariant line. This is a contradiction.

Hence $V^{\mathsf T}V=\alpha I_3$ for some $\alpha\in\mathbb R$. Since $V$ has rank three, the matrix $V^{\mathsf T}V$ is positive definite, so $\alpha>0$.
\end{proof}

\begin{lemma}
\label{lem:polyhedral-core-gram}
The Gram matrix $P_0$ of the points $(v_u)_{u\in S_0}$, extended by zero outside $S_0\times S_0$, belongs to $\mathcal A_G$.
\end{lemma}

\begin{proof}
Let $\Pi_0$ denote the matrix of the orthogonal projection onto the kernel of $L_Q$ considered as an operator on $\mathbb R^{S_0}$. By \Cref{prop:izmestiev}, this kernel is $\operatorname{col}(V)$. Since $V$ has full column rank, the matrix of the orthogonal projection onto its column space is $V(V^{\mathsf T}V)^{-1}V^{\mathsf T}$. By \Cref{lem:polyhedral-isotropic}, we therefore have $\Pi_0=\alpha^{-1}VV^{\mathsf T}$.

On the other hand, since $L_Q$ is symmetric, its orthogonal projection onto the kernel can be expressed as a polynomial in $L_Q$. More precisely, writing $\operatorname{spec}(L_Q)$ for the set of eigenvalues of its restriction to $\mathbb R^{S_0}$, the projection, extended by zero outside $S_0\times S_0$, is given by
\[
    \Pi_0=
    \prod_{\lambda\in\operatorname{spec}(L_Q)\setminus\{0\}}
    \left(D_{S_0}-\frac{1}{\lambda}L_Q\right).
\]
Indeed, this polynomial takes value one at zero and vanishes at every nonzero eigenvalue of $L_Q$. Since $D_{S_0},L_Q\in\mathcal A_G$ by \Cref{lem:polyhedral-izmestiev-coherent}, we obtain $\Pi_0\in\mathcal A_G$. Consequently, $P_0=\alpha\Pi_0\in\mathcal A_G$.
\end{proof}

The preceding lemma provides a coherent Gram matrix for the usual Euclidean realization of each of the nine possible underlying polyhedra. Notice that we do not require this realization to be obtained from an eigenspace of the adjacency matrix alone. The diagonal term in the expression for the Izmestiev matrix allows us to handle polyhedra having more than one vertex orbit within the same construction.

\subsubsection{Geometric representations of subdivided skeletons}
\label{sec:polyhedral-subdivisions}

If $s=0$, the representation of the original vertices constructed above already provides a coherent Gram matrix for the entire skeleton. We now extend this construction to the cases $s=1$ and $s=2$.

For every edge $\{a,b\}\in E(K_0)$, let $B_{ab}\subseteq S_1$ denote the set of its subdivision vertices. Thus $|B_{ab}|=s$, and every vertex of $B_{ab}$ is adjacent in the skeleton to precisely $a$ and $b$. In particular, $B_{ab}=\emptyset$ when $s=0$. We first describe the faces of the subdivided skeleton, since their boundaries determine the geometric conditions that our representation must satisfy.

\begin{lemma}
\label{lem:polyhedral-subdivision-faces}
In every planar embedding of $K$, its faces are of the following forms:
\begin{enumerate}
    \item Faces corresponding to the faces of $K_0$, whose boundaries are obtained by replacing each original edge by one of its subdivision paths if $s\geq 1$.

    \item If $s=2$, quadrilateral faces bounded by the two paths replacing an original edge.
\end{enumerate}
Moreover, in the case $s=2$, there is exactly one quadrilateral face of the second form for each edge of $K_0$.
\end{lemma}

\begin{proof}
By Balinski's theorem~\cite{balinski}, the graph $K_0$ of a convex three-dimensional polyhedron is 3-connected. Its planar embedding is therefore unique up to homeomorphism by \Cref{prop:whitney}. The assertions are immediate if $s=0$ or $s=1$, since subdividing an edge does not change the faces of an embedding.

Suppose that $s=2$, and consider an original edge $\{a,b\}$ with subdivision vertices $u,v$. The vertices $a,u,b,v$ form a cycle of length four. Deleting these four vertices from $K$ leaves a connected graph: the remaining original vertices are connected by the 3-connectivity of $K_0$, and every remaining subdivision vertex has at least one surviving original neighbor. Consequently, all vertices of $K$ outside this cycle lie in the same connected region of its complement. Since the cycle has no chords in $K$, the other region is a face of $K$.

This proves that every original edge gives rise to a quadrilateral face bounded by its two subdivision paths. Deleting one of the two paths associated with each original edge merges its quadrilateral face with an incident face, without merging two distinct original faces. The resulting graph is a subdivision of $K_0$. Suppressing its subdivision vertices gives a planar embedding of $K_0$. By the uniqueness of this embedding, all faces other than the quadrilateral faces correspond to the faces of $K_0$, with each original edge replaced by one of its two subdivision paths.
\end{proof}

We call the faces of the first form \emph{original faces} and, when $s=2$, the quadrilateral faces of the second form \emph{lens faces}.

We begin with a preliminary representation of the skeleton. Each original vertex $a\in S_0$ is placed at $v_a$, and each subdivision vertex $u\in B_{ab}$ is placed at the midpoint $m_{ab}=(v_a+v_b)/2$. Denote these preliminary positions by $p_u(0)$ for $u\in S$.

This representation has two disadvantages. First, every subdivision vertex lies on the segment joining its two original neighbors, so the boundaries of original faces contain consecutive collinear points. Second, when $s=2$, the two vertices of $B_{ab}$ receive identical positions. We overcome both difficulties by introducing a perturbation depending on a real parameter $t>0$.

In the case of simple subdivisions, it suffices to move every subdivision vertex radially away from the origin. In the case of double subdivisions, we also need to move the two subdivision vertices associated with an original edge in different directions. To determine these directions while preserving coherence, we use the contact relation introduced at the beginning of this section.

Suppose for the moment that $s=2$. For a subdivision vertex $u\in B_{ab}$, define $\mathcal N_u$ to be the set of vertices $w\in S\setminus(B_{ab}\cup\{a,b\})$ that are in contact with $u$ with respect to $S$.

\begin{lemma}
\label{lem:polyhedral-subdivision-contacts}
Suppose that $s=2$. For every subdivision vertex $u\in S_1$, the set $\mathcal N_u$ is nonempty. Moreover, the relation on $S_1\times S$ defined by $w\in\mathcal N_u$ is coherent.
\end{lemma}

\begin{proof}
Consider an original edge $\{a,b\}$ and its two subdivision vertices. By 3-connectivity, $G-\{a,b\}$ is connected. Since $K_0$ has at least four vertices, there exists a path in $G-\{a,b\}$ from a vertex of $B_{ab}$ to an original vertex different from $a$ and $b$. Consider the first vertex $w$ of this path belonging to $S\setminus B_{ab}$, and the last vertex $u$ of $B_{ab}$ preceding $w$. The subpath between $u$ and $w$ has all its internal vertices outside $S$, and $w\notin B_{ab}\cup\{a,b\}$. Hence $\mathcal N_u$ is nonempty for at least one vertex $u\in B_{ab}$.

By \Cref{lem:contact-relation}, the contact relation is coherent. Moreover, for two subdivision vertices, belonging to the same set $B_{ab}$ is equivalent to having the same two neighbors in the skeleton, which is determined by the corresponding entry of $A_K^2$. The relation of being an original neighbor of a subdivision vertex is also coherent, since it is determined by adjacency in the skeleton. It follows that the relation defined by $w\in\mathcal N_u$ is coherent.

Since $S_1$ is a single fiber, the cardinality of $\mathcal N_u$ is the same for every subdivision vertex $u$. The preceding argument establishes that this common cardinality is positive.
\end{proof}

For each subdivision vertex $u\in B_{ab}$, define a point $z_u\in\mathbb R^3$ as follows. If $s=1$, let $z_u=m_{ab}$. If $s=2$, let $z_u$ be the average of the preliminary positions of the vertices of $\mathcal N_u$, namely $z_u=|\mathcal N_u|^{-1}\sum_{w\in\mathcal N_u}p_w(0)$.

For every $t\geq 0$, the original vertices retain their positions $p_a(t)=v_a$ for every $a\in S_0$. The position of a subdivision vertex $u\in B_{ab}$ is defined by
\begin{equation}
    p_u(t)=(1+t)m_{ab}+t^2(z_u-m_{ab}),
    \label{eq:polyhedral-perturbation}
\end{equation}
In particular, when $s=0$, the representation is independent of $t$.

The term $tm_{ab}$ moves the subdivision vertex away from the original edge in the radial direction. Its purpose is to ensure strict convexity of the projected boundaries of the original faces. The term $t^2(z_u-m_{ab})$ is needed only for double subdivisions, where it distinguishes the two vertices of $B_{ab}$. Using a term of order $t^2$ ensures that this second perturbation does not interfere with the strict convexity created by the first one when $t$ is sufficiently small.

We first establish the geometric property of the points $z_u$ that makes the second perturbation useful.

\begin{lemma}
\label{lem:polyhedral-opposite-contacts}
Suppose that $s=2$, and let $u,v$ be the two subdivision vertices associated with an original edge $\{a,b\}$. Then $z_u$ and $z_v$ lie in distinct open half-spaces bounded by the linear plane $\operatorname{span}\{v_a,v_b\}$.
\end{lemma}

\begin{proof}
By \Cref{lem:polyhedral-subdivision-faces}, the subdivision vertex $u$ belongs to the boundary of exactly one lens face and one original face. Every contact between $u$ and a vertex of $\mathcal N_u$ must be realized within the closure of the latter face, since all boundary vertices of the lens face belong to $B_{ab}\cup\{a,b\}$. Similarly, every contact defining $\mathcal N_v$ is realized within the closure of the original face incident with the other subdivision path.

Let $F_1$ and $F_2$ be the two faces of $Q$ incident with the edge joining $v_a$ and $v_b$, corresponding to these two original faces of the skeleton. Since the origin lies in the interior of $Q$, we can choose linear functionals $\ell_1,\ell_2:\mathbb R^3\to\mathbb R$ such that $\ell_i(x)\leq 1$ for every $x\in Q$ and $F_i=\{x\in Q:\ell_i(x)=1\}$ for $i\in\{1,2\}$.

The intersection $F_1\cap F_2$ is exactly the segment joining $v_a$ and $v_b$. Consequently, $\ell_1-\ell_2$ is strictly positive on $F_1\setminus F_2$ and strictly negative on $F_2\setminus F_1$. Moreover, $\ell_1-\ell_2$ vanishes at $v_a$ and $v_b$. Since these two vectors are linearly independent, its kernel is precisely the plane $\operatorname{span}\{v_a,v_b\}$. Here linear independence follows from the fact that the origin lies in the interior of $Q$: each ray from the origin meets the boundary of $Q$ at exactly one point, and no edge of $Q$ contains the origin.

Every preliminary position $p_w(0)$ with $w\in\mathcal N_u$ belongs to $F_1\setminus F_2$. Indeed, the only vertices of the skeleton whose preliminary positions lie on the common edge are $a,b$ and the two subdivision vertices in $B_{ab}$, which are excluded from $\mathcal N_u$. Similarly, every preliminary position associated with $\mathcal N_v$ belongs to $F_2\setminus F_1$. Since $z_u$ and $z_v$ are averages of their respective preliminary positions, linearity gives $(\ell_1-\ell_2)(z_u)>0$ and $(\ell_1-\ell_2)(z_v)<0$. This proves the assertion.
\end{proof}

We next show that the perturbations preserve the coherence of the Gram matrix. To this end, we express every prescribed position as a linear combination of the original vertex positions, with coefficients given by matrices in $\mathcal A_G$.

Define $M=\frac12 D_{S_1}A_KD_{S_0}$. The row of $M$ indexed by a subdivision vertex $u\in B_{ab}$ has entries $1/2$ in columns $a$ and $b$, and zero elsewhere. Thus $M$ represents the operation of taking the midpoint of the two original neighbors of each subdivision vertex. The matrix $T_0=D_{S_0}+M$ represents the preliminary positions of all vertices of $S$ as linear combinations of the original positions.

If $s=2$, let $N$ be the indicator matrix of the relation defined by $w\in\mathcal N_u$. By \Cref{lem:polyhedral-subdivision-contacts}, $N\in\mathcal A_G$, and all its rows indexed by $S_1$ have the same positive sum $\kappa$. Let $C=\kappa^{-1}N$. Then the row of $CT_0$ indexed by $u$ gives the coefficients expressing $z_u$ as a linear combination of the original vertex positions.

\begin{lemma}
\label{lem:polyhedral-subdivision-gram}
For every $t\geq 0$, the Gram matrix $P_S(t)$ of the prescribed positions $(p_u(t))_{u\in S}$, extended by zero outside $S\times S$, belongs to $\mathcal A_G$.
\end{lemma}

\begin{proof}
If $s=0$, then $P_S(t)=P_0$ for every $t\geq 0$, and the assertion is precisely \Cref{lem:polyhedral-core-gram}. If $s=1$, the second perturbation term in \cref{eq:polyhedral-perturbation} vanishes, so the matrix of coefficients expressing the prescribed positions in terms of the original positions is $T_t=D_{S_0}+(1+t)M$.

If $s=2$, the definition of the points $z_u$ and \cref{eq:polyhedral-perturbation} give the coefficient matrix $T_t=D_{S_0}+(1+t)M+t^2(CT_0-M)$. In both cases, $T_t\in\mathcal A_G$, since it is obtained from matrices belonging to the coherent algebra by linear combinations and ordinary matrix products.

Since $P_0$ is the Gram matrix of the original positions, extended by zero outside $S_0\times S_0$, the Gram matrix of the perturbed positions is $P_S(t)=T_tP_0T_t^{\mathsf T}$. By \Cref{lem:polyhedral-core-gram} and the closure properties of the coherent algebra, we conclude that $P_S(t)\in\mathcal A_G$.
\end{proof}

For every $t\geq 0$, we now extend the prescribed positions harmonically to all vertices of $G$, setting $p_x(t)=\sum_{u\in S}W_S(x,u)p_u(t)$ for every $x\in V(G)$. By \Cref{lem:harmonic-gram,lem:polyhedral-subdivision-gram}, the Gram matrix of this representation satisfies $P(t)=W_SP_S(t)W_S^{\mathsf T}\in\mathcal A_G$. Since the hitting probabilities are independent of $t$, every coordinate of every point $p_x(t)$ is a polynomial in $t$ of degree at most two, and hence is continuous. When $s=0$, the entire harmonic representation is independent of $t$.

\subsubsection{Injectivity of harmonic extensions}
\label{sec:polyhedral-injectivity}

We now establish the injectivity of the harmonic representation constructed above. As in the case of doubled-cycle skeletons, we first distinguish vertices belonging to the closure of a common face of the skeleton, and then consider possible coincidences between vertices belonging to different faces.

We begin by showing that the perturbation makes the boundary positions corresponding to each original edge affinely independent.

\begin{lemma}
\label{lem:polyhedral-edge-independence}
For all sufficiently small $t>0$, and for every original edge $\{a,b\}\in E(K_0)$, the family of points corresponding to $\{a,b\}\cup B_{ab}$ is affinely independent.
\end{lemma}

\begin{proof}
Write $m=m_{ab}$. Since the origin lies strictly inside $Q$, the vectors $v_a$ and $v_b$ are linearly independent: otherwise the edge joining them would either contain the origin or have both endpoints on the same ray from the origin, neither of which is possible for an edge of a convex polyhedron containing the origin in its interior. Consequently, the vectors $v_b-v_a$ and $m$ are linearly independent.

If $s=0$, the assertion follows from the fact that the two endpoints of the edge are distinct. If $s=1$, let $u$ be its subdivision vertex. Then $p_u(t)-m=tm$, which is not collinear with $v_b-v_a$ for any $t>0$. Hence the three points are affinely independent.

Suppose that $s=2$, and let $u,v$ be the two subdivision vertices. The four points are affinely independent if and only if the vectors $v_b-v_a$, $p_u(t)-m$, and $p_v(t)-m$ are linearly independent. By \cref{eq:polyhedral-perturbation} and multilinearity of the determinant, we have
\[
\begin{aligned}
    &\det(v_b-v_a,p_u(t)-m,p_v(t)-m)\\
    &\qquad =
    t^3\det(v_b-v_a,m,z_v-z_u)+O(t^4).
\end{aligned}
\]
By \Cref{lem:polyhedral-opposite-contacts}, the points $z_u$ and $z_v$ lie in opposite open half-spaces bounded by $\operatorname{span}\{v_a,v_b\}$. Hence $z_v-z_u$ does not belong to this plane. Since $v_b-v_a$ and $m$ span the plane, the coefficient of $t^3$ is nonzero. Therefore, the determinant is nonzero for all sufficiently small $t>0$. Since the polyhedron has finitely many edges, we may choose a common positive upper bound on $t$ for which the desired affine independence holds simultaneously for every original edge.
\end{proof}

We next examine the projected positions of the boundary vertices of an original face. If $s=0$, its vertices are already the vertices of a strictly convex polygon. Otherwise, the underlying polyhedron has regular faces, and the radial perturbation ensures that the subdivision vertices are no longer collinear with their original neighbors.

\begin{lemma}
\label{lem:polyhedral-face-convexity}
For all sufficiently small $t>0$, the prescribed positions of the boundary vertices of every original face of the skeleton admit an affine image forming a strictly convex polygon in their facial order.
\end{lemma}

\begin{proof}
Let $F$ be an original face of the skeleton, and let $F_0$ be the corresponding face of $Q$. If $s=0$, the assertion follows from the convexity of $F_0$. Suppose that $s\geq 1$, and let $\pi_F$ denote the orthogonal projection onto the affine plane containing $F_0$.

The face $F_0$ is a regular polygon. Let $o_F$ be its center, which is also the orthogonal projection of the origin onto its affine plane. This follows from the rotational symmetry of $Q$ around the line through the origin and the center of $F_0$.

Consider an original edge $\{a,b\}$ on the boundary of $F_0$, and let $u$ be the subdivision vertex of this edge belonging to the boundary of $F$. Writing $m=m_{ab}$, we obtain from \cref{eq:polyhedral-perturbation} that $\pi_F(p_u(t))=m+t(m-o_F)+O(t^2)$. The vector $m-o_F$ is perpendicular to the edge within the plane of $F_0$ and points away from the interior of the polygon. Consequently, the displacement of the projected subdivision vertex away from the line through $v_a$ and $v_b$ has a strictly positive outward component of order $t$, which cannot be canceled by the perturbation of order $t^2$.

At $t=0$, the projected facial boundary is precisely the boundary of $F_0$, with an additional point at the midpoint of each edge. The original vertices already have interior angles strictly smaller than $\pi$. By continuity, the corresponding turns remain strictly convex for sufficiently small positive values of $t$. At each subdivision vertex, the preceding outward displacement creates a strictly convex turn, since the vertex is moved away from the interior across the line joining its two original neighbors.

Furthermore, at $t=0$, nonconsecutive boundary segments are disjoint. Since there are finitely many such segments, they remain disjoint for sufficiently small perturbations. The perturbed projected polygon is therefore simple and all its turns are strictly convex. Consequently, it is strictly convex, as desired.

The assertion holds simultaneously for all original faces by taking a sufficiently small common value of $t$.
\end{proof}

We can now apply the harmonic embedding results to all faces of the skeleton.

\begin{lemma}
\label{lem:polyhedral-local-injectivity}
For all sufficiently small $t>0$, the restriction of $x\mapsto p_x(t)$ to the vertices of $G$ contained in the closure of any face of the skeleton is injective.
\end{lemma}

\begin{proof}
Consider first an original face. By \Cref{lem:polyhedral-face-convexity}, its boundary positions admit an affine image forming a strictly convex polygon in their facial order. Every vertex inside the face has all its neighbors in the closure of that face. Hence the restriction of the harmonic representation to this region is the harmonic extension of the prescribed facial boundary positions.

Since affine maps commute with convex combinations, the images of these harmonic coordinates form a harmonic drawing with a strictly convex boundary. By \Cref{lem:tutte-disk}, this drawing is injective, and therefore the original three-dimensional representation is injective on the vertices contained in the closure of the face.

If $s=2$, consider a lens face corresponding to an original edge $\{a,b\}$. By \Cref{lem:polyhedral-edge-independence}, its four boundary positions are affinely independent for sufficiently small $t>0$. Consequently, there exists an affine map sending them to the vertices of a square in their facial order. Applying \Cref{lem:tutte-disk} after this affine map establishes injectivity within the lens face as well.
\end{proof}

It remains to distinguish vertices belonging to different faces. To this end, we consider the preliminary representation at $t=0$, where the original faces of the skeleton are represented within the corresponding faces of $Q$, while every lens face is represented within the corresponding original edge of $Q$.

The important property of this preliminary representation is that coincidences between points belonging to different faces of the skeleton can occur only on a common edge or vertex of the underlying polyhedron. Such coincidences impose restrictions on the supports of the corresponding hitting distributions, which allow us to apply \Cref{lem:support-separation}.

\begin{lemma}
\label{lem:polyhedral-global-injectivity}
For all sufficiently small $t>0$, the points $(p_x(t))_{x\in V(G)}$ are pairwise distinct.
\end{lemma}

\begin{proof}
By \Cref{lem:polyhedral-local-injectivity}, we may restrict our attention to distinct vertices $x,y$ that do not belong to the closure of a common face of the skeleton. Choose faces $F_x$ and $F_y$ whose closures contain $x$ and $y$, respectively.

Associate with each original face of the skeleton the corresponding polygonal face of $Q$, and with each lens face the corresponding edge of $Q$. Denote by $Q_x$ and $Q_y$ the faces of $Q$ associated with $F_x$ and $F_y$ in this manner. Since harmonic coordinates are convex combinations of boundary positions, we have $p_x(0)\in Q_x$ and $p_y(0)\in Q_y$.

If $p_x(0)\neq p_y(0)$, continuity implies that $p_x(t)\neq p_y(t)$ for all sufficiently small $t>0$. Suppose therefore that $p_x(0)=p_y(0)$. Since $F_x$ and $F_y$ are distinct faces of the skeleton, the corresponding faces $Q_x$ and $Q_y$ of $Q$ are distinct. Their intersection is consequently either an original vertex or an original edge of $Q$.

Let $R=Q_x\cap Q_y$. Since $R$ is a face of a convex polyhedron, there exists a linear functional attaining its maximum over $Q$ precisely on $R$. All preliminary boundary positions belong to $Q$. Therefore, a convex combination of these positions can belong to $R$ only if every position receiving a positive coefficient also belongs to $R$.

Applying this observation to the two hitting distributions gives
\[
    \operatorname{supp}_S(x)\cup\operatorname{supp}_S(y)
    \subseteq\{u\in S:p_u(0)\in R\}.
\]
If $R$ is an original vertex, the right-hand side consists of a single vertex of the skeleton. If $R$ is an original edge with endpoints $a,b$, the right-hand side is precisely $\{a,b\}\cup B_{ab}$. By \Cref{lem:polyhedral-edge-independence}, the perturbed positions of these vertices are affinely independent for all sufficiently small $t>0$.

Finally, every face of the skeleton is bounded by a cycle omitting at least one vertex of $S$. Indeed, the corresponding original face omits at least one original vertex, and a lens face contains only two original vertices and their subdivision vertices. Thus the hypotheses of \Cref{lem:support-separation} are satisfied. Since the union of the supports of $x$ and $y$ is represented by an affinely independent family of points, we obtain $p_x(t)\neq p_y(t)$.

For every pair of distinct vertices, we have therefore established that their positions are distinct for all sufficiently small positive values of $t$. Since $G$ is finite, we can choose a common sufficiently small value of $t$ for which all points are pairwise distinct.
\end{proof}

Combining \Cref{lem:polyhedral-subdivision-gram,lem:polyhedral-global-injectivity} with harmonic extension, we obtain an injective representation of the entire graph whose Gram matrix belongs to $\mathcal A_G$. Since the original vertex positions span $\mathbb R^3$, the resulting representation also spans $\mathbb R^3$.

\subsubsection{Reconstruction from polyhedral representations}
\label{sec:polyhedral-reconstruction}

We now consider a sufficiently small $t>0$ such that the harmonic representation constructed above is injective. We may further decrease $t$ whenever necessary. For simplicity, write $p_x=p_x(t)$ for every $x\in V(G)$, and let $P$ be the Gram matrix of these points.

If there exists a vertex $a$ with $p_a\neq 0$ such that $\Stab(a)$ is trivial or consists of the identity and a single reflection, the desired reconstruction follows immediately from \Cref{lem:small-stabilizer}. Our first objective is to show that this is always the case for double subdivisions. We then analyze the remaining configurations, in which the labeled rows may admit additional rotational symmetries.

Let $W=\mathcal O(Q)$ be the orthogonal symmetry group of the underlying polyhedron. This group is finite, since its elements permute the original vertex positions, which span $\mathbb R^3$. Moreover, for every vertex $a\in V(G)$, we have $\Stab(a)\subseteq W$. Indeed, the row labels determine the diagonal colors of the vertices, and since $S_0$ is coherent, every transformation preserving a labeled row preserves the set of original vertex positions. It therefore preserves their convex hull $Q$.

For a nonzero vector $p\in\mathbb R^3$, write $W_p=\{T\in W:T(p)=p\}$. The transformations in $W_p$ preserve the line spanned by $p$ pointwise and act orthogonally on its perpendicular plane. In particular, their orientation-preserving elements form a finite cyclic group of rotations around that line.

\paragraph{Double subdivisions.}

We first settle the case $s=2$ by showing that the perturbation moves the subdivision vertices away from every rotation axis of the underlying polyhedron.

\begin{lemma}
\label{lem:polyhedral-double-stabilizer}
If $s=2$, then, for all sufficiently small $t>0$, every subdivision vertex $u$ has a nonzero position $p_u(t)$ and its stabilizer $\Stab(u)$ is either trivial or consists of the identity and a single reflection.
\end{lemma}

\begin{proof}
Let $u$ be a subdivision vertex corresponding to an original edge $\{a,b\}$, and write $m=m_{ab}$. By \Cref{lem:polyhedral-opposite-contacts}, the point $z_u$ does not belong to the plane $\operatorname{span}\{v_a,v_b\}$. Since $m$ belongs to this plane, \cref{eq:polyhedral-perturbation} implies that $p_u(t)$ does not belong to the line spanned by $m$ for any $t>0$.

As $t$ tends to zero, $p_u(t)$ converges to the nonzero point $m$. Since $W$ is finite, it has only finitely many rotation axes. Every rotation axis not containing $m$ remains disjoint from $p_u(t)$ for sufficiently small $t>0$. The only possible rotation axis containing $m$ is the line spanned by $m$, and we have already shown that $p_u(t)$ does not belong to this line.

Consequently, no nontrivial rotation of $W$ fixes $p_u(t)$ when $t$ is sufficiently small. Since $\Stab(u)\subseteq W$ and every element of $\Stab(u)$ fixes $p_u(t)$, the orientation-preserving subgroup of $\Stab(u)$ is trivial. Furthermore, any orientation-reversing orthogonal transformation fixing a nonzero vector in $\mathbb R^3$ is a reflection across a plane containing that vector. Two distinct such reflections would generate a nontrivial rotation. Hence $\Stab(u)$ contains at most one reflection, proving the assertion.
\end{proof}

Combining this lemma with \Cref{lem:small-stabilizer} completes the reconstruction in the case $s=2$.

\paragraph{The remaining configurations.}

For the remainder of this subsection, suppose that $s\in\{0,1\}$. We may assume that no vertex with a nonzero position satisfies the stabilizer condition of \Cref{lem:small-stabilizer}, since otherwise the reconstruction follows directly from that lemma.

We first establish that, under this assumption, the possible positions of vertices outside the skeleton are severely restricted. For every nonzero vector $p$, we refer to $\{\lambda p:\lambda>0\}$ as the ray generated by $p$.

When $s=0$, the prescribed positions are the original vertices of $Q$. When $s=1$, every subdivision vertex is placed at a positive multiple of the midpoint of its corresponding original edge. Thus, for either value of $s$, the prescribed positions of the boundary vertices of an original face lie on rays through the corresponding face of $Q$. Their harmonic extensions belong to the convex cone generated by that face.

\begin{lemma}
\label{lem:polyhedral-rotation-axes}
Suppose that $s\in\{0,1\}$ and that no vertex with a nonzero position satisfies the stabilizer condition of \Cref{lem:small-stabilizer}. Then every position $p_x$ is nonzero. Moreover, for every vertex $x\notin S$, at least one of the following holds:
\begin{enumerate}
    \item The point $p_x$ lies on a ray generated by the position of a vertex of the skeleton.

    \item The point $p_x$ lies on the ray through the center of the face of $Q$ corresponding to the face of the skeleton containing $x$.
\end{enumerate}
If $s=0$, only the second alternative is possible, and $p_x$ is precisely the center of the corresponding face.
\end{lemma}

\begin{proof}
Every face of $Q$ is contained in a supporting plane that does not contain the origin. Consequently, the prescribed positions of the vertices on the boundary of the corresponding face of the skeleton belong to a common open half-space bounded by a linear plane through the origin. Since harmonic coordinates are convex combinations of these prescribed positions, every vertex contained in the closure of that face has a nonzero position. This proves the first assertion.

Let $x\notin S$, and let $F$ be the face of the skeleton containing $x$, with corresponding face $F_0$ of $Q$. Since the position $p_x$ is a nonzero point of the cone generated by $F_0$, the ray generated by $p_x$ intersects $F_0$ at a unique point $r$.

By our assumption, $\Stab(x)$ contains a nontrivial rotation. Indeed, a subgroup of orthogonal transformations fixing a nonzero vector and containing no nontrivial rotation consists of at most the identity and one reflection. Let $T\in\Stab(x)$ be such a rotation. Since $T\in W$ and fixes $p_x$, it also fixes $r$.

If $r$ is an original vertex of $Q$, then $p_x$ lies on a ray generated by an original vertex position, giving the first alternative.

Suppose that $r$ lies in the relative interior of an edge of $Q$, with endpoints $v_a,v_b$. Since $T$ preserves $Q$ and fixes $r$, it preserves this edge. It cannot fix both endpoints individually, since they are linearly independent and a nontrivial rotation of $\mathbb R^3$ fixes only a line pointwise. Hence it exchanges the endpoints and fixes their midpoint. It follows that $r=(v_a+v_b)/2$.

If $s=1$, the subdivision vertex of this edge is represented by a positive multiple of $r$, giving the first alternative. If $s=0$, this situation is impossible for a vertex outside the skeleton. Indeed, $p_x$ belongs to the face $F_0$ itself and therefore equals $r$. Since this point belongs to an exposed edge of $Q$, its hitting distribution is supported on the two endpoints of that edge. This contradicts 3-connectivity and \Cref{lem:hitting-supports}, which imply that every vertex outside the skeleton has at least three vertices in its support.

Finally, suppose that $r$ lies in the relative interior of $F_0$. Since $T$ preserves $Q$ and fixes $r$, it preserves $F_0$ and therefore fixes the center of this face, defined as the average of its vertex positions. The fixed points of a nontrivial rotation form its rotation axis. Hence $r$ and the center of $F_0$ belong to this axis. Since the affine plane containing $F_0$ does not contain the origin, the axis intersects it at a unique point. Thus $r$ is the center of $F_0$, giving the second alternative. 
It remains to establish the last assertion for $s=0$. In this case, all points of the harmonic representation belong to the boundary of $Q$. If $p_x$ lies on the ray generated by an original vertex position $v_a$, then the uniqueness of the intersection of this ray with the boundary of $Q$ implies $p_x=v_a=p_a$. By injectivity, we obtain $x=a$, contradicting $x\notin S$. Hence the first alternative is impossible. Furthermore, since $p_x\in F_0$, we have $p_x=r$, and therefore $p_x$ is precisely the center of $F_0$.
\end{proof}

The preceding lemma reduces the remaining geometric possibilities to rays determined by vertices, edge midpoints, and face centers of the underlying polyhedron. We now show how this information can be used to recover the colors of the arcs of $G$.

\paragraph{Propagation of labeled rows.}

Let $(p'_y)_{y\in V(H)}$ be the representation of $H$ obtained by transporting the Gram matrix $P$, as in \Cref{lem:transport-gram}. Fix vertices $x_0\in V(G)$ and $x'_0\in V(H)$ satisfying $\chi(x_0,x_0)=\chi'(x'_0,x'_0)$. Our objective is to construct a color-preserving isomorphism mapping $x_0$ to $x'_0$.

Choose a vertex $a\in V(G)$, whose choice will depend on the underlying polyhedron. Since the diagonal colors of $x_0$ and $x'_0$ coincide, the intersection numbers associated with this diagonal color ensure that there exists $a'\in V(H)$ such that $\chi(a,x_0)=\chi'(a',x'_0)$. By \Cref{lem:row-alignment}, there exists a bijection $f:V(G)\to V(H)$ induced by an orthogonal transformation, satisfying $f(a)=a'$, $f(x_0)=x'_0$, and $\chi(a,x)=\chi'(a',f(x))$ for every $x\in V(G)$.

Using this orthogonal transformation and the bijection $f$, we identify the two point configurations. Thus, from now on, both stable colorings are considered on the common vertex set $V(G)$, represented by the same points $(p_x)_{x\in V(G)}$. To simplify notation, write $\widehat\chi(x,y)=\chi'(f(x),f(y))$.

The colorings $\chi$ and $\widehat\chi$ have the same intersection numbers, determine the same Gram matrix, and agree on diagonal pairs, since the diagonal colors are determined by the labels of the aligned row. Furthermore, $\chi(a,x)=\widehat\chi(a,x)$ for every $x\in V(G)$. We say that the row of a vertex $b$ is \emph{preserved} if $\chi(b,x)=\widehat\chi(b,x)$ for every $x\in V(G)$.

Our next objective is to determine conditions under which the preservation of one row implies the preservation of another. For vertices $a,b$, let $W_{a,b}=\{T\in W:T(p_a)=p_a,\ T(p_b)=p_b\}$.

\begin{lemma}
\label{lem:polyhedral-row-propagation}
Suppose that the row of a vertex $a$ is preserved. Then the row of a vertex $b$ is also preserved if at least one of the following conditions holds:
\begin{enumerate}
    \item $W_{a,b}$ consists only of the identity.

    \item The vectors $p_a$ and $p_b$ are collinear.
\end{enumerate}
Moreover, for any two vertices $x,y$ such that $p_x$ and $p_y$ are collinear, we have $\chi(x,y)=\widehat\chi(x,y)$, independently of whether their rows are preserved.
\end{lemma}

\begin{proof}
Since the row of $a$ is preserved, we have $\chi(a,b)=\widehat\chi(a,b)$ and hence $\chi(b,a)=\widehat\chi(b,a)$ by transposition. By \Cref{lem:row-alignment}, applied to the pairs $(b,a)$ in the two colorings, there exists an orthogonal transformation aligning the labeled rows of $b$ while fixing both $p_a$ and $p_b$.

This transformation preserves the original vertex positions, since the row labels determine the diagonal colors and $S_0$ is coherent. Thus it belongs to $W_{a,b}$. If this group is trivial, the transformation is the identity, and consequently the row of $b$ is preserved.

Suppose now that $p_a$ and $p_b$ are collinear. Since $p_a\neq 0$, the norm of $p_b$ together with its scalar product with $p_a$ determines $p_b$ uniquely among points of the configuration. Indeed, equality in the Cauchy--Schwarz inequality implies that any point having the same norm and scalar product with $p_a$ must be the same scalar multiple of $p_a$. Since the point configuration is injective, $b$ is the unique vertex having color $\chi(b,a)$ towards $a$ in either coloring.

For every vertex $x$, the intersection numbers associated with the common color $\chi(x,a)=\widehat\chi(x,a)$ determine the color from $x$ to this unique vertex. More precisely, for every stable color $r$, the number of vertices $z$ satisfying $\chi(x,z)=r$ and $\chi(z,a)=\chi(b,a)$ is either zero or one, and it is one precisely when $\chi(x,b)=r$. Since the same intersection counts hold for $\widehat\chi$, we obtain $\chi(x,b)=\widehat\chi(x,b)$ for every $x$. By transposition, the row of $b$ is preserved.

Finally, consider any two collinear positions $p_x,p_y$. Since the two colorings agree on diagonal pairs, \Cref{lem:row-alignment}, applied to the pairs $(x,x)$, gives an orthogonal transformation aligning the two labeled rows of $x$ while fixing $p_x$. Since $p_y$ is a scalar multiple of $p_x$, this transformation also fixes $p_y$. Therefore, $\chi(x,y)=\widehat\chi(x,y)$.
\end{proof}

In the case of simple subdivisions, it will suffice to establish that the rows of the subdivision vertices are preserved. The following lemma shows how to recover the rows of the original vertices from them.

\begin{lemma}
\label{lem:polyhedral-endpoint-reconstruction}
Suppose that $s=1$ and that the rows of all subdivision vertices are preserved. Then the rows of all original vertices are preserved as well.
\end{lemma}

\begin{proof}
Fix a vertex $x\in V(G)$ and a stable color $r$. For every original vertex $b\in S_0$, define $d_b=\mathbf 1_{\chi(x,b)=r}-\mathbf 1_{\widehat\chi(x,b)=r}$. We show that $d_b=0$ for every original vertex $b$.

Consider an original edge $\{a,b\}$ and its subdivision vertex $u$. Since the row of $u$ is preserved, we have $\chi(x,u)=\widehat\chi(x,u)$. The intersection numbers associated with this color determine the number of original neighbors of $u$ having color $r$ from $x$, since adjacency in the skeleton is coherent. Moreover, the two original neighbors of $u$ are the same in the two colorings, because the row of $u$ is preserved. It follows that $d_a+d_b=0$.

Since $K_0$ is connected, these equalities imply that if $d_b=0$ for one original vertex, then $d_a=0$ for every original vertex $a$.

We claim that such a vertex exists. The stable color $r$ determines the scalar product of its corresponding points. Since both colorings determine the same Gram matrix, this scalar product has the same value in both colorings. On the other hand, the original vertex positions affinely span $\mathbb R^3$, and $p_x\neq 0$ by \Cref{lem:polyhedral-rotation-axes}. Therefore, the scalar products $\langle p_x,p_b\rangle$, for $b\in S_0$, cannot all have the same value. In particular, there exists an original vertex $b$ for which the scalar product is different from the value associated with $r$. For this vertex, both indicators in the definition of $d_b$ are zero.

Consequently, $d_b=0$ for every original vertex $b$. Since $x$ and $r$ were arbitrary, we obtain $\chi(x,b)=\widehat\chi(x,b)$ for all $x\in V(G)$ and $b\in S_0$. By transposition, every original row is preserved.
\end{proof}

\paragraph{Reconstruction by propagation along the skeleton.}

We first apply the preceding lemmas to simple subdivisions and to three of the unsubdivided polyhedra: the dodecahedron, the cuboctahedron, and the icosidodecahedron.

\begin{lemma}
\label{lem:polyhedral-consecutive-midpoints}
Let $e_1$ and $e_2$ be two consecutive edges on the boundary of a face of a convex polyhedron containing the origin in its interior. Any orthogonal symmetry of the polyhedron fixing the midpoint of each of these two edges is the identity.
\end{lemma}

\begin{proof}
Since the midpoint of an edge belongs to its relative interior, an orthogonal symmetry fixing this midpoint preserves the edge as a set. Thus a symmetry fixing the two midpoints preserves both $e_1$ and $e_2$ individually. It consequently fixes their common endpoint, and hence also their two other endpoints.

These three vertices are noncollinear and belong to a face whose affine plane does not contain the origin. Therefore, their position vectors are linearly independent. An orthogonal transformation fixing these three vectors must be the identity.
\end{proof}

\begin{lemma}
\label{lem:polyhedral-propagation-cases}
Suppose that $s=1$, or that $s=0$ and $Q$ is a dodecahedron, a cuboctahedron, or an icosidodecahedron. Then there exists a choice of the initial vertex $a$ such that, after aligning its labeled row as above, the rows of all vertices of the skeleton are preserved.
\end{lemma}

\begin{proof}
Suppose first that $s=1$. Each subdivision vertex is represented by a common positive multiple of the midpoint of its corresponding original edge. Consequently, if two subdivision vertices correspond to consecutive edges on the boundary of an original face, the only symmetry of $Q$ fixing both positions is the identity by \Cref{lem:polyhedral-consecutive-midpoints}.

Consider the auxiliary graph whose vertices are the subdivision vertices and whose edges join vertices corresponding to consecutive edges of a face of $Q$. This graph is connected: the edges belonging to each face form a connected cycle in the auxiliary graph, and these cycles intersect whenever the corresponding faces share an edge. Since the dual graph of a convex polyhedron is connected, all subdivision vertices belong to a single connected component of the auxiliary graph.

Choose any subdivision vertex as the initial vertex $a$. By repeatedly applying \Cref{lem:polyhedral-row-propagation} along the edges of the auxiliary graph, we conclude that the rows of all subdivision vertices are preserved. By \Cref{lem:polyhedral-endpoint-reconstruction}, the rows of all original vertices are then preserved as well.

Suppose next that $s=0$ and that $Q$ is a cuboctahedron or an icosidodecahedron. Recall that these polyhedra are obtained by rectifying a regular cube and a regular dodecahedron, respectively. Their vertices correspond to the edge midpoints of the underlying regular polyhedron. Moreover, every orthogonal symmetry of the rectified polyhedron preserves this underlying polyhedron. Indeed, its triangular faces correspond to the vertices of the underlying polyhedron, whose positions are recovered by taking the rays through the centers of these triangular faces and choosing the common original vertex radius.

Thus two vertices of the rectified polyhedron corresponding to consecutive edges of a face of the underlying regular polyhedron have a trivial joint stabilizer in $W$, by \Cref{lem:polyhedral-consecutive-midpoints}. The same connected auxiliary graph argument shows that, starting from any original vertex, we can propagate the preservation of its row to all original vertices.

Finally, suppose that $s=0$ and that $Q$ is a regular dodecahedron. Consider two vertices that are the endpoints of a diagonal of one of its pentagonal faces. Since two distinct faces of a convex polyhedron intersect only in an edge, a vertex, or the empty set, these two vertices determine the face uniquely. Any symmetry fixing both vertices therefore preserves this face. Its restriction to the face is a symmetry of a regular pentagon fixing two distinct vertices. The only such symmetry is the identity: a nontrivial rotation fixes no vertex, and a reflection of a regular pentagon fixes exactly one vertex.

Hence the transformation fixes the entire face pointwise, and since the position vectors of the vertices of the face span $\mathbb R^3$, it is the identity. The auxiliary graph obtained by joining the endpoints of the diagonals of every pentagonal face is connected, since the diagonals form a cycle on the five vertices of each face and adjacent faces share vertices. Applying \Cref{lem:polyhedral-row-propagation} along this auxiliary graph again shows that all original rows are preserved.
\end{proof}

We now complete the reconstruction for these configurations.

\begin{lemma}
\label{lem:polyhedral-propagation-reconstruction}
Suppose that $s=1$, or that $s=0$ and $Q$ is a dodecahedron, a cuboctahedron, or an icosidodecahedron. Then there exists a color-preserving isomorphism $f:G\to H$ satisfying $f(x_0)=x'_0$.
\end{lemma}

\begin{proof}
Choose the initial vertex and the alignment $f$ according to \Cref{lem:polyhedral-propagation-cases}. Thus all rows corresponding to vertices of the skeleton are preserved. By the second condition of \Cref{lem:polyhedral-row-propagation}, the same holds for every vertex whose position is collinear with the position of a vertex of the skeleton.

By \Cref{lem:polyhedral-rotation-axes}, every remaining vertex is represented by a point on the ray through the center of the corresponding face of $Q$. Consider an edge $\{x,y\}\in E(G)$. If at least one of its endpoints has a preserved row, then $\chi(x,y)=\widehat\chi(x,y)$, using transposition if necessary.

Otherwise, both endpoints lie outside the skeleton and belong to the same connected component of $G-S$. In particular, they belong to the same face of the skeleton. Their positions therefore lie on the same ray through the center of the corresponding face of $Q$. By the last assertion of \Cref{lem:polyhedral-row-propagation}, we again obtain $\chi(x,y)=\widehat\chi(x,y)$.

Consequently, the alignment $f$ preserves the stable colors of all arcs of $G$. In particular, it maps every edge of $G$ to an edge of $H$, preserving both input arc colors. Since $G$ and $H$ are $2$-WL equivalent, they have the same number of edges. Hence $f$ also preserves nonadjacency. Finally, since $f$ preserves diagonal colors, it preserves the input vertex colors. Thus $f$ is a color-preserving isomorphism satisfying the prescribed correspondence.
\end{proof}

\paragraph{Reconstruction using reflection symmetries.}

It remains to consider the unsubdivided tetrahedron, cube, octahedron, icosahedron, rhombic dodecahedron, and rhombic triacontahedron. For these polyhedra, we use a different reconstruction argument, based on reflection planes containing pairs of points.

Recall that $W$ is the orthogonal symmetry group of $Q$. For every vertex $x$, let $W_x^+=\{T\in W:T(p_x)=p_x,\ \det T=1\}$. Since $p_x\neq 0$, this is a cyclic group of rotations around the line spanned by $p_x$. Moreover, under our assumption that no vertex satisfies the stabilizer condition of \Cref{lem:small-stabilizer}, the group $\Stab(x)$ contains a nontrivial element of $W_x^+$.

The following lemma allows us to recover the color of a pair of vertices whenever their positions belong to a common reflection plane and the order of one of the corresponding rotation groups is prime.

\begin{lemma}
\label{lem:polyhedral-common-reflection}
Suppose that $p_x$ and $p_y$ belong to the same linear plane of reflection of $W$, and that the order of $W_x^+$ is prime. Then $\chi(x,y)=\widehat\chi(x,y)$.
\end{lemma}

\begin{proof}
Since $\Stab(x)$ contains a nontrivial rotation and $W_x^+$ has prime order, we have $W_x^+\subseteq\Stab(x)$. Consequently, every element of $W_x^+$ preserves the labeled row of $x$.

Since the two colorings agree on diagonal pairs, \Cref{lem:row-alignment}, applied to $(x,x)$ in the two colorings, gives an orthogonal transformation $T$ aligning the two labeled rows of $x$ and fixing $p_x$. As before, $T$ preserves the original vertex positions, so $T\in W$.

Let $\sigma\in W$ be the reflection across a plane containing both $p_x$ and $p_y$. If $\det T=1$, then $T^{-1}\in W_x^+$. If $\det T=-1$, then $T^{-1}\sigma\in W_x^+$. Since $\sigma$ fixes $p_y$, in either case there exists a transformation $R\in W_x^+$ such that $R(p_y)=T^{-1}(p_y)$.

The transformation $R$ preserves the labeled row of $x$, while $T$ aligns it with the corresponding row of the second coloring. Thus the vertex represented by $T^{-1}(p_y)$ has the same label as $y$ in the first coloring, and its label is $\widehat\chi(x,y)$ in the aligned coloring. Consequently, $\chi(x,y)=\widehat\chi(x,y)$.
\end{proof}

We can also apply this lemma when the order of $W_y^+$, rather than that of $W_x^+$, is prime, by considering the reversed pair and using transposition.

We next describe the reflection planes required to apply this criterion. Since $s=0$, the harmonic coordinates of vertices outside the skeleton belong to the corresponding faces of $Q$. By the last assertion of \Cref{lem:polyhedral-rotation-axes}, every such vertex is represented by the center of a face. By injectivity, every face contains at most one additional vertex of $G$ outside the skeleton.

Moreover, the endpoints of every edge of $G$ are represented either by two vertices of a common face of $Q$, or by a vertex and the center of one of its incident faces. Indeed, every edge of the skeleton belongs to the boundaries of its incident faces, while every edge not belonging to the skeleton is contained in the closure of a face of the skeleton. Two vertices represented by centers of distinct faces cannot be adjacent, since they belong to different components of $G-S$.

We use the following elementary properties of the symmetries of the remaining polyhedra.

\begin{lemma}
\label{lem:polyhedral-face-reflections}
Let $Q$ be a tetrahedron, cube, octahedron, icosahedron, rhombic dodecahedron, or rhombic triacontahedron. For every face $F$ of $Q$, any two points chosen from the vertices of $F$ and its center belong to a common linear plane of reflection of $W$.
\end{lemma}

\begin{proof}
Consider first the regular tetrahedron, cube, octahedron, and icosahedron. Their faces are regular triangles or squares. Two adjacent vertices of a face belong to the reflection plane that contains their common edge and exchanges the two faces incident with that edge. A vertex and the center of one of its incident faces belong to a reflection plane preserving that face. Finally, for square faces, the two opposite vertices belong to the reflection plane containing the corresponding diagonal and the center of the face. These cases cover all possible pairs.

Consider now a rhombic dodecahedron or a rhombic triacontahedron. Recall that these polyhedra are polar duals of the rectifications of a regular cube and a regular dodecahedron, respectively. Every rhombic face corresponds to an edge $\{a,b\}$ of the underlying regular polyhedron. Its four vertices lie on the rays through $a,b$ and the centers of the two faces incident with this edge.

The reflection plane of the underlying regular polyhedron containing the edge $\{a,b\}$ and exchanging its two incident faces contains the two corresponding opposite vertices of the rhombic face. The reflection plane exchanging $a$ and $b$ and preserving both incident faces contains the other two opposite vertices. Each of these planes also contains the center of the rhombic face, since it preserves that face. Finally, a vertex of the underlying regular polyhedron and the center of one of its incident faces belong to a common reflection plane, which contains the corresponding adjacent vertices of the rhombic face.

These reflections remain symmetries after rectification and polarity. Hence they provide the required reflection planes of $Q$.
\end{proof}

We now examine the orders of the groups of rotations fixing the relevant points. For the regular tetrahedron, cube, octahedron, and icosahedron, the order of the rotation group fixing a vertex equals its degree, while the order of the group fixing a face center equals the number of vertices of the face.

For the rhombic polyhedra, the symmetry group is inherited from the corresponding regular cube or dodecahedron. Their vertex directions correspond to original vertex directions and face-center directions of these regular polyhedra. The directions of the centers of their rhombic faces correspond to edge-midpoint directions, whose rotation groups have order two. We summarize the relevant orders in the following table.

\begin{center}
\begin{tabular}{lcc}
\toprule
Polyhedron & Vertices & Face centers\\
\midrule
Tetrahedron & $3$ & $3$\\
Cube & $3$ & $4$\\
Octahedron & $4$ & $3$\\
Icosahedron & $5$ & $3$\\
Rhombic dodecahedron & $3,4$ & $2$\\
Rhombic triacontahedron & $3,5$ & $2$\\
\bottomrule
\end{tabular}
\end{center}

All the orders appearing in this table are prime except for order four. Consequently, by \Cref{lem:polyhedral-common-reflection,lem:polyhedral-face-reflections}, the color of every arc is preserved whenever at least one of its endpoints has a rotation group of prime order.

The only pairs that remain to be considered are those whose two endpoints have rotation groups of order four. In the cube, the corresponding points are centers of distinct faces. Since two vertices outside the skeleton belonging to different faces cannot be adjacent, this does not give rise to any remaining arc.

For the octahedron and the rhombic dodecahedron, the points with rotation groups of order four are the six vertices of degree four. We treat these two configurations simultaneously.

\paragraph{The order-four configurations.}

Suppose that $Q$ is an octahedron or a rhombic dodecahedron. Let $Y\subseteq S_0$ be the set of vertices of degree four in $K_0$. This is a coherent vertex set, since the degrees in $K_0$ are determined by the diagonal colors. In both cases, after choosing suitable orthonormal coordinates, there exists a number $\rho>0$ such that the positions of the vertices of $Y$ form the set $\{\pm\rho e_1,\pm\rho e_2,\pm\rho e_3\}$, where $e_1,e_2,e_3$ denote the standard coordinate vectors of $\mathbb R^3$.

For the octahedron, these are all its vertices. For the rhombic dodecahedron, they are the vertices corresponding to the centers of the faces of the underlying cube.

\begin{lemma}
\label{lem:polyhedral-order-four}
Suppose that $Q$ is an octahedron or a rhombic dodecahedron. If the initial vertex $a$ is chosen in $Y$, then the resulting alignment satisfies $\chi(x,y)=\widehat\chi(x,y)$ for every $x,y\in Y$.
\end{lemma}

\begin{proof}
Choose the initial vertex $a\in Y$, and align its labeled row with the prescribed correspondence $f(x_0)=x'_0$ as above. In particular, the row of $a$ is preserved.

Let $x\in Y$. If $p_x$ is collinear with $p_a$, then the row of $x$ is preserved by \Cref{lem:polyhedral-row-propagation}. Suppose therefore that $p_x$ and $p_a$ lie on distinct coordinate axes.

Since the row of $a$ is preserved, we have $\chi(x,a)=\widehat\chi(x,a)$ by transposition. Applying \Cref{lem:row-alignment} to the pairs $(x,a)$ gives an orthogonal transformation $T\in W$ aligning the two labeled rows of $x$ and fixing both $p_x$ and $p_a$.

Since these two points lie on distinct coordinate axes, $T$ fixes their span pointwise and preserves its orthogonal complement. Consequently, $T$ preserves each of the three coordinate axes individually. In particular, for every $y\in Y$, the point $T^{-1}(p_y)$ is either $p_y$ or $-p_y$. If $p_y$ lies on the axis generated by $p_x$, then $T^{-1}(p_y)=p_y$.

By our assumption on the stabilizers, $\Stab(x)$ contains a nontrivial rotation around the axis generated by $p_x$. The rotation group $W_x^+$ has order four, and every nontrivial subgroup of a cyclic group of order four contains its element of order two. Hence the half-turn around the axis generated by $p_x$ belongs to $\Stab(x)$.

For any $y\in Y$ lying on a different coordinate axis, this half-turn maps $p_y$ to $-p_y$. Thus these two points have the same label in the row of $x$. Since $T$ aligns the two labeled rows of $x$, and since $T^{-1}(p_y)$ is either $p_y$ or $-p_y$, we obtain $\chi(x,y)=\widehat\chi(x,y)$.

The conclusion holds for every $x,y\in Y$.
\end{proof}

We can now complete the reconstruction for all remaining unsubdivided polyhedra.

\begin{lemma}
\label{lem:polyhedral-reflection-reconstruction}
Suppose that $s=0$ and that $Q$ is a tetrahedron, cube, octahedron, icosahedron, rhombic dodecahedron, or rhombic triacontahedron. Then there exists a color-preserving isomorphism $f:G\to H$ satisfying $f(x_0)=x'_0$.
\end{lemma}

\begin{proof}
Choose the initial vertex $a$ arbitrarily, except when $Q$ is an octahedron or a rhombic dodecahedron, in which case we choose $a\in Y$ as in \Cref{lem:polyhedral-order-four}. Align the labeled row of $a$ with the prescribed correspondence $f(x_0)=x'_0$.

Every arc of $G$ joins two vertices represented by points on a common face of $Q$. By \Cref{lem:polyhedral-face-reflections}, their positions belong to a common linear reflection plane of $W$. If at least one of the corresponding rotation groups has prime order, \Cref{lem:polyhedral-common-reflection} implies that the stable color of the arc is preserved.

By the classification of the rotation orders above, the only remaining possibilities occur when both endpoints have rotation groups of order four. For the cube, such endpoints cannot be adjacent. For the octahedron and the rhombic dodecahedron, the two endpoints belong to $Y$, and their stable pair color is preserved by \Cref{lem:polyhedral-order-four}.

Consequently, all stable colors of arcs of $G$ are preserved by $f$. Since $G$ and $H$ have the same number of edges and $f$ also preserves diagonal colors, it follows that $f$ is a color-preserving isomorphism satisfying $f(x_0)=x'_0$.
\end{proof}

Combining the preceding reconstruction arguments, we obtain the desired result for every polyhedral skeleton allowed by the classification.

\begin{lemma}
\label{lem:polyhedral-reconstruction}
Let $G$ be a vertex- and arc-colored 3-connected planar graph having a skeleton $G[c]$ satisfying one of the last four alternatives of \Cref{prop:classification-type-III}, and let $H$ be an arbitrary vertex- and arc-colored graph such that $G\equiv_{2\text{-}\mathrm{WL}}H$. Then, for every $x\in V(G)$ and $x'\in V(H)$ satisfying $\chi_G(x,x)=\chi_H(x',x')$, there exists a color-preserving isomorphism $f:G\to H$ such that $f(x)=x'$.
\end{lemma}

\begin{proof}
Fix vertices $x\in V(G)$ and $x'\in V(H)$ satisfying $\chi_G(x,x)=\chi_H(x',x')$, and set $x_0=x$ and $x'_0=x'$. By \Cref{lem:polyhedral-subdivision-gram,lem:polyhedral-global-injectivity} and harmonic extension,, $G$ admits an injective representation by points spanning $\mathbb R^3$ whose Gram matrix belongs to $\mathcal A_G$.

If some vertex with a nonzero position has a trivial stabilizer or a stabilizer consisting of the identity and a single reflection, the assertion follows from \Cref{lem:small-stabilizer}. In particular, by \Cref{lem:polyhedral-double-stabilizer}, this resolves the case of double subdivisions.

Otherwise, we may assume that $s\in\{0,1\}$ and that the hypotheses of \Cref{lem:polyhedral-rotation-axes} hold. If $s=1$, or if $s=0$ and the underlying polyhedron is a dodecahedron, a cuboctahedron, or an icosidodecahedron, the assertion follows from \Cref{lem:polyhedral-propagation-reconstruction}. All remaining configurations are covered by \Cref{lem:polyhedral-reflection-reconstruction}.
\end{proof}

We have thus covered all six alternatives of \Cref{prop:classification-type-III}. Combining \Cref{lem:bipartite-reconstruction,lem:doubled-reconstruction,lem:polyhedral-reconstruction}, we obtain the following theorem.

\begin{theorem}
\label{thm:case-III}
Let $G$ be a vertex- and arc-colored 3-connected planar graph of Type III, and let $H$ be an arbitrary vertex- and arc-colored graph such that $G\equiv_{2\text{-}\mathrm{WL}}H$. Then, for every $x\in V(G)$ and $x'\in V(H)$ satisfying $\chi_G(x,x)=\chi_H(x',x')$, there exists a color-preserving isomorphism $f:G\to H$ such that $f(x)=x'$.
\end{theorem}

\section{Proof of the main theorem}
\label{sec:main-proof}

We now combine the results of the preceding sections to establish our main theorem. Recall that the reduction in \Cref{sec:reduction-3-connected} requires both identification and vertex orbit determination for vertex- and arc-colored 3-connected planar graphs.

\begin{proof}[Proof of \Cref{thm:colored-3-connected}]
Let $G$ be a vertex- and arc-colored 3-connected planar graph, and let $H$ be an arbitrary vertex- and arc-colored graph satisfying $G\equiv_{2\text{-}\mathrm{WL}}H$. Fix vertices $x\in V(G)$ and $x'\in V(H)$ satisfying $\chi_G(x,x)=\chi_H(x',x')$.

According to the classification of Kiefer and Neuen described in \Cref{sec:classification}, the graph $G$ is of Type I, II, or III. If $G$ is of Type I, the desired color-preserving isomorphism follows from \Cref{prop:case-I}. If $G$ is of Type II, it follows from \Cref{thm:case-II}, and if $G$ is of Type III, it follows from \Cref{thm:case-III}. In all three cases, we obtain a color-preserving isomorphism $f:G\to H$ satisfying $f(x)=x'$.
\end{proof}

\begin{proof}[Proof of \Cref{thm:main}]
By \Cref{thm:colored-3-connected}, every vertex- and arc-colored 3-connected planar graph is identified by $2$-WL. Moreover, as discussed in \Cref{sec:reduction-3-connected}, the same theorem establishes that $2$-WL determines vertex orbits on the class of vertex- and arc-colored 3-connected planar graphs.

Since the class of planar graphs is minor-closed, applying \Cref{prop:reduction-3-connected} with $k=2$ shows that its Weisfeiler--Leman dimension is at most two.

For the matching lower bound, recall that the cycle $C_6$ and the disjoint union of two triangles $2K_3$ are non-isomorphic planar graphs that are indistinguishable by $1$-WL. Consequently, the Weisfeiler--Leman dimension of the class of planar graphs is exactly two.
\end{proof}

\section{Formal verification}
\label{sec:formal-verification}

We have developed a formalization of the main theorem in the Lean~4 proof assistant, using the mathlib library. The complete formal development, including the source files, verification scripts, and instructions for reproducing the verification, is publicly available at
\begin{center}
    \url{https://github.com/pedromontealegre/planar-wl-lean}.
\end{center}
Its purpose is to provide a machine-checked proof of the identification result, including the geometric and combinatorial arguments developed in the preceding sections.

\paragraph{Formal statement.}

The main identification theorem is formalized in the module

\begin{center}
  \texttt{PlanarWL/ArticleRelative.lean}  
\end{center}
 under the name \texttt{iso\_of\_stableHistogram\_of\_planar}. It states that, for any two finite simple graphs $G$ and $H$, if $G$ admits a crossing-free straight-line drawing in the plane and the stable $2$-WL color histograms of $G$ and $H$ coincide, then there exists a graph isomorphism between them. As in \Cref{thm:main}, no planarity assumption is imposed on $H$. The formal statement also covers empty and disconnected graphs.

The formalization includes the lower bound established by the cycle $C_6$ and the disjoint union of two triangles. Combining both bounds yields the theorem 

\begin{center}
   \texttt{PlanarWL.Article.planarDimensionTwo} 
\end{center} which establishes the exact Weisfeiler--Leman dimension of the class of finite simple graphs admitting crossing-free straight-line drawings.

\paragraph{Scope of the formalization.}

The formal development includes the definitions of the Weisfeiler--Leman algorithm, stable color histograms, and graph identification, as well as the correspondence between equality of stable histograms and indistinguishability under $2$-WL. It also includes the reduction to vertex- and arc-colored 3-connected graphs and the reconstruction arguments for all three types of graphs in the classification of Kiefer and Neuen.

An important aspect of the formalization is that the results from the literature required by the proof are not introduced as additional axioms. Instead, their relevant formulations are proved within Lean. These include the reduction to 3-connected graphs, the classification of the underlying graphs of the skeletons, the planar separation arguments, the weighted version of Tutte's embedding theorem, and the properties of the Izmestiev matrix required for the nine polyhedral cores. Some of these results are formalized in specialized formulations sufficient for the identification theorem, rather than in their full original generality. The repository provides a detailed account of these dependencies, together with links to the corresponding formal proofs.

The formalization also verifies the geometric constructions for complete bipartite skeletons, doubled-cycle skeletons, and all admissible polyhedral subdivisions. In particular, the arguments involving polyhedral symmetries, reflection planes, and rotation groups use formally verified finite certificates for the corresponding geometric models. These certificates are checked using exact arithmetic; numerical computations used to discover suitable certificates are not part of the trusted proof.

There is one distinction between the formal statement and the formulation of \Cref{thm:main}. In Lean, planarity is defined by the existence of an injective placement of the vertices in $\mathbb R^2$ such that the straight-line segments representing distinct edges have disjoint interiors and no vertex lies in the interior of an edge to which it is not incident. For finite simple graphs, this definition is equivalent to the topological definition of planarity by the classical F\'ary--Wagner theorem~\cite{fary,wagner}. The implication from planarity defined using arbitrary continuous curves to the existence of a straight-line drawing is not formalized in the current development. Thus, this classical theorem provides the remaining connection between the topological definition used in this article and the definition used in Lean.

\paragraph{Verification and reproducibility.}

The formalization uses Lean~4.19.0, with the corresponding version of mathlib and fixed revisions of all external dependencies. In the verification performed on November~24, 2026, the library comprised 305 modules and 6,464 logical declarations. The proof of the identification theorem transitively depended on 4,539 declarations of the project. An audit of the axiom dependencies of the two main theorems reports only the three standard axioms of Lean's classical mathematical framework: \texttt{propext}, \texttt{Classical.choice}, and \texttt{Quot.sound}. In particular, neither theorem depends on admitted proofs or additional mathematical axioms introduced by the project.

With Elan installed, the formal development can be checked by cloning the public repository and executing the following commands from its root directory.

\begin{verbatim}
lake exe cache get
lake build
lake env lean Audit.lean
lake env lean --run Recheck.lean
\end{verbatim}

The first command downloads the precompiled mathlib artifacts, while the second builds the formalization. The file \texttt{Audit.lean} checks that every module of the library is imported and examines the statements and transitive axiom dependencies of the main results. The final command replays the compiled declarations through the Lean kernel, starting from an environment containing only the external dependencies and processing the modules of the project in dependency order. In particular, it checks that both main theorems are reconstructed.

The formalization thus provides a machine-checked proof of the exact Weisfeiler--Leman dimension of planar graphs under the straight-line definition of planarity, without taking the mathematical results from the literature used in the reconstruction argument as additional axioms.

\section*{Declaration on the use of generative AI}

Generative AI tools, including ChatGPT, were used throughout the development of this work to assist in the exploration of mathematical ideas, the formulation and development of results, the construction and refinement of proofs, the development of the Lean formalization, and the preparation of the manuscript. The authors take full responsibility for the mathematical results, proofs, and contents of this article. 

\bibliographystyle{plainurl}
\bibliography{references}

\end{document}